\documentclass[12pt]{article}%
\usepackage[nosort]{cite}
\usepackage{graphicx}
\usepackage{multicol}
\usepackage{amsfonts}
\usepackage{amssymb}
\usepackage{amsmath}
\usepackage{heck}
\usepackage{afterpage}
\usepackage{setspace}
\usepackage{verbatim}
\usepackage{color}
\usepackage{longtable}
\usepackage{float}
\usepackage{subcaption}
\usepackage{epsfig}
\usepackage{epstopdf}
\usepackage{adjustbox}
\usepackage{tikz}
\usepackage[margin=1in]{geometry}
\usepackage{titletoc}
\usepackage{hyperref}%
\usepackage{mathrsfs}
\usepackage{dsfont}
\usepackage{algorithm}
\usepackage{algpseudocode}
\usepackage{upgreek}
\usepackage{mathtools}
\usepackage{stmaryrd}

\usepackage{xcolor}

\pdfoutput=1

\usepackage{caption}
\providecommand{\U}[1]{\protect\rule{.1in}{.1in}}

\newsavebox{\mysavebox}

\hypersetup{colorlinks,citecolor=black,filecolor=black,linkcolor=black,urlcolor=black}
\usetikzlibrary{decorations.markings}
\numberwithin{equation}{section}

\usepackage{tikz}
\usetikzlibrary{arrows}
\usetikzlibrary{arrows.meta}
\usetikzlibrary{arrows,decorations.pathmorphing}
\usetikzlibrary{bending,positioning}
\usetikzlibrary{shapes.geometric,calc,arrows, positioning,shapes.misc,decorations.markings}
\tikzset{
  big arrow/.style={
    decoration={markings,mark=at position 1 with {\arrow[scale=2,#1]{>}}},
    postaction={decorate},
    shorten >=0.4pt},
  big arrow/.default=black}

\usetikzlibrary{hobby}
\usetikzlibrary{decorations.markings}

\pgfdeclarelayer{edgelayer}
\pgfdeclarelayer{nodelayer}
\pgfsetlayers{edgelayer,nodelayer,main}
\tikzstyle{none}=[inner sep=0pt]

\tikzstyle{NodeCross}=[draw, shape=circle, cross out, inner sep=0pt, minimum size=10pt,line width=0.25mm]
\tikzstyle{SmallCircle}=[draw, shape=circle, black, fill=black, inner sep=0pt, minimum size=6pt]
\tikzstyle{BigCircle}=[draw, shape=circle, black, fill=black, inner sep=0pt, minimum size=16pt]
\tikzstyle{SmallCircleRed}=[draw, shape=circle, fill={rgb,255: red,191; green,0; blue,0}, inner sep=0pt, minimum size=6pt]
\tikzstyle{BigCircleRed}=[draw, shape=circle, fill={rgb,255: red,191; green,0; blue,0}, inner sep=0pt, minimum size=10pt]
\tikzstyle{SmallCircleBlue}=[draw, shape=circle, fill=blue, inner sep=0pt, minimum size=6pt]
\tikzstyle{BigCircleBlue}=[draw, shape=circle, fill=blue, inner sep=0pt, minimum size=10pt]
\tikzstyle{SmallCirclePurple}=[draw, shape=circle, fill={rgb,255: red,191; green,0; blue,191}, inner sep=0pt, minimum size=6pt]
\tikzstyle{BigCirclePurple}=[draw, shape=circle, fill={rgb,255: red,191; green,0; blue,191}, inner sep=0pt, minimum size=10pt]
\tikzstyle{SmallCircleGreen}=[draw, shape=circle,  fill={rgb,255: red,80; green,200; blue,120}, inner sep=0pt, minimum size=6pt]
\tikzstyle{BigCircleGreen}=[draw, shape=circle,  fill={rgb,255: red,80; green,200; blue,120}, inner sep=0pt, minimum size=10pt]
\tikzstyle{SmallCircleBrown}=[draw, shape=circle,  fill={rgb,255: red,210; green,105; blue,30}, inner sep=0pt, minimum size=6pt]
\tikzstyle{BigCircleBrown}=[draw, shape=circle,  fill={rgb,255: red,210; green,105; blue,30}, inner sep=0pt, minimum size=10pt]
\tikzstyle{Star}=[draw, shape=star, fill=black, star points=8, inner sep=0pt, minimum size=10pt]

\tikzstyle{DashedLine}=[-, densely dashed, line width=0.25mm]
\tikzstyle{DottedLine}=[-, dotted, line width=0.25mm]
\tikzstyle{ThickLine}=[-, line width=0.25mm]
\tikzstyle{RedLine}=[-, draw={rgb,255: red,191; green,0; blue,0}, fill=none, line width=0.5mm]
\tikzstyle{DashedRedLine}=[-, densely dashed, draw={rgb,255: red,191; green,0; blue,0}, fill=none, line width=0.5mm]
\tikzstyle{DottedRed}=[-, dotted, draw={rgb,255: red,191; green,0; blue,0}, fill=none, dotted, line width=0.5mm]
\tikzstyle{BlueLine}=[-, draw=blue, fill=none, line width=0.5mm]
\tikzstyle{DashedBlueLine}=[-, densely dashed, draw=blue, fill=none, line width=0.5mm]
\tikzstyle{DottedBlue}=[-, dotted, draw=blue, fill=none, dotted, line width=0.5mm]
\tikzstyle{PurpleLine}=[-, draw={rgb,255: red,191; green,0; blue,191}, fill=none, line width=0.5mm]
\tikzstyle{DashedPurpleLine}=[-, densely dashed, draw={rgb,255: red,191; green,0; blue,191}, fill=none, line width=0.5mm]
\tikzstyle{DottedPurple}=[-, dotted, draw={rgb,255: red,191; green,0; blue,191}, fill=none, dotted, line width=0.5mm]
\tikzstyle{GreenLine}=[-, draw={rgb,255: red,80; green,200; blue,120}, fill=none, line width=0.5mm]
\tikzstyle{DashedGreenLine}=[-, densely dashed, draw={rgb,255: red,80; green,200; blue,120}, fill=none, line width=0.5mm]
\tikzstyle{DottedGreen}=[-, dotted, draw={rgb,255: red,80; green,200; blue,120}, fill=none, dotted, line width=0.5mm]
\tikzstyle{BrownLine}=[-, draw={rgb,255: red,210; green,105; blue,30}, fill=none, line width=0.5mm]
\tikzstyle{DashedBrownLine}=[-, densely dashed, draw={rgb,255: red,210; green,105; blue,30}, fill=none, line width=0.5mm]
\tikzstyle{DottedBrown}=[-, dotted, draw={rgb,255: red,210; green,105; blue,30}, fill=none, dotted, line width=0.5mm]
\tikzstyle{ArrowLineRight}=[-,  -{Stealth[scale=1.75]}, line width=0.25mm, scale=5]
\tikzstyle{ArrowLineRed}=[-, draw={rgb,255: red,191; green,0; blue,0},  -{Stealth[scale=1.75]}, line width=0.25mm, scale=5]
\tikzstyle{ArrowLineBlue}=[-, draw=blue,  -{Stealth[scale=1.75]}, line width=0.25mm, scale=5]
\tikzstyle{ArrowLinePurple}=[-, draw={rgb,255: red,191; green,0; blue,191},  -{Stealth[scale=1.75]}, line width=0.25mm, scale=5]
\tikzstyle{ArrowLineGreen}=[-, draw={rgb,255: red,80; green,200; blue,120},  -{Stealth[scale=1.75]}, line width=0.5mm, scale=5]
\tikzstyle{ArrowLineBrown}=[-, draw={rgb,255: red,210; green,105; blue,30},  -{Stealth[scale=1.75]}, line width=0.25mm, scale=5]

\tikzset{snake it/.style={decorate, decoration=snake}}
\tikzset{
dashstar/.style={
 dash pattern=on 5pt off 5pt,
 postaction={
  decorate,
  decoration={
   markings,
   mark=between positions 9pt and 1 step 10pt with {
     \node[color=red] {*};
   }
  }
 }
},
dashstarstar/.style={ 
 dash pattern=on 5pt off 10pt,
 postaction={
   decorate,
   decoration={
     markings,
     mark=between positions 10pt and 1
          step 15pt
           with {
            \node at (-2pt,0pt) {\pgfuseplotmark{star}};
            \node at (2pt,0pt) {\pgfuseplotmark{star}};
           }
   }
 }
}
}
\usepackage{pgfplots}
\pgfplotsset{compat=1.16}

\newcommand{\bea}{\begin{eqnarray}}
\newcommand{\eea}{\end{eqnarray}}

\def\diag{\mathop{\mathrm{diag}}\nolimits}

\def\Tr{\mathop{\mathrm{Tr}}\nolimits}

\def\mb{\mathbb}

\def\mc{\mathcal}

\def\bp{\begin{pmatrix}}
\def\ep{\end{pmatrix}}

\def\ker{\mathrm{ker}}

\newcommand{\lb}{\left(}
\newcommand{\rb}{\right)}
\newcommand{\lbb}{\left[}
\newcommand{\rbb}{\right]}

\newcommand{\be}{\begin{equation}}
\newcommand{\ee}{\end{equation}}
\newcommand{\ba}{\begin{aligned}}
\newcommand{\ea}{\end{aligned}}
\newcommand{\Z}{{\mathbb Z}}
\newcommand{\R}{{\mathbb R}}
\newcommand{\C}{{\mathbb C}}
\newcommand{\Q}{{\mathbb Q}}
\renewcommand{\P}{{\mathbb P}}

\begin{document}

\date{December 2026}

\title{Type II on $\mathbb{C}^4/\Gamma$: \\ K-theory, Symmetries, and Strings}


\institution{PENN}{\centerline{$^{1}$Department of Physics and Astronomy, University of Pennsylvania, Philadelphia, PA 19104, USA}}
\institution{PENNmath}{\centerline{$^{2}$Department of Mathematics, University of Pennsylvania, Philadelphia, PA 19104, USA}}
\institution{Maribor}{\centerline{$^{3}$Center for Applied Mathematics and Theoretical Physics, University of Maribor, Maribor, Slovenia}}

\institution{Uppsala}{\centerline{$^{4}$Department of Physics and Astronomy, Uppsala University, Box 516, SE-75120 Uppsala, Sweden}}
\institution{CMSA}{\centerline{$^{5}$Center of Mathematical Sciences and Applications, Harvard University,
Cambridge, MA 02138, USA}}

\institution{Jefferson}{\centerline{$^{6}$Jeﬀerson Physical Laboratory, Harvard University, Cambridge, MA 02138, USA}}

\institution{Padua}{\centerline{$^{7}$Dipartimento di Fisica e Astronomia “Galileo Galilei”, Padova University, 35131 Padova, Italy}}

\institution{CNU}{\centerline{$^{8}$School of Physics, East China Normal University,
500 Dongchuan Road, Shanghai, 200241, China}}

\institution{PekingPhys}{\centerline{$^{9}$School of Physics, Peking University, Beijing 100871, China}}

\institution{PekingHEP}{\centerline{$^{10}$Center for High Energy Physics, Peking University, Beijing 100871, China}}

\authors{
Mirjam Cveti\v{c}\worksat{\PENN, \PENNmath, \Maribor}\footnote{e-mail: \texttt{cvetic@physics.upenn.edu}} , Max H\"ubner\worksat{\Uppsala, \CMSA, \Jefferson,\Padua}\footnote{e-mail: \texttt{max@cmsa.fas.harvard.edu}}, Jiahua Tian\worksat{\CNU}\footnote{e-mail: \texttt{jtian1905@gmail.com}}, \\[0.5em] Yi-Nan Wang\worksat{\PekingPhys, \PekingHEP}\footnote{e-mail: \texttt{ynwang@pku.edu.cn}}, and  Hao N. Zhang\worksat{\PekingPhys}\footnote{e-mail: \texttt{1800011403@pku.edu.cn}}
}

\abstract{We consider the 2D quantum field theories engineered by type II strings on the Calabi-Yau fourfold orbifolds $X=\mathbb{C}^4/\Gamma$ and derive their 3D symmetry theories from the equivariant differential K-theory of the asymptotic boundary $\partial X=S^7/\Gamma$. The K-theory of Calabi-Yau fourfolds can differ from their cohomology by non-trivial extension structures reflecting brane annihilation effects, resulting in a necessarily K-theoretic characterization of D-brane constructed defects. For isolated orbifolds we derive abelian BF theories in IIA and abelian spin Chern-Simons theories in IIB, including their quadratic refinements, using McKay quivers and $\eta$-invariants. We incorporate R-symmetries and construct symmetry surfaces associated to half-BPS line operators in IIA. At terminal singularities the localized perturbative spectrum comprises RR flux sectors in IIA and chiral bosons in IIB, for which we propose a lattice vertex operator algebra description. The McKay Euler pairing determines both fundamental string creation in IIA and vertex operator OPE exponents in IIB. We classify polarizations for terminal cyclic quotients, finding that IIB polarizations exist precisely for groups of perfect-square order. For crepant resolutions we study the BPS spectrum of wrapped D-branes and discuss the M-theory origin of the K-theoretic extensions.}

\maketitle

\enlargethispage{\baselineskip}

\setcounter{tocdepth}{2}

\tableofcontents

\newpage

\section{Introduction and Results}

One celebrated application of string theory to the study of quantum field theory (QFT) has been the non-Lagrangian parametrization of QFTs using extra-dimensional geometries.\footnote{See the reviews \cite{Acharya:2004qe,Heckman:2013pva,Tachikawa:2013kta, Heckman:2015bfa, Tachikawa:2015bga, Heckman:2018jxk, Luo:2023ive} and references therein.} Localized degrees of freedom in string constructions often organize into QFT sectors and can be isolated with appropriate decoupling limits, resulting in local models. String theory can then be viewed as realizing a mapping from such local models onto QFTs. For many QFTs this offers an alternative formulation, with reference to string theory, compared to more conventional bottom-up (e.g., Lagrangian) definitions. 

Microscopic degrees of freedom in the former formulation derive from how string theory parses the local model and are in this sense secondary. This obscures details of the QFT, but often simultaneously allows geometric parametrizations to extend across phase transitions and energy thresholds at which microscopic degrees of freedom reorganize, see, e.g., \cite{Witten:1996qb, Witten:1997ep, Atiyah:2000zz, Bhardwaj:2021zrt}. Although highly useful, this benefit in global understanding of the engineered QFT is often directly limited by the former challenges regarding microscopic understanding.

One particularly common class of local models are the curvature singularities, see, e.g., \cite{Witten:1996qb, Morrison:1996xf, Intriligator:1997pq, Gukov:1999ya, Shapere:1999xr,Atiyah:2000zz, Bhardwaj:2015xxa, Bhardwaj:2018yhy, Apruzzi:2019opn, Closset:2020scj,Closset:2020afy, Wang:2026vad}. Away from curvature singularities supergravity approximations capture the effective physics. Approaching singularities the relevant scales organizing the approximations degenerate, allowing for the possibility of non-perturbative stringy degrees of freedom to contribute, possibly resulting in QFT sectors localized along singularities.

The singular strata of the singularity exist relative to their smooth complement, and much recent work \cite{Apruzzi:2021nmk, vanBeest:2022fss,  Baume:2023kkf, GarciaEtxebarria:2024fuk, Apruzzi:2024htg, DelZotto:2024tae, Cvetic:2024dzu,  Bonetti:2024cjk, Heckman:2024zdo,  Gagliano:2024off, GarciaEtxebarria:2024jfv, Heckman:2025lmw, Cvetic:2025lat, Chakrabhavi:2026iku} has focused on studying the constraints imposed by the effective supergravity approximation away from the singularities on degrees of freedom localized at the singularities. In the simplest setting of isolated singularities at the tip of $X=\text{Cone}(\partial X)$, with asymptotic boundary $\partial X$, the supergravity approximation projects onto its topological sector, directly connecting to symmetry theory constructions \cite{Apruzzi:2021nmk, Freed:2022qnc}.

In utilizing this extra-dimensional geometric approach to QFT it is therefore paramount to understand how string theory parses geometry across singularities. The extra-dimensional approach is organized by inflow, we can therefore proceed from less singular strata to progressively more singular strata. In this matryoshkaesque perspective constraints are imposed successively in order of increasing co-dimension and the supergravity theories attached to smooth loci form the starting point.

The defect group attached to string constructions can be used to formulate one of the simplest such constraints \cite{DelZotto:2015isa}. To illustrate, consider some QFT as engineered by IIA\,/\,IIB on the geometric background $\mathbb{R}^{1,d}\times X$ with Calabi-Yau twofold\,/\,threefold metric cone $X=\text{Cone}(\partial X)$ and smooth asymptotic boundary $\partial X$. Then, the defect group is \cite{Morrison:2020ool, Albertini:2020mdx}:
\be\label{eq:defectgroup}
\mathbb{D}= \bigoplus_{m} \mathbb{D}^{(m)}\,, \qquad \mathbb{D}^{(m)}\cong \bigoplus_{p\text{\;\!-branes}} ~\bigoplus_{p=k+m} \text{Tor}\lb\frac{H_{k+1}( X,\partial X;\Z)}{H_{k+1}( X;\Z)}\rb\,.
\ee
The defect group $\mathbb{D}$ is a finite abelian group collecting all defects of dimension $m$ in spacetime constructed via $p\:\!$-brane wrappings on cones over classes in 
\be
\text{Tor}\,H_k(\partial X;\Z)\cong \text{Tor}\lb\frac{H_{k+1}( X,\partial X;\Z)}{H_{k+1}( X;\Z)}\rb\,.
\ee 
Such brane wrappings construct non-dynamical defect operators modulo screening by compact classes, are acted on by generalized global symmetries and constrain the degrees of freedom localized to the tip of the cone $X$.

The above assumes that brane charges can be characterized using singular (co)homology. However, for instance, D-brane charges are understood to be valued in K-theory \cite{Minasian:1997mm, Witten:1998cd}.  For isolated Calabi-Yau two- and threefold quotient singularities there is an accidental agreement between the resulting defect groups, as we explain in section~\ref{sec:DefectData},\footnote{This is, in part, the content of the 2D \cite{McKay1980} and 3D \cite{ItoReid1996} McKay correspondence.} in part explaining why this remark bears no immediate consequence for \cite{Apruzzi:2021nmk, vanBeest:2022fss,  Baume:2023kkf, GarciaEtxebarria:2024fuk, Apruzzi:2024htg, DelZotto:2024tae, Cvetic:2024dzu,  Bonetti:2024cjk, Heckman:2024zdo,  Gagliano:2024off, GarciaEtxebarria:2024jfv, Heckman:2025lmw, Cvetic:2025lat, Chakrabhavi:2026iku}. However, for Calabi-Yau fourfolds \eqref{eq:defectgroup} requires a K-theoretic generalization.

In this paper we explore this K-theoretic generalization, extending previous discussions based on ordinary cohomology. We focus on isolated terminal singularities $\mathbb{C}^4/\Gamma$ in IIA and IIB string theory. In IIA we further consider smooth crepant resolutions of non-terminal singularities and extend our discussion of gravitational F1 charges to non-isolated quotients. Finally, we comment on the M-theory origin of the K-theoretic extension structures for the crepant resolution of $\mathbb{C}^4/\Z_4$.

Let us first discuss the case of isolated terminal singularities more closely.  Although these backgrounds preserve at least 6 real supercharges in 2D, the localized massless degrees of freedom accessible in string perturbation theory are supersymmetry singlets. In IIA we find a gauge theory without propagating degrees of freedom, while in IIB we obtain a system of left-moving compact bosons, building on related observations from \cite{Sen:1996na, Dasgupta:1996yh, Hanany:2000fq, Bergman:2001ax}.  Beyond string perturbation theory D-branes contribute. Such contributions are constrained by the symmetry theories, which we derive from the differential K-theory of $S^7/\Gamma$. In the case of terminal singularities in IIA, we have the action of the 3D symmetry theory (SymTFT)
\be\label{eq:SymTFTIIA}
S_{\text{SymTFT}}^{(\text{IIA})}=\frac{1}{2\pi}\sum_{s=l,r}\int \text{Tr}(H_1^{(s)}\wedge F_2^{(s)}) +\sum_{k} \frac{N_k}{2\pi} \int B_2^{(k)}\wedge dc_0^{(k)}\,,
\ee
and in IIB we find
\be\label{eq:SymTFTIIB} 
S_{\mathrm{SymTFT}}^{(\text{IIB})} = \frac{1}{2\pi}\int \mathrm{Tr}(H_1\wedge F_2) + S_{\mathrm{CS}}^{\mathrm{\;\!spin}}[A;K,\mathfrak s] + S_{\mathrm{CS}}^{\mathrm{grav}}[\omega;\mathfrak f]\,,
\ee
which both take the form of an R-symmetry sector plus a K-theory sector (plus a gravitational sector in IIB).\footnote{\setstretch{1.20}For the purpose of being self-contained we elaborate on our notation. In \eqref{eq:SymTFTIIA} $F_2^{(s)}$ is the  $\mathfrak{so}(p)_{s} $ Lie algebra valued R-symmetry field strength with $p=3,4,5,6,8$ a function of the orbifolding group $\Gamma\subset SU(4)$, $H_1^{(s)}$ is a 1-form Lagrange multiplier and $s=l,r$ sums over the  two factors of the R-symmetry algebra $\mathfrak{so}(p)_{l} \oplus \mathfrak{so}(p)_{r} $. Further, $B_2^{(k)}$ and $c_0^{(k)}$ are $U(1)$-valued cochains of a BF-sector.  Similarly, in \eqref{eq:SymTFTIIB} $F_2$ is the R-symmetry field strength valued in $\mathfrak{so}(2p)$ with $p=3,4,5,6,8$, $H_1$ is a Lie-algebra-valued 1-form Lagrange multiplier, $\mathfrak s$ denotes the 3D symmetry theory spacetime spin structure, and $\mathfrak f$ is a choice of 2-framing and $\omega$ is the gravitational spin-connection. Further, $A$ is a collection of abelian gauge fields with level matrix $K$.} The last term in \eqref{eq:SymTFTIIA} is an abelian BF sector with levels determined by the equivariant reduced K-theory groups
\be
\bar K^0_{\Gamma}(S^{7}) \cong \bigoplus_{k} \Z_{N_k}\,,
\ee
while the level matrix of the spin Chern-Simons theory in \eqref{eq:SymTFTIIB} will derive from an appropriate $\eta$\:\!-invariant
\be\label{eq:CSKmatrix2}
K_{\rho\sigma}
=\frac12\eta_{\;\!U_\rho^\vee\otimes U_\sigma}
(S^7/\Gamma),
\qquad \rho,\sigma\neq\mathbf1\,,
\ee
which is twisted by classes $U_\rho^\vee, U_\sigma$ associated to irreducible representations $\rho,\sigma \in \text{Irrep}(\Gamma)$ as introduced below. Both the IIA levels $N_k$ and the IIB level matrix $K_{\rho\sigma}$ require a K-theoretic derivation and are in general not accessible in singular cohomology. The defect group of lines and points compatible with these symmetry theories is
\be\label{eq:KTH1}\ba
\text{IIA}\,:\quad \mathbb{D}^{(1)}\cong \text{Tor} \lb  \frac{\bar K^0_{\Gamma}(\mathbb{C}^4)}{ K^0_{\Gamma,\text{cpct}}(\mathbb{C}^4)}\rb \cong  \text{Tor} \,  \bar K^0_{\Gamma}(S^7)\,, \\[0.25em]
\text{IIB}\,:\quad \mathbb{D}^{(0)}\cong \text{Tor} \lb \frac{\bar K^0_{\Gamma}(\mathbb{C}^4)}{ K^0_{\Gamma,\text{cpct}}(\mathbb{C}^4)} \rb \cong \text{Tor} \,  \bar K^0_{\Gamma}(S^7)\,,
\ea \ee
following the standard screening argument following \cite{DelZotto:2015isa}. Here screening is understood with respect to the full compactly supported D-brane charge lattice. Whether all these screening relations are realized dynamically in the geometric engineering limit is a separate question, which we address in section~\ref{sec:DbranesIIA}.  As a concrete example consider $\Gamma\cong \Z_2$ acting via reflection on all coordinates. In this case defect groups evaluate to $\Z_8\neq \Z_2^3$.

The non-trivial extension structures in the K-theoretic defect groups \eqref{eq:KTH1} compared to cohomology have a direct physical interpretation in terms of D-brane recombination and annihilation processes. Collections of D-branes whose wrapping cycles sum to a trivial homology class need not annihilate completely, but can leave behind configurations of lower-dimensional D-branes carrying non-trivial K-theory charge. We quantify these effects, computing the equivariant K-theory groups of $S^7$ for families of both abelian and non-abelian orbifolding groups $\Gamma$, utilizing the representation theoretic data of their McKay quivers. In particular, for isolated cyclic quotients $\C^4/\Z_N$, we find that the K-theoretic and cohomological defect groups differ precisely when $N$ is divisible by 2 and or 3.

Beyond the discrete charges of defects we are also interested in their transformation properties under R-symmetries. In the context of IIA we construct surface operators of the 3D symmetry theory which end on half-BPS line operators of the engineered 2D theory. These admit a direct extra-dimensional construction from D-branes wrapped over non-compact calibrated cycles. In particular, we extract a topological sigma model from the asymptotic Dirac-Born-Infeld action, whose fields take values in the R-symmetry orbit of the wrapped cycle. The resulting dressing of the surface operators of the abelian BF sector records which supersymmetries are preserved by the line operator and how R-symmetry transformations rotate these, leaving the K-theory charge invariant.

On the physical boundary, the McKay Euler pairing further determines the kinetic terms of the localized RR gauge fields in IIA, with gauge coupling $g_{\text{2D}}^2=T_{\mathrm{F1}}$. We compute the tensions and fundamental-string charges of the resulting electric-flux backgrounds. In particular, we propose a group-theoretic formula for the localized gravitational contribution to the fundamental-string charge, applicable also to non-isolated quotients,
\be
Q_{\mathrm{NS}}^{(\mathrm{grav})}
=-\frac{1}{24|\Gamma|}
\#\left\{(g,h)\in\Gamma^2\,\big|\,
gh=hg\,,\quad
\mathrm{Fix}(g)\cap\mathrm{Fix}(h)=\{0\}
\right\}\,.
\ee
Charged particles interpolate between electric-flux backgrounds of generically different tensions. The resulting Maxwell interaction is linear in their separation and vanishes for particles interpolating between degenerate flux vacua.

Interestingly, K-theory is already necessary to characterize the global structure of the perturbative closed-string sector. In IIB the McKay Euler pairing $K$ governs the winding sectors of the localized chiral RR scalars. This leads us to propose a description in terms of a lattice vertex operator algebra (superalgebra for odd $K$), with sectors labelled by $\mathbb D^{(0)}$. The braiding and conformal weights of its vertex operators recover the Dirac pairing and its quadratic refinement computed from boundary $\eta$-invariants, with a characteristic shift for odd $K$. Topological boundary conditions correspond to unimodular extensions of the charge lattice and can lead to enhancements of the 2D current algebra.

For isolated terminal cyclic quotients $\C^4/\Z_N$ we identify the McKay charge lattice with the Barnes lattice and classify and count its unimodular extensions. We find
\be\ba
\text{A spin polarization exists}
&\quad\Longleftrightarrow\quad N=m^2\,,\\
\text{A bosonic polarization exists}
&\quad\Longleftrightarrow\quad N=m^2
\quad\text{with $m$ odd}\,.
\ea\ee
Different polarizations of the same singularity can give rise to distinct chiral algebras. For $N=25$ the seven polarizations realize the Niemeier lattices with root systems $A_{24}$ and $A_4^6$, and the Leech lattice.

Under T-duality along a spacetime circle, the change in fundamental-string charge across a charged particle in IIA maps to a change in the momentum carried by the chiral bosons in IIB. Starting from vanishing RR flux, we find
\be
\Delta Q_{\mathrm{NS}}=\frac12 n^T K n=h_{Kn}\,,
\ee
where $n$ denotes the compactly supported D-brane charge and $h_{Kn}$ the conformal weight of the corresponding vertex operator. More generally, the signed number of fundamental strings created upon exchanging two D-brane particles in IIA equals the leading OPE exponent of their T-dual vertex operators in IIB,
\be
N_{\mathrm{F1}}(n,m)=n^TKm
=h_{K(n+m)}-h_{Kn}-h_{Km}\,.
\ee
The linear interaction due to RR electric flux in IIA similarly maps to the exponential dependence of vertex operator correlators on their separation along the IIB cylinder.

Whether the corresponding D-brane configurations have finite intrinsic masses and instanton actions in the $g_s\rightarrow 0$ limit remains an open question for terminal singularities. 

For singularities admitting smooth crepant resolutions we can address the D-brane spectrum more directly at large volume. In IIA we obtain 2D gauge theories with charged matter whose charge lattice is determined by the McKay Euler pairing. For the crepant resolution $\pi:\mathrm{Tot}(K_{\P^3})\rightarrow\C^4/\Z_4$ we derive a rank-three abelian gauge theory with line defect group $\Z_2^2\oplus\Z_{16}$. Quantizing the supersymmetric quantum mechanics of a D2-brane wrapping a line in the exceptional $\P^3$ with vanishing D0-charge, we find 12 short multiplets and determine their electric and R-symmetry charges.

Finally, for the same geometry we discuss the M-theory origin of the K-theoretic extensions. The M2- and wrapped M5-brane charges generate a $\Z_8\oplus\Z_2$ subgroup of the IIA defect group. Recovering the order-sixteen generator additionally requires the Kaluza-Klein monopole sector.

\paragraph{Note added:}
While completing this work, we became aware of the independent
work \cite{Hosseini:2026pqy}, which overlaps
with parts of sections 2 and 4.1. 

\section{Calabi-Yau Orbifolds \texorpdfstring{$\mathbb{C}^4/\Gamma$}{C4/Gamma} in Type II String Theory}
\label{sec:2}

Calabi-Yau orbifolds $\mathbb{C}^4/\Gamma$ with finite $\Gamma\subset SU(4)$ make for interesting backgrounds in IIA and IIB string theory. To frame their discussion in this context we review here some properties of these backgrounds, including preserved supercharges, their possible terminality, and relevant algebraic topological structures.

The first notion we require is the age or degree shifting number associated to an element $\gamma\in \Gamma$. Denote the order of $\gamma$ by $r_\gamma$ and write the eigenvalues of $\gamma$ as acting on $\mathbb{C}^4$ as
\be
    \mathrm{Eig}(\gamma)
    =
    \left\{
    \exp\lb \frac{2\pi i a_1}{r_\gamma}\rb\!,
    \exp\lb \frac{2\pi i a_2}{r_\gamma}\rb\!,
    \exp\lb \frac{2\pi i a_3}{r_\gamma}\rb\!,
    \exp\lb \frac{2\pi i a_4}{r_\gamma}\rb\!
    \right\}\,,
    \quad
    0\leq a_k<r_\gamma\,.
\ee
Then the age or degree shifting number associated to $\gamma$ is defined to be
\be
    \iota(\gamma)
    :=
    \sum_{k=1}^4 \frac{a_k}{r_\gamma}\,.
\ee
All elements in the same conjugacy class have equal degree shifting number. When strings probe $\mathbb{C}^4/\Gamma$, the closed-string Hilbert space decomposes into twisted sectors labelled by conjugacy classes $[\gamma]$ of $\Gamma$. The corresponding $\mathcal N=(2,2)$ orbifold sigma model has fractionally moded worldsheet fermions
\be
    \psi_k(\sigma+2\pi)
    =
    \exp\lb \frac{2\pi i a_k}{r_\gamma}\rb
    \psi_k(\sigma)\,,
\ee
in the Ramond sector. The fractional moding induces a shift in the fermion numbers of the twisted-sector ground states determined by $\iota(\gamma)$. After spectral flow and topological twist, the corresponding left- and right-moving gradings are identified with the Dolbeault degrees, with the twisted vacuum contributing the degree shift $(\iota(\gamma),\iota(\gamma))$. The remaining fermionic zero modes along the fixed loci correspond to differential forms on the fixed-point locus $\mathbb{C}^4_\gamma$. Consequently, the $[\gamma]$-twisted sector contributes
\be\label{eq:CR1}
    H^{p-\iota(\gamma),q-\iota(\gamma)}
    \left(\mathbb{C}^4_\gamma\right)^{C(\gamma)}
    \subset
    H_{\mathrm{CR}}^{p,q}
    (\mathbb{C}^4/\Gamma)\,,
\ee
where $C(\gamma)$ is the centralizer of $\gamma$ in $\Gamma$. The summands corresponding to different representatives of the same conjugacy class are canonically isomorphic. In conclusion, the mathematical age grading is the geometric counterpart of the fractional fermion-number shift carried by the twisted-string vacuum \cite{DixonHarveyVafaWitten1985,       DixonHarveyVafaWitten1986,       Vafa1989OrbifoldLG,       Zaslow1993}. Shifts give rise to the degree grading of Chen-Ruan orbifold cohomology \cite{Chen:2000cy}, which geometrizes twisted sectors and which we discuss further below.

This characterizes individual orbifolds and orbifold sigma models and to place these into a possible Calabi-Yau moduli space of fourfolds we recall the Reid--Shepherd-Barron--Tai criterion \cite{ReidCanonical3Folds, ShepherdBarron1980, Tai1982, Reid1987YPG} which states that
\be
    \mathbb C^4/\Gamma
    \text{ is terminal}
    \qquad\Leftrightarrow\qquad
    \iota(\gamma)>1
    \quad
    \text{for every }1\neq \gamma\in\Gamma \,.
\ee
As $\Gamma\subset SU(4)$ one has $\iota(\gamma)\in\mathbb Z$. If the quotient singularity is isolated, no non-trivial element of $\Gamma$ has eigenvalue $1$, and hence $\iota (\gamma)+\iota(\gamma^{-1})=4$. Consequently, for an isolated Calabi-Yau fourfold quotient, we have
\be
    \mathbb C^4/\Gamma
    \text{ is terminal and isolated}
    \qquad\Leftrightarrow\qquad
    \iota(\gamma)=2
    \quad
    \text{for every }1\neq \gamma\in\Gamma\, .
\ee
From here it was shown for cyclic quotient singularities in \cite{Morrison1984TerminalQS} that terminality requires
\be\label{eq:Dave}
\Gamma\subset SU(2)\times SU(2)\subset Sp(2)\subset SU(4)\,,
\ee
with the projections onto both $SU(2)$ factors defining faithful representations. More generally, isolated terminal Calabi-Yau fourfold quotient singularities are characterized by finite subgroups of $Sp(2)$ acting freely on $S^7$. Their classification, including the non-abelian cases, was given in \cite{Anno2003Terminal}.

The local complex-structure deformation space of an isolated quotient $\mathbb{C}^4/\Gamma$ is trivial \cite{Schlessinger1971}. Its age-one conjugacy classes parameterize crepant divisorial valuations \cite{ItoReid1996} and whenever a crepant resolution exists (for Calabi-Yau threefolds this is automatic, for Calabi-Yau fourfolds it is not) give the exceptional $(1,1)$-classes, essentially by \eqref{eq:CR1}, and hence the corresponding local K\"ahler directions. Terminal quotient singularities have no age-one conjugacy classes and there are no favorable large volume regimes to study them as string backgrounds. More generally, resolving the age-one sectors can result in a partial crepant resolution with residual terminal singularities.

To explore some features of terminal singularities more closely, let us now consider cyclic singularities $\mathbb{C}^4/\Z_N(w_1,w_2,w_3,w_4)$ with positive weights $0<w_k<N$. By \eqref{eq:Dave} such singularities are terminal, up to weight permutations, when $w_1+w_2=N$ and $w_3+w_4=N$. The holonomy group $H$ and consequently the amount of 2D supersymmetry preserved in type IIA/IIB compactification on these orbifolds depends crucially on the weights. The full list including a count of the preserved real Majorana-Weyl supercharges is:\footnote{The count straightforwardly follows from counting invariant spinors. Let $S_+$ and $S_-$ denote the two real chiral spinor representations of $Spin(8)$. In a complex basis adapted to $\C^4$, their complexifications can be represented by even and odd forms, $S_+\otimes\C\simeq\Lambda^{0,\mathrm{even}}\C^4$ and $S_-\otimes\C\simeq\Lambda^{0,\mathrm{odd}}\C^4$. Equivalently, a spinor weight is specified by signs
\be
\frac12(\epsilon_1,\epsilon_2,\epsilon_3,\epsilon_4)\,,
\qquad \epsilon_i=\pm1\,.
\ee
For the Calabi-Yau cases we choose integer representatives of the weights $w_i$ such that $\sum_i w_i=0$ mod $2N$, implementing the canonical lift of $SU(4)$ to $Spin(8)$. The generator of $\Z_N$ then acts on a spinor weight by the phase
\be
\exp\left(\frac{\pi i}{N}\sum_{i=1}^4\epsilon_i w_i\right),
\ee
such that an invariant spinor satisfies
\be\label{eq:spinorinvariance}
\sum_{i=1}^4\epsilon_i w_i\equiv0\pmod{2N}\,.
\ee
Even and odd numbers of minus signs distinguish the two $Spin(8)$ chiralities. For isolated Calabi-Yau quotients all invariant spinors are of positive chirality. Counting $p$ solutions to \eqref{eq:spinorinvariance} therefore gives $2p$ real supercharges, organized as $\mathcal N=(p,p)$ in IIA and $\mathcal N=(0,2p)$ in IIB. }
\begin{enumerate}
\item K\"ahler, generic complex action: 

$H\subset U(4)$, 2D $\mathcal{N}=(0,0)$ (IIA), 2D $\mathcal{N}=(0,0)$ (IIB).
\item True Calabi-Yau, $w_1+w_2+w_3+w_4=0$ mod $N$: 

$H\subset SU(4)$, 2D $\mathcal{N}=(2,2)$ (IIA), 2D $\mathcal{N}=(0,4)$ (IIB).

\item Hyperkähler reducible holonomy, after permutation $(w_1,w_2,w_3,w_4)=(a,-a,b,-b)$ with $a\neq \pm b$ mod $N$:

$H \subset Sp(1)\times Sp(1)$, 2D $\mathcal{N}=(4,4)$ (IIA), 2D $\mathcal{N}=(0,8)$ (IIB).

\item Quaternionic, $N>2$, after permutation $(w_1,w_2,w_3,w_4)=(a,-a,a,-a)$:

$H\subset Sp(1).Sp(1)=(Sp(1)\times Sp(1))/\mb{Z}_2$, 2D $\mathcal{N}=(6,6)$ (IIA), 2D $\mathcal{N}=(0,12)$ (IIB).

\item Center $\Z_2\subset SU(4)$, $N=2$ and $(w_1,w_2,w_3,w_4)=(1,1,1,1)$:

$H=\Z_2$, 2D $\mathcal{N}=(8,8)$ (IIA), 2D $\mathcal{N}=(0,16)$ (IIB).
\end{enumerate}
We included the first case for completeness. The R-symmetry automorphism algebra of the unextended $\mathcal{N}=(p,q)$ supersymmetry algebra is $\mathfrak{so}(p)\oplus\mathfrak{so}(q)$. Its geometrically realized subalgebra is determined by the action of the centralizer of $\Gamma$ in $SO(8)$ on the invariant spinors. Extending beyond cyclic group actions we also have the cases:
\begin{enumerate}
\setcounter{enumi}{5}

\item Generic hyperk\"ahler action, preserving a one-dimensional space of invariant holomorphic 2-forms. An example is
$\Gamma=Q_8\times\Z_n$, with $n>1$ odd, acting via
\be
Q=(V\otimes\chi)\oplus(V\otimes\chi^{-1})\,,
\ee
where $V$ is the defining doublet of $Q_8\subset SU(2)$ and $\chi$ is a faithful character of $\Z_n$.

$H\subset Sp(2)$, 2D $\mathcal{N}=(3,3)$ (IIA), 2D $\mathcal{N}=(0,6)$ (IIB).

\item Non-abelian quaternionic action,
$Q=V\oplus V$, where $V$ is the defining doublet of a non-abelian finite subgroup $\Gamma\subset SU(2)$:

$H\subset Sp(1)_{\mathrm{diag}}\subset Sp(2)$, 2D $\mathcal{N}=(5,5)$ (IIA), 2D $\mathcal{N}=(0,10)$ (IIB).

\end{enumerate}
The terminal backgrounds with $\mathcal{N}=(4,4)$ (IIA) or $\mathcal{N}=(0,8)$ (IIB) also generalize to non-abelian groups acting via $Q=V_1\oplus V_2$, where $V_1$ and $V_2$ are inequivalent faithful $SU(2)$ doublets. The counting proceeds similarly, for general $\Gamma\subset SU(4)$ the number of invariant positive-chirality internal spinors, with respect to the canonical Calabi-Yau spin lift, is
\be
p=2+\dim_{\C}(\Lambda^2 Q)^\Gamma\,,
\ee
where $Q=\C^4$ denotes the defining representation of $\Gamma$. For isolated quotients there are no invariant negative-chirality internal spinors.

Due to the Calabi-Yau moduli space having no non-singular loci for terminal singularities, we are forced to approach these singular backgrounds directly. Effective perturbative closed-string degrees of freedom will be accessible in part via Chen-Ruan orbifold cohomology which simply extracts relevant effective twisted sector contributions. To study non-perturbative degrees of freedom, we utilize D-brane probes \cite{Douglas:1996sw} and symmetry considerations \cite{Apruzzi:2021nmk}. These in turn will require an understanding of 4D McKay correspondence and equivariant K-theory.

While our main focus will lie with terminal singularities, it will be nonetheless worthwhile to also independently and as a baseline for comparison with the terminal case, consider non-terminal isolated $\mathbb{C}^4/\Gamma$ orbifolds which admit crepant resolutions, such as $\mathcal{O}_{\mathbb{P}^3}(-4)\rightarrow \mathbb{C}^4/\Z_4(1,1,1,1)$, and also non-terminal non-isolated $\mathbb{C}^4/\Gamma$ orbifolds which admit both resolutions and deformations. In the non-terminal case, in the context of string backgrounds, we ever only consider geometries with all non-terminal real codimension-8 singularities resolved as valid string backgrounds as it is believed that vanishing 6-cycles generate potentials whereby the singular limit is physically ill-defined \cite{Gukov:1999ya}.

\subsection{McKay Correspondence and Equivariant K-theory}
\label{sec:math}

We now review the 4D McKay correspondence, the equivariant K-theory ring, and the Chen-Ruan orbifold cohomology ring of $X=\mathbb{C}^4/\Gamma$. As any 2D degrees of freedom at the tip of the orbifold are relative to the remaining geometry we will also be interested in similar discussion for the link $\partial X =S^7/\Gamma$ in preparation for a symmetry theory and inflow discussion.

In the most basic cases McKay correspondences relate the representation theory of $\Gamma$ to the geometry and topology of a (crepant resolution) of $\mathbb{C}^n/\Gamma$. Here, for fourfolds $n=4$ we take, by the crepant resolution conjecture \cite{Bryan2006TheCR} Chen-Ruan orbifold cohomology to capture relevant topological structures in general. After complexification, the delocalized Chern character results in an additive isomorphism \cite{Hu:2013}
\be
K^0_\Gamma(\mathbb{C}^4)\otimes_{\Z} \mathbb{C} \cong H^{\text{even}}_{\text{CR}}(\mathbb{C}^4/\Gamma;\mathbb{C})\,.
\ee
This isomorphism does not in general intertwine the ordinary K-theory product with the Chen-Ruan product. Our main interest here will lie with integral structures, in particular torsion and extension structures in the K-theory of the asymptotic boundary, which are lost upon complexification.

Given the above relation of structures we start with complex equivariant K-theory \cite{Atiyah1989}. As the contraction of $\mathbb{C}^4$ to the origin is equivariant we have 
\begin{equation}
 K^0_\Gamma(\mathbb{C}^4)\cong K^0_\Gamma(\mathrm{pt})\cong R(\Gamma)\,,
 \qquad K^1_\Gamma(\mathbb{C}^4)=0\,,
 \label{math:representation-ring}
\end{equation}
where $R(\Gamma)$ is the complex representation ring, and therefore equivariant K-theory plays the representation theoretic role in the correspondence. The group of compactly supported K-theory classes is also isomorphic to $R(\Gamma)$, by the equivariant Thom isomorphism. These are two different copies of the representation ring, and the map $E_\Gamma$ which forgets compact support is not the identity. Rather it fits into the exact sequence \cite{Atiyah1989}
\begin{equation}
 0\rightarrow K^1_\Gamma(S^7)
 \rightarrow R(\Gamma)
 \xrightarrow{\ E_\Gamma\ }R(\Gamma)
 \rightarrow K^0_\Gamma(S^7)\rightarrow0\,,
 \label{math:euler-sequence}
\end{equation}
which we in practice will study via McKay quivers \cite{McKay1980}. In particular, we have
\begin{equation}
K^0_\Gamma(S^7)
      =\mathrm{coker}\,E_\Gamma\,.
 \label{math:defect-group}
\end{equation}
For a free action equivariant bundles descend to bundles on $S^7/\Gamma$, i.e., $K^i_\Gamma(S^7)\cong K^i(S^7/\Gamma)$. Equation \eqref{math:euler-sequence} itself does not require freeness and will also provide a direct computation when the link has singular strata. 

To introduce the McKay quivers, let $S=\mathrm{Sym}(Q^*)$ be the coordinate ring of $Q=\mathbb{C}^4$. The origin is cut out by the coordinate functions, whose Koszul resolution is
\begin{equation}
 0\rightarrow S\otimes\Lambda^4Q^*
 \rightarrow S\otimes\Lambda^3Q^*
 \rightarrow\cdots\rightarrow S\otimes Q^*
 \rightarrow S\rightarrow\mathbb C_0\rightarrow0\,.
 \label{math:koszul}
\end{equation}
The differentials are multiplication by these functions with the Koszul signs. Away from the origin this complex is exact, and hence it defines a compactly supported class. Forgetting its support leaves the alternating sum of its bundles and one therefore obtains the Euler class and associated endomorphism
\begin{equation}
 e_\Gamma=\lambda_{-1}(Q^*)=
 \sum_{k=0}^4(-1)^k[\Lambda^kQ^*],
 \qquad E_\Gamma(v)=e_\Gamma\otimes v\,.
 \label{math:euler-map}
\end{equation}

To make this more explicit, let $\rho_0=\mathbf1,\rho_1,\ldots,\rho_{r-1}$ denote the irreducible representations of $\Gamma$. Associating to these equivariant bundles $\rho_k\oplus \mathbb{C}^4$ we have that tensoring by $Q$ has integer coefficients in this basis, and the exterior powers in \eqref{math:euler-map} give
\begin{equation}
 (E_\Gamma)_{ij}
 =\sum_{k=0}^4(-1)^k
 \dim\mathrm{Hom}_\Gamma(\rho_i,\Lambda^kQ^*\otimes\rho_j)\,.
 \label{math:euler-matrix}
\end{equation}
Since $\det Q=\mathbf1$, the terms of degrees $k$ and $4-k$ are dual. In particular, $e_\Gamma^*=e_\Gamma$ and $E_\Gamma$ is symmetric in the orthonormal representation basis. This is the four-complex-dimensional Euler form. It contains the $\Lambda^2 Q$ contribution in addition to the two conjugate arrow representations, which result in different types of arrows and multiplets in the associated McKay quivers and quiver gauge theories.

To make this even more explicit, and provide details for computing $(E_\Gamma)_{ij}$, we note that starting from \eqref{math:euler-map} and stripping off $S$ from \eqref{math:koszul} we may consider \cite{ito1998mckaycorrespondencehilbertschemes}
\be
 \Lambda^0 Q \rightarrow  \Lambda^1 Q \rightarrow \Lambda^2 Q  \rightarrow \dots  \rightarrow  \Lambda^k Q\rightarrow \dots \rightarrow \Lambda^{n-1} Q\rightarrow \Lambda^n Q\,,
\ee
which for $Q=\mathbb{C}^n$ with $\Gamma\subset SU(n)$ and for $n=2,3,4$ explicitly reads
\be\ba
&\mathbf{1}\rightarrow \mathbf{2} \rightarrow \mathbf{1}\, ,\\
&\mathbf{1}\rightarrow \mathbf{3} \rightarrow \overline{\mathbf{3}}  \rightarrow \mathbf{1}\, ,\\
&\mathbf{1}\rightarrow \mathbf{4} \rightarrow \mathbf{6} \rightarrow \overline{\mathbf{4}}  \rightarrow \mathbf{1}\,, \\
\ea \ee
in standard physicist's notation. We are interested in the last case and gave the other two cases for lower-dimensional contexts. From here we decompose each entry of these sequences with respect to the irreducible representations $\rho_i$ of $\Gamma$ as
\be
\rho_i\otimes \Lambda^k Q\cong \bigoplus_j a_{ij}^{( \Lambda^k Q)}\rho_j\,,
\ee
and then compute the Euler character
\be\label{eq:DelBar}
 (E_\Gamma)_{ij}^{(n)} \equiv\sum_{k=0}^n(-1)^k a_{ij}^{ (\Lambda^k Q)}\,.
\ee
Explicitly for the cases $n=2,3,4$ one has
\be\ba
 (E_\Gamma)_{ij}^{(2)} &=2\delta_{ij} -  a_{ij}^{\bf{2}} \,, \\
(E_\Gamma)_{ij}^{(3)} &=a_{ji}^{\bf{3}}-a_{ij}^{\bf{3}}\,,\\
 (E_\Gamma)_{ij}^{(4)} &= 2\delta_{ij} -  a_{ij}^{\bf 4} - a_{ji}^{\bf 4}+ a_{ij}^{\bf 6}\,,
\ea \ee
where we used $ a_{ij}^{\bf{3}}= a_{ji}^{ \bf{\overline 3}}$ in the second line and $ a_{ij}^{\bf{4}}= a_{ji}^{ \bf{\overline 4}}$ in the third line. Throughout we will write $ (E_\Gamma)_{ij}^{(4)}\equiv  (E_\Gamma)_{ij}$ when discussing terminal fourfold singularities, and here simply call attention to the pairing for the case of ADE singularities ($n=2$) and Calabi-Yau threefold singularities $\mathbb{C}^3/\Gamma$ being the well-known Cartan matrix and the anti-symmetrized adjacency matrix of the McKay quiver \cite{Closset:2019juk} respectively.

For Calabi-Yau twofolds and threefolds the McKay correpondence related cohomology groups of the resolutions with group theoretic data \cite{GonzalezSprinbergVerdier1983, ItoReid1996, BridgelandKingReid2001,Tian:2021cif}. This no longer holds in a controlled manner for fourfolds, even when resolutions exist.\footnote{What does hold \cite{McLeanRitter2023} is that given $X=\mathbb{C}^4/\Gamma$ with crepant resolution $\widetilde{X}$, then 
\be
\text{dim}_{\mathbb{C}}\;\!H^n(\widetilde{X};\mathbb{C})=\#\{ [\gamma]\in \text{Conj}(\Gamma)\,|\, 2\iota(\gamma)=n\}\,.
\ee} The group $K^0_\Gamma(\mathbb{C}^4)$ is free and therefore it is more striking to diagnose this using the full sequence \eqref{math:euler-sequence} and in particular  $K^0_\Gamma(S^7)$. For example, we find in the isolated cyclic case $\Gamma\cong \Z_N$ the groups
\be\label{eq:Abelian}
\text{Coker}(E_{\Z_N})\cong K^0_{\Z_N}(S^{7}) \cong \begin{cases}  \Z\oplus \Z_{N/6}\oplus \Z_{N/2}\oplus \Z_{12N}\qquad \text{if $2\,|\,N$ and  $3\,|\,N$,} \\  \Z\oplus \Z_{N/3}\oplus \Z_{N}\oplus \Z_{3N} \qquad ~~~ \text{if $2\!\not{|}\,N$ and  $3\,|\,N$,}  \\  \Z\oplus  \Z_{N/2}\oplus \Z_{N/2}\oplus \Z_{4N}  \qquad~  \text{if $2\,|\,N$ and  $3\!\not{|}\,N$,}  \\  \Z\oplus  \Z_{N}\oplus \Z_{N}\oplus \Z_{N}  \qquad  \qquad\text{if $2\!\not{|}\,N$ and  $3\!\not{|}\,N$,}  \end{cases}
\ee
irrespective of the weights. When $N$ is divisible by $2$ or $3$ then $ K^0_{\Z_N}(S^{7})$ does not equal the sum of even cohomology groups of $S^7/\Z_N$. We have mismatches in the extension structures from the torsion subgroup. Mathematically, $2$ and $3$ are privileged as we have
{\renewcommand{\arraystretch}{1.25} \be
\text{Tor}\,\text{Coker}(E_{\Gamma})\cong \frac{\Z\oplus \Z\oplus \Z}{\text{Im}\,M}\,, \qquad M=\left(\begin{array}{ccc} N & \frac{N(N-1)}{2} & \frac{N(N-1)(N-2)}{6} \\ 0 & N & \frac{N(N-1)}{2} \\ 0 & 0 & N \end{array}\right)\,,
\ee}

\noindent where we explain in appendix \ref{app:Kth} using Atiyah's representation ring argument \cite{Atiyah1966Power} which also captures the extension structure from a cohomology perspective. The origin of these mismatches lies with the extension problems of the Atiyah-Hirzebruch spectral sequence. For a smooth link $\partial X=S^7/\Gamma$ this takes the form
\be
E_2^{p,q}=H^p(\partial X;K^q(\mathrm{pt})) \quad\Longrightarrow\quad K^{p+q}(\partial X)\,.
\ee
The spectral sequence induces the skeletal filtration
\be\label{eq:Filtration}
K^0(\partial X)=F^0K^0(\partial X)\supset F^1K^0(\partial X)
\supset F^2K^0(\partial X)\supset\dots\,,
\ee
where $F^kK^0(\partial X)$ is the kernel of the restriction map from $\partial X$ to its $(k-1)$-skeleton. For the smooth spherical space forms under consideration the spectral sequence collapses, giving the associated graded group
\be
\mathrm{gr}_F K^0(\partial X)
\cong\bigoplus_{j=0}^3 H^{2j}(\partial X;\Z)\,.
\ee
However, the extensions relating successive quotients of the filtration need not split. It is precisely these non-trivial extension structures which distinguish the K-theory groups in \eqref{eq:Abelian} from the corresponding sums of cohomology groups, and whose physical interpretation in terms of D-brane annihilation processes we discuss in section~\ref{sec:DefectData}. We list analogous results for non-cyclic terminal singularities in table~\ref{tab:noncyclic-links}.

\begin{table}[t]
\centering
\small
\setlength{\tabcolsep}{3pt}
\renewcommand{\arraystretch}{1.32}
\begin{tabular*}{\linewidth}{@{\extracolsep{\fill}}lccc@{}}
\hline
$\Gamma$ & $Q=\C^4$ & $K^0_\Gamma(S^7)$ & $H^{\mathrm{ev}}(S^7/\Gamma;\Z)$ \\
\hline
$\mathrm{Dic}_n$, $n$ even & $V\oplus V$
 & $\Z\oplus\Z_4^2\oplus\Z_{4n}$
 & $\Z\oplus\Z_2^4\oplus\Z_{4n}$ \\
$\mathrm{Dic}_n$, $n$ odd & $V\oplus V$
 & $\Z\oplus\Z_2^2\oplus\Z_{16n}$
 & $\Z\oplus\Z_4^2\oplus\Z_{4n}$ \\
$2T$ & $V\oplus V$
 & $\Z\oplus\Z_3\oplus\Z_{72}$
 & $\Z\oplus\Z_3^2\oplus\Z_{24}$ \\
$2O$ & $V\oplus V$
 & $\Z\oplus\Z_4\oplus\Z_{48}$
 & $\Z\oplus\Z_2^2\oplus\Z_{48}$ \\
$2I$ & $V\oplus V$
 & $\Z\oplus\Z_{120}$
 & $\Z\oplus\Z_{120}$ \\
\hline
\end{tabular*}
\caption{Boundary K-theory and integral even cohomology for isolated
terminal quotients $\C^4/\Gamma$. We write $H^{\mathrm{ev}}(Y;\Z)=\bigoplus_{j=0}^3 H^{2j}(Y;\Z)$ and denote by $V$ the defining doublet representation of the indicated binary subgroup
of $SU(2)$. We denote by $\mathrm{Dic}_n$ the binary dihedral group of order $4n$
with $n\geq 2$, and by $2T,2O,2I$ the binary tetrahedral, octahedral
and icosahedral groups, respectively.  }
\label{tab:noncyclic-links}
\end{table}

In the above setting, we will be interested in the natural pairing induced by $E_\Gamma$ on
\be
\text{Tor}\,\text{Coker}(E_\Gamma)
\cong\text{Tor}\,\bar K^0_\Gamma(S^7)\,.
\ee
Let us first focus on isolated singularities. The Euler map $E_\Gamma$ has a one-dimensional kernel generated by the regular representation $\mathrm{Reg}$ of $\Gamma$. Further, the image of $E_\Gamma$ lies in the lattice of virtual representations of rank zero. We therefore introduce the two lattices
\be
\Lambda_\Gamma=R(\Gamma)/\Z[\mathrm{Reg}]\,,
\qquad
\Lambda_\Gamma^*=\ker\lb\dim:R(\Gamma)\rightarrow\Z\rb,
\ee
which are dual with respect to the representation theoretic pairing $\langle\rho_i,\rho_j\rangle_\Gamma=\delta_{ij}$, as follows from $\langle\mathrm{Reg},\rho_i\rangle_\Gamma=\dim(\rho_i)$. From \eqref{math:euler-sequence} we then extract the short exact sequence
\be\label{eq:KPresentation}
0\rightarrow\Lambda_\Gamma\xrightarrow{\,K\,}
\Lambda_\Gamma^*\rightarrow
\mathrm{Tor}\,\bar K^0_\Gamma(S^7)\rightarrow0\,,
\ee
where $K$ is the map induced by $E_\Gamma$. In the respective dual bases
\be
\beta_i=[\rho_i]\in\Lambda_\Gamma\,,
\qquad
\alpha^i=\rho_i-\dim(\rho_i)\mathbf1
\in\Lambda_\Gamma^*\,,
\ee
with $i=1,\dots,r-1$, the matrix $K$ is obtained from $E_\Gamma$ by deleting the row and column associated with the trivial representation. Geometrically, restricting to rank-zero classes on the boundary removes the net charge associated with branes wrapping the entire boundary $\partial X$. The pairing \eqref{eq:bulk} thus generalizes the linking pairing between proper codimension cycles, incorporating the K-theoretic extension structures discussed above. We discuss its physical relevance for defect and symmetry operators constructed from D-branes in section~\ref{sec:DefectData}.

The matrix $K$ is non-degenerate, for isolated singularities, and its inverse defines a pairing on rank-zero virtual representations modulo the image of $K$. Denoting representatives by $\bar\rho=q_i\alpha^i$ and $\bar\sigma=q'_i\alpha^i$, we have the pairing
\be\label{eq:bulk}
\ba
\ell:\text{Tor}\,\bar K^0_\Gamma(S^7)
\times\text{Tor}\,\bar K^0_\Gamma(S^7)
&\rightarrow\Q/\Z\,,\\
([\bar\rho],[\bar\sigma])
&\mapsto q_i(K^{-1})^{ij}q'_j
\quad\mathrm{mod}\,1\,.
\ea
\ee

We can further express the pairing \eqref{eq:bulk} explicitly with respect to data of the asymptotic boundary $\partial X=S^7/\Gamma$. For this, note that the character transform diagonalizes the Euler map $E_\Gamma$, with eigenvalues
\be
e_\Gamma(g)=\det_Q(1-g^{-1})\,.
\ee
For isolated singularities this expression vanishes precisely for $g=1$, which also establishes that $\ker E_\Gamma=\Z[\mathrm{Reg}]$. Inverting the Euler map over $\Q$ modulo its kernel, the pairing \eqref{eq:bulk} evaluates to
\be\label{eq:explitict}
\ell([\bar\rho],[\bar\sigma])
=\frac{1}{|\Gamma|}\sum_{g\neq1}
\frac{{\chi_{\bar\rho}(g)}^*
\chi_{\bar\sigma}(g)}
{\det_Q(1-g^{-1})}
\quad\mathrm{mod}\,1\,.
\ee
Comparing this expression with the character formula for the $\eta$-invariant of the Dirac operator on $S^7/\Gamma$ twisted by a flat bundle \cite{Gilkey1984,Degeratu:2008}, we obtain
\be\label{eq:linkingpairing}
\ba
\ell:\mathrm{Tor}\,\bar K^0(\partial X)
\times\mathrm{Tor}\,\bar K^0(\partial X)
&\rightarrow\Q/\Z\,,\\
\ell(\bar V,\bar W)
&=\frac12\eta_{\;\!\bar V^\vee\otimes\bar W}(\partial X)
\quad\mathrm{mod}\,1\,,
\ea
\ee
where $\bar V,\bar W$ are the virtual flat bundles associated to the rank-zero virtual representations $\bar\rho,\bar\sigma$ and $\vee$ denotes dualization. 

This can be understood more generally in the context of orbifold index theory. For this, consider the compact orbifold $X_R=B_R^8/\Gamma$ obtained by truncating the cone $X$, equipped with a metric of product form near its boundary. The orbifold generalization of the Atiyah-Patodi-Singer index theorem \cite{AtiyahPatodiSinger1975II,AtiyahPatodiSinger1976III, Farsi2007,Goette2010} reads
\be\ba
\mathrm{Index}_{\mathrm{APS}}(D_U^+)
&=\int_{X_R}\mathrm{ch}(U)\widehat A(TX_R)
+\frac{1}{|\Gamma|}\sum_{g\neq1}
\frac{\chi_U(g)}{\det_Q(1-g^{-1})}\\
&\quad-\frac12\lb
\eta_U(\partial X_R)+h_U(\partial X_R)
\rb\,,
\ea\ee
where $D_U^+$ is the chiral Dirac operator twisted by the flat orbifold bundle $U$, and we have used the canonical Calabi-Yau spin lift. Compared to the usual APS index theorem, the second term accounts for the contributions of the non-trivial components of the inertia orbifold, which for isolated singularities are supported entirely at the origin.

For the rank-zero virtual flat bundle $U=\bar V^\vee\otimes\bar W$, understood to extend over $X_R$ via the associated virtual representation, the untwisted contribution vanishes since $\mathrm{ch}(U)=0$ as a differential form. Furthermore, the positive scalar curvature of the round boundary implies $h_U(\partial X_R)=0$ by the Lichnerowicz formula. By integrality of the index, we can therefore trade the orbifold fixed-point contributions for the boundary $\eta$-invariant modulo one, recovering the equality of \eqref{eq:explitict} and \eqref{eq:linkingpairing}.

The pairing $\ell$ is computed for example with respect to the canonical representatives $\bar V=V - \text{rk}(V)\mathbf{1}$ and  $\bar W=W - \text{rk}(W)\mathbf1$, where $\mathbf1$ denotes the trivial line bundle, by expanding 
\be
\begin{aligned}
\ell(\bar V,\bar W)
=\frac12\bigl(
&\eta_{V^\vee\otimes W}
-\mathrm{rk}(W)\eta_{V^\vee}-\mathrm{rk}(V)\eta_W
+\mathrm{rk}(V)\mathrm{rk}(W)\eta_{\mathbf1}
\bigr)
\quad\mathrm{mod}\ 1\,.
\end{aligned}
\ee
The individual $\eta$-invariants are then straightforwardly evaluated \cite{Degeratu:2008}. For example, when $\Gamma\cong \Z_N$ acts freely on $S^7$ with weights $w_k$ and which $\mb{C}^4/\Gamma$ is isolated, the $\eta$-invariant is evaluated directly using 
\be\label{eq:eta}
\eta^{}_{\;\!L_Q}(S^7/\Z_N)=\frac{2}{N}\sum_{m=1}^{N-1}\frac{1}{1-\omega^{-m w_1 }}\frac{1}{1-\omega^{-m w_2 }}\frac{1}{1-\omega^{-m w_3 }}\frac{1}{1-\omega^{-m w_4 }}\,\omega^{Qm}\,,
\ee
where $\omega=\exp(2\pi i/N)$ and $Q$ labels the charge or holonomy for the line bundle $L_Q$ \cite{Degeratu:2008, Cvetic:2025lat}. For non-isolated singularities the summands in \eqref{eq:eta} corresponding to elements with fixed points are simply dropped \cite{Degeratu:2008}.

Finally, we give the definition of the Chen-Ruan (CR) orbifold cohomology groups \cite{Chen:2000cy}. They are targets of the natural Chern character maps from equivariant K-theory. For general global orbifolds $Z=Y/\Gamma$  we denote by $Y_\gamma$ the fixed point set of $\gamma$ on $Y$. Then, denoting the centralizer of $\gamma$ by $C(\gamma)$, Chen-Ruan orbifold cohomology groups are defined as the cohomology groups of the inertia stack
\be
I Z= \bigsqcup_{[\gamma]\in \text{Conj}(\Gamma)} Y_\gamma/C(\gamma)\,, 
\ee
or equivalently as a direct sum over conjugacy classes of ordinary cohomology groups
\be
H^{p,q}_{\text{CR}}(Z;\C)=\bigoplus_{[\gamma]} H^{p-\iota(\gamma),q- \iota(\gamma)}(Y_\gamma/C(\gamma);\C)\,.
\ee 
We refer to \cite{Braeger:2025rov} for further physical elaboration. One computational utility of this orbifold cohomological perspective lies with organizing the equivariant K-theory of the boundary $\partial X=S^7/\Gamma$. Indeed, the delocalized Chern character gives an additive isomorphism
\be
K^0_\Gamma(S^7)\otimes_\Z\C
\cong
\bigoplus_{[\gamma]\in\mathrm{Conj}(\Gamma)}
H^{\mathrm{even}}\bigl(S^7_\gamma/C(\gamma);\C\bigr).
\ee
This determines the free rank and rational structure of equivariant K-theory from the fixed-point sectors. The integral torsion and its extension structure are not captured by this isomorphism and are instead determined by the equivariant Euler sequence \eqref{math:euler-sequence}.

Nonetheless, the above structure informs efficient computations even over $\Z$. Let us consider the case of cyclic quotients $\Gamma\cong\Z_N$. While the fixed-point decomposition does not in general lift to an integral decomposition of the equivariant K-theory group, it admits a prime-local refinement. For this, given a prime $p$ dividing $N$, write
\be
N=p^a m\,,\qquad \mathrm{gcd}(p,m)=1\,,
\qquad
\Gamma=P_p\times H_p\,,
\ee
where $P_p\cong\Z_{p^a}$ and $H_p\cong\Z_m$. We denote localization at prime $p$ by $A_{(p)}=A\otimes_\Z\Z_{(p)}$. As $m$ is invertible in $\Z_{(p)}$, the Chinese remainder theorem gives the decomposition
\be
R(\Gamma)_{(p)}
\cong
\bigoplus_{d\mid m}
R(P_p)_{(p)}\otimes_{\Z_{(p)}}
\Z_{(p)}[\zeta_d]\,,
\ee
where $\zeta_d$ denotes a primitive $d$-th root of unity. Let $t,s$ generate the character groups of $P_p$ and $H_p$ respectively, such that the defining representation $Q$ decomposes as
\be
Q=\bigoplus_{i=1}^4 t^{u_i}s^{v_i}\,.
\ee
In the summand labelled by $d$ the Euler map \eqref{math:euler-map} is multiplication by $\prod_{i=1}^4(1-t^{-u_i}\zeta_d^{-v_i})$. As $d$ is coprime to $p$, the factors $1-\zeta_d^{-v_i}$ are units whenever $\zeta_d^{v_i}\neq1$. Furthermore, $(t-1)$ is nilpotent modulo $p$, since $t^{p^a}=1$. Consequently, all Euler factors for which $\zeta_d^{v_i}\neq1$ are units and do not contribute to the cokernel. The remaining factors give precisely the Euler map associated to the $P_p$-action on the fixed subspace $Q^{\Z_d}$, where $\Z_d\subset H_p$.

Applying the Euler sequence \eqref{math:euler-sequence} to each summand, and using that $\Z_{(p)}[\zeta_d]$ is a free $\Z_{(p)}$-module of rank $\varphi(d)$, we obtain an isomorphism of $\Z_{(p)}$-modules
\be\label{eq:prime-local}
K^0_\Gamma(S^7)_{(p)}
\cong
\bigoplus_{h\in H_p}
K^0_{P_p}(S^7_h)_{(p)}\,.
\ee
Here we have used that there are $\varphi(d)$ elements of order $d$ in $H_p$, where $\varphi$ is Euler's totient function. Therefore, upon localizing at $p$, we can separate the twisted sectors associated to elements of order coprime to $p$, retaining the K-theory with respect to the residual $p$-group.

For Calabi-Yau fourfold quotients this decomposition simplifies further. As $\Gamma\subset SU(4)$, the non-trivial fixed loci $S^7_h$ are either copies of $S^1$ or $S^3$. The corresponding equivariant K-theory groups can be evaluated explicitly. In the case of $S^1$, the Euler sequence identifies the free contribution
\be
K^0_{P_p}(S^1) \cong \Z^{p^b}\,,
\ee
with $p^b=\mathrm{gcd}(p^a,u)$, where $t^u$ defines the $P_p$-action on $S^1$. In the case of $S^3$ let the $P_p$-action be specified by two characters $t^{u_1},t^{u_2}$ and write $p^{b_i}=\mathrm{gcd}(p^a,u_i)$ with $b_1\leq b_2$.  The Euler sequence then identifies the contribution
\be
K^0_{P_p}(S^3) \cong \Z^{p^{b_2}} \oplus \lb\Z_{p^{a-b_2}}\rb^{p^{b_1}}.
\ee

These factors admit a direct geometric interpretation. For each $\gamma\in\Gamma$ with non-empty fixed locus $S^7_\gamma$, denote by $\Gamma_{\mathrm{fix}}^{(\gamma)}$ the subgroup of $\Gamma$ generated by elements with fixed points on $S^7_\gamma$, and set
\be
N_\gamma=
|\Gamma/\Gamma_{\mathrm{fix}}^{(\gamma)}|\,.
\ee
In the above three-dimensional example, $p^{b_1}$ counts the elements of $P_p$ acting trivially on the entire fixed locus, while $p^{b_2}$ is the order of the subgroup of $P_p$ generated by elements with fixed points on it. In particular, for each $h\in H_p$ with $S^7_h\cong S^3$, there are $p^{b_1}$ elements $\gamma=hg$, with $g\in P_p$, for which $S^7_\gamma=S^7_h$. For all these elements the $p$-primary part of $N_\gamma$ is $p^{a-b_2}$. We can therefore organize the torsion contributions of the lower-dimensional fixed loci directly in terms of elements $\gamma\in\Gamma$.

Collecting the contributions across all primes, we arrive at the following decomposition as abelian groups for arbitrary cyclic Calabi-Yau fourfold quotients:
\be\label{eq:quickndirty}
\ba
K^0_\Gamma(S^7)\cong {}&
\Z^{f} \oplus \lb  \bigoplus_{p\mid N} \mathrm{Tor}\,K^0_{P_p}(S^7)\rb  \oplus \lb \bigoplus_{p\mid N} \bigoplus_{\substack{\gamma\notin P_p\\[0.2em] S^7_\gamma\:\!\cong\:\! S^3}} \Z_{p^{\nu_p(N_\gamma)}}\rb,
\ea
\ee
where $\nu_p(N_\gamma)$ denotes the exponent of the prime $p$ in the prime factorization of $N_\gamma$ and $f$ counts the elements of $\Gamma$ with non-empty fixed locus on $S^7$, including the identity. Here the free rank follows from the delocalized Chern character, and the torsion subgroups are reconstructed from their $p$-primary components. No torsion occurs at primes not dividing $N$, as follows from the same localization argument with $P_p$ trivial.

Interestingly, the lower-dimensional fixed loci contribute to \eqref{eq:quickndirty} analogously to the cohomological computations of \cite{Braeger:2025rov}. Indeed, for $S^7_\gamma\cong S^3$ one has
\be
\mathrm{Tor}\,H^{\mathrm{even}}
(S^7_\gamma/\Gamma;\Z)
\cong\Z_{N_\gamma}\,.
\ee
To see this, note that after removing the ineffective kernel of the action, the stabilizers act by separate rotations of the two complex coordinates. Quotienting by the subgroup generated by these stabilizers gives another three-sphere, on which the remaining cyclic group of order $N_\gamma$ acts freely. The additional K-theoretic extension structures are thus encoded in the untwisted contributions with respect to the prime-local decompositions \eqref{eq:prime-local}.

A final simplification arises when $N$ is square-free. Then the groups $P_p$ are of prime order, and their actions on $S^7$ are either free or admit an invariant complex direction. In the latter case the Euler map vanishes and there is no torsion. Denoting by $\Gamma^{(\gamma)}_{\mathrm{free}}$ the complementary subgroup to $\Gamma_{\mathrm{fix}}^{(\gamma)}$ in $\Gamma$, acting freely on $S^7_\gamma$, we can then reorganize \eqref{eq:quickndirty} as
\be\label{eq:quickndirty-squarefree}
K^0_\Gamma(S^7)
\cong K^0(S^7/\Gamma^{(1)}_{\mathrm{free}})
\oplus \lb \bigoplus_{\gamma\neq1} H^{\mathrm{even}}(S^7_\gamma/\Gamma^{(\gamma)}_{\text{free}};\Z)\rb, \qquad \Gamma=\Gamma^{(\gamma)}_{\mathrm{free}}\times \Gamma_{\mathrm{fix}}^{(\gamma)}\,.
\ee
In obtaining this expression we have used that for $\gamma\in P_p$, $\gamma\neq1$, with non-empty fixed locus, the group $P_p$ is contained in $\Gamma_{\mathrm{fix}}^{(\gamma)}$, such that $p$ does not divide $N_\gamma$. Compared to the cohomological description, the K-theoretic modification lies entirely in the untwisted contribution. For more general cyclic quotients \eqref{eq:quickndirty} captures the integral extension structures. 


{\bf Examples}: We close this section with two examples. As a first example we step through the various quantities introduced above for $X=\mathbb{C}^4/\Z_2(1,1,1,1)$. The age of the trivial and non-trivial element are $0$ and 2 respectively. The non-trivial Chen-Ruan orbifold cohomology groups are $H^{0,0}_{\text{CR}}(X;\C)\cong \mathbb{C}$ and $H^{2,2}_{\text{CR}}(X;\C)\cong \mathbb{C}$, the latter is contributed by the isolated fixed point. The sequence \eqref{math:euler-sequence} evaluates to
\be
0\rightarrow \Z \rightarrow \Z^2\rightarrow \Z^2\rightarrow \Z\oplus \Z_8\rightarrow 0\,, \qquad (E_{\Z_2})_{ij}=\left( \begin{array}{cc} 8 & -8 \\ -8 & 8 \end{array} \right)\,.
\ee
We have $\bar K^0(\partial X)\cong\Z_8$, generated by $x_1=L_1-1$, where $L_1$ denotes the non-trivial flat line bundle on $\partial X=\mathbb{RP}^7$. Since $L_1^\vee=L_1$, the self-linking pairing evaluates to
\be\ba\label{eq:selflink}
\ell(x_1,x_1)
&=\frac12\lb
\eta_{L_1^\vee\otimes L_1}
-\eta_{L_1^\vee}
-\eta_{L_1}
+\eta_{\mathbf{1}}\rb\\
&=\frac12\sum_{m=1}^{1}
\frac{2-(-1)^m-(-1)^{-m}}
{\prod_{k=1}^4(1-(-1)^{-m})}=\frac12\times\frac{4}{2^4}
=\frac18\qquad\mathrm{mod}\ 1\,.
\ea\ee
In the reduced presentation \eqref{eq:KPresentation} we have $K=(8)$ and $x_1$ is represented by the generator $\alpha^1=\rho_1-\mathbf1$ of $\Lambda_{\Z_2}^*$. Consequently, from \eqref{eq:bulk} we again obtain
\be
\ell(x_1,x_1)=\frac18\quad\mathrm{mod}\,1\,.
\ee

There are no twisted sector contributions as in \eqref{eq:quickndirty} as $\mathbb{RP}^7$ is smooth. We therefore also give an example to demonstrate the computational utility of Chen-Ruan orbifold cohomology. As example we consider the equivariant K-theory groups of $\partial X=S^7/\Z_{210}$, the asymptotic boundary of $\mathbb{C}^4/\Z_{210}$,  where $\Z_{210}$ of order $210=2\times 3\times 5\times 7$ acts with weight vector $(5,205,7,203)$ and is square-free. We have $\Gamma\subset SU(4)$ and, using Mathematica, computed
\be\label{eq:screening}
\text{Coker}(E_{\Z_{210}})\cong \Z^{11} \oplus  \Z_2^{10}\oplus \Z_8 \oplus \Z_3^{11}\oplus \Z_9 \oplus \Z_5^6\oplus \Z_7^4 \,.
\ee

Next, we discuss the computation of this result employing the orbifold (co)homology groups and equivariant K-theory of $\partial X=S^7/\Z_{210}$ following \eqref{eq:quickndirty-squarefree}. Besides computational efficiency, this latter approach also demonstrates the advantage that, unlike in the screening computation \eqref{eq:screening}, we can keep track of the geometric origins of various factors.

To proceed then, first note that the weights satisfy $\text{gcd}(5,210)=\text{gcd}(205,210)=5$ and $\text{gcd}(7,210)=\text{gcd}(203,210)=7$ and therefore the subgroup of $\Gamma\cong \Z_{210}$ generated by elements with fixed points is
\be
\Gamma_\text{fix}^{(1)}\cong \Z_5\times \Z_7\,.
\ee
However, note that $\gamma=(\gamma_1,\gamma_2)\in \Gamma_\text{fix}^{(1)}$ has fixed points on $S^7$ only when one of $\gamma_1,\gamma_2$ vanishes. Overall, there are therefore $5+7-1=11$ elements with non-empty fixed point set giving
\be
\text{Free}\,K^0_{\Z_{210}}(S^7)\cong \Z^{11}\,.
\ee
All non-trivial fixed loci are copies of $S^3\subset S^7$ and the coarse inertia stack is therefore
\be
I\partial X= S^7/\Z_{210}(5,205,7,203)\sqcup \lb S^3/\Z_{30}(1,29)\rb^{\sqcup \;\!6}\sqcup  \lb S^3/\Z_{42}(1,41)\rb^{\sqcup \;\!4}\,,
\ee
where the quotient groups are the relevant faithfully acting subgroups of $\Z_{210}$. Next, we have $\Gamma^{(1)}_{\text{free}}\cong \Z_6$, and the untwisted sector gives, according to \eqref{eq:Abelian} and  \eqref{eq:quickndirty-squarefree}, the contribution
\be
 \Z_3\oplus \Z_{72}\cong \text{Tor}\, K^0_{\Z_6}(S^{7})\,.
\ee
The actions of the subgroups $\Z_{30},\Z_{42}$ are both fixed point free on the $S^3$'s fixed by $\Z_7,\Z_5\subset \Gamma_{\text{fix}}^{(1)}$ respectively. Therefore the twisted sectors associated with the conjugacy classes $[(\gamma_1,0)]$ and $[(0,\gamma_2)]$ respectively contribute $\Z_{42}$ and $\Z_{30}$ for any value of $\gamma_1,\gamma_2\neq 0$. Overall, upon reshuffling prime factors, we match \eqref{eq:screening} with
\be
K^0_{\Z_{210}}(S^7)\cong \Z^{11}\oplus \Z_3\oplus \Z_{72}\oplus \Z_{30}^6\oplus \Z_{42}^4\,.
\ee

\subsection{Defect and Symmetry Operators}
\label{sec:DefectData}


D-branes and closed strings contribute localized 2D degrees of freedom for IIA or IIB string theory on $\mathbb{R}^{1,1}\times X$ with $X=\mathbb{C}^4/\Gamma$. While Chen-Ruan orbifold cohomology geometrizes the perturbative closed-string RR sector, equivariant K-theory captures both its integral flux quantization and the charges of D-branes. We now discuss the physics of the non-trivial extension structures, encountered concretely in \eqref{eq:Abelian}, at the level of the defect group \cite{DelZotto:2015isa, Morrison:2020ool, Albertini:2020mdx} and discuss degrees of freedom associated to compactly supported K-theory classes.

We begin by clarifying how we connect to the geometric structures of the extra-dimensional geometry $X$. Note, the background $X$ is purely geometric and therefore the RR gauge fields are described by differential K-theory\cite{Freed:2000tt, Freed2002Dirac, MooreWitten2000, SzaboValentino2010} (away from singularities). Compared to topological K-theory, differential K-theory additionally captures the RR field strengths and the holonomies of flat RR potentials. This refinement is required to globally give the couplings of RR fields to D-branes and the associated Aharonov-Bohm phases, including those involving torsion charges. Notably, being a refinement, the underlying topological K-theory classes, and in particular their non-trivial integral extension structures, remain unchanged. 

This is straightforwardly demonstrated. Consider, e.g., IIB string theory with odd-degree RR field strengths, whereby we are initially interested in degree one differential K-theory, on an isolated singularity $X$. We analyze the singular background first along its smooth stratum, setting up a symmetry theory analysis which needs to be complemented by the physics at the singularity where supergravity approximations break down. 

Following \cite{Witten:2001uq,Apruzzi:2021nmk}, we do so by excising the singularity, after which $X$ becomes the cylinder $I\times\partial X$. Reductions of the RR gauge fields on $\partial X$ are then organized using the external product in differential K-theory. Our main interest lies with the torsional topological sectors of the RR gauge fields. For smooth links $\partial X=S^7/\Gamma$ these admit flat differential K-theory refinements, which take values in
\be
\breve K^0_{\mathrm{flat}}(\partial X)
\cong K^{-1}(\partial X;\R/\Z)\,.
\ee
The coefficient exact sequence gives
\be
0\rightarrow\R/\Z
\rightarrow\breve K^0_{\mathrm{flat}}(\partial X)
\rightarrow\mathrm{Tor}\,K^0(\partial X)
\rightarrow0\,,
\ee
where we have used $K^{-1}(\partial X)\cong\Z$. We focus on the finite sectors associated with $\mathrm{Tor}\,K^0(\partial X)$ and their differential K-theory refinements, which determine the topological couplings of the corresponding symmetry theories. 

When $\partial X$ is not smooth it can contain codimension-4 or codimension-6 singularities which are distinguished by their physics. For example, in IIA string theory the former case supports IR free gauge theories which determine flavor symmetries of the effective 2D physics. The latter support KK-theories which need not be gapped, such that no proper decoupling limit resulting in an isolated 2D system exists \cite{Acharya:2023bth}. In the presence of vanishing 6-cycles, as discussed before, we would therefore only ever consider points in their moduli space where these have finite volume to be good string backgrounds \cite{Gukov:1999ya, Sangiovanni:2024nfz}. Both the equivariant and orbifold cohomology theories under consideration appropriately keep track of vanishing cycles such that when discussing physics attached to these structures we need not distinguish singular from smooth geometries, and for computational convenience will compute with respect to the singular geometries and comment on any further considerations where necessary.

With this we can now identify the defect group of lines and points constructed by D-brane wrappings of the backgrounds as\footnote{For the isomorphism we recall following 6-term exact sequence of reduced K-theory groups \cite{HatcherKTheory}: { \renewcommand{\arraystretch}{1.5}
\be
\begin{array}{ccccc}
\bar K^0(X,A) & \rightarrow & \bar K^0(X)  & \rightarrow & \bar K^0(A) \\
\uparrow & & & & \downarrow \\
\bar K^1(A) & \leftarrow & \bar K^1(X)  & \leftarrow & \bar K^1(X,A) 
\end{array}
\ee}

\noindent  Here $\bar K^i(X,A) $ denotes a reduced relative K-theory group. For manifolds with asymptotic boundary $\partial X$ we have $\bar K^i(X,\partial X)\cong \bar K^i_{\text{cpct}}(X) $. This sequence holds analgously for reduced equivariant K-theory \cite{Segal1968}. The above would be the starting point of a general analysis generalizing \cite{Morrison:2020ool, Albertini:2020mdx}. 
For our setup here, the 4-term Euler sequence \eqref{math:euler-sequence} would work equally, and derives from the above due to $ K^1_\Gamma(\mathbb{C}^4)\cong K^1_{\Gamma,\text{cpct}}(\mathbb{C}^4) \cong 0 $.  }
\be\label{eq:KTH}\ba
\text{IIA}\,:\quad \mathbb{D}^{(1)}\cong \text{Tor} \lb  \frac{\bar K^0_{\Gamma}(\mathbb{C}^4)}{ K^0_{\Gamma,\text{cpct}}(\mathbb{C}^4)}\rb \cong  \text{Tor} \,  \bar K^0_{\Gamma}(S^7)\,, \\[0.25em]
\text{IIB}\,:\quad \mathbb{D}^{(0)}\cong \text{Tor} \lb \frac{\bar K^0_{\Gamma}(\mathbb{C}^4)}{ K^0_{\Gamma,\text{cpct}}(\mathbb{C}^4)} \rb \cong \text{Tor} \,  \bar K^0_{\Gamma}(S^7)\,.
\ea \ee
This generalizes \cite{DelZotto:2015isa, Morrison:2020ool, Albertini:2020mdx} which are based on singular (co)homology.\footnote{For Calabi-Yau twofold and threefold orbifolds with smooth links one has
\be\ba
K^0_\Gamma(S^3) &\cong H^0(S^3/\Gamma;\Z) \oplus H^2(S^3/\Gamma;\Z)\,,\\
K^0_\Gamma(S^5) &\cong H^0(S^5/\Gamma;\Z) \oplus H^2(S^5/\Gamma;\Z) \oplus H^4(S^5/\Gamma;\Z)\,.
\ea\ee
For three-dimensional links there is only one torsional layer in the skeletal filtration. For five-dimensional Calabi-Yau links the group $\Gamma$ has odd order, since an involution acting freely would necessarily act as $-\mathbf1$ on $\C^3$, contradicting $\Gamma\subset SU(3)$. Consequently, the torsion has odd order and the degree-two and degree-four components of the Chern character, defined integrally on this torsion using the invertibility of $2$, split the filtration. For comparison, without the Calabi-Yau condition one has $K^0(\mathbb{RP}^5)\cong\Z\oplus\Z_4$.} Retrospectively, this in part explains the utility of Chen-Ruan orbifold cohomology in \cite{Braeger:2025rov} and the computational utility of $\eta$-invariants regarding the anomaly computations in \cite{Cvetic:2025lat}. Taking reduced K-theory groups reflects that we are considering branes wrapped on proper submanifolds of the extra-dimensional space. In contrast to usual characterizations via cohomology the above keeps track of brane annihilation effects through the extension structures relating K-theory to cohomology. For example, in IIA the group characterizes D2/D4/D6-branes wrapped over non-compact 2/4/6-cycles together with their annihilation properties. Similarly, in IIB, the above should be thought of as the collection of  D1/D3/D5-branes wrapped over non-compact 2/4/6-cycles.

Let us discuss this more concretely in the context of the example $X=\mathbb{C}^4/\Z_2$ for which we have $\text{Tor} \,  \bar K^0_{\Z_2}(S^7)\cong \Z_8$. Expanding over the 2/4/6-skeleta as in \eqref{eq:Filtration} we have
\be
\text{Tor} \,  \bar K^0_{\Z_2}(S^7)\cong \Z_8 \supset \Z_4\supset \Z_2\,.
\ee
with successive quotients $\Z_8/\Z_4\cong \Z_2$ and $\Z_4/\Z_2\cong \Z_2$ which together with the final $\Z_2$ should be associated to the asymptotic torsional 5/3/1-cycles of order $2$. The extension structure then reflects the following: Start, for example in IIA, with a single D6-brane over the cone of the asymptotic 5-cycle generator. Two copies of this configuration wrap a homologically trivial cycle and the D6-brane charge can annihilate, resulting in a D4-brane wrapped over the cone of the asymptotic 3-cycle. Two copies of this configuration again wrap a homologically trivial cycle and the D4-brane charge can annihilate, resulting in a D2-brane wrapped over the cone of the asymptotic 1-cycle. Two copies of this configuration trivialize modulo screening. This generalizes straightforwardly to IIB.

In IIB, let us next discuss the braiding of two points in $\mathbb{D}^{(0)}$. To build some intuition, consider again the example $\mathbb{C}^4/\Z_2$. We expect that point defects constructed from a D5-brane and a D1-brane braid non-trivially with phase $-1$ as they are associated asymptotically with linking cycles and the branes are electro-magnetically dual. In the above this is accurately captured by these defects being associated with $1\in \Z_8$ and $4\in \Z_8$ and the linking pairing \eqref{eq:linkingpairing} assigning to these the phase $\exp\lb 2\pi i (1\times 4)/8\rb=-1$. D3-branes are electromagnetically self-dual and are wrapped over cones over asymptotic 3-cycles. These are order 2 and non-trivially self-link and again based on this we expect two point defects constructed from D3-branes to braid with phase $-1$. Indeed the defects are $2\in \Z_8$ and their linking is $\exp\lb 2\pi i (2\times 2)/8\rb=-1$. More generally, $\ell$, as defined in \eqref{eq:linkingpairing}, sets the 
\be
\text{Dirac Pairing}\,:\qquad \mathbb{D}^{(0)} \times \mathbb{D}^{(0)} \rightarrow \Q/\Z\,, \qquad (a,b)\mapsto \ell(a,b)\,.
\ee
We also have topological line operators acting on the point defects. These are constructed by asymptotic D-brane configurations whose charges take values in $\text{Tor} \,  \bar K^0_{\Gamma}(S^7)$, which generalizes \cite{Heckman:2022muc}. Symmetry line operators labelled by $c\in \text{Tor} \,  \bar K^0_{\Gamma}(S^7)$ act on point defect operators labelled by $a\in \text{Tor} \,  \bar K^0_{\Gamma}(S^7)$ with phase $\exp(2\pi i \ell(a,c))$. 

Polarizations correspond to Lagrangian subgroups $L\subset\mathbb D^{(0)}$, satisfying $L=L^\perp$, and need not exist. Indeed, in our running example the order of the defect group $\Z_8$ is not a square. For isolated cyclic quotients $\Gamma\cong\Z_N$, we therefore require, by \eqref{eq:Abelian}, that $N$ be a perfect square. Otherwise the 2D theory engineered by $\C^4/\Z_N$ is intrinsically relative.

In IIA there is no analogous braiding of defect lines to consider. However, the discussion of symmetry operators, which are now points, acting on defect lines is essentially analogous. The topological point operators are constructed from Euclidean D0/D2/D4-branes wrapped over asymptotic 1/3/5-cycles, with their action on the defect lines determined by the linking pairing \eqref{eq:linkingpairing}. Note, line operators are walls in 2D separating different flux sectors which are measured by the topological point operators.

Finally, we comment that the given IIB defect group of points is not S-duality invariant. It is natural to consider an S-duality invariant extension of $\mathbb{D}^{(0)}$. Under a single application of S-duality pure D-brane representatives of $ \mathbb{D}^{(0)} $ are mapped onto F1/D3/NS5-brane configurations maintaining their extension structure across the K-theory skeleta. In particular, D3-brane defects must carry additional labels beyond their K-theory classes, to determine how multiple such defects relax into F1/D1-branes. The underlying the above more generally is: which generalized cohomology theory captures brane charges in IIB? To our understanding this question is open, although certain answers based on elliptic cohomology / topological modular forms (TMF) have been proposed \cite{Kriz:2004tu,Bouwknegt:2005ky}. These questions are beyond the scope of this work, and we will focus on structures descending from differential K-theory and leave further generalizations to future work.

\subsection{Symmetry Theories from Differential K-theory}
\label{sec:SymTFTnKtheory}

In the previous sections we determined the charges of defect and symmetry operators constructed from D-branes and their Dirac pairings. We now turn to the construction of the symmetry theories organizing these operators. In the extra-dimensional approach of \cite{Apruzzi:2021nmk, Baume:2023kkf, Cvetic:2024dzu, GarciaEtxebarria:2024fuk} such theories derive from the dimensional reduction of topological terms of supergravity, formulated in differential cohomology. For the RR fields we formulate the reduction in differential K-theory to retain the integral extensions of the charge group.

We take our starting point with IIA and IIB supergravity on a smooth spin 10D spacetime $M$ and turn off NSNS backgrounds. The RR gauge fields are described by classes
\be\ba
\text{IIA}\,: &\quad \breve C\in\breve K^0(M)\,,\\
\text{IIB}\,: &\quad \breve C\in\breve K^{-1}(M)\,.
\ea\ee
This incorporates the integral flux quantization and the holonomies of the RR potentials into a description of the supergravity fields \cite{MooreWitten2000,Freed:2000tt,Grady:2019man}. For $\breve C\in\breve K^j(M)$, denote its underlying topological class by $x=I(\breve C)$ and its curvature by $R(\breve C)$. The curvature is an inhomogeneous differential form of even/odd parity in IIA/IIB, respectively. These satisfy the compatibility condition $[R(\breve C)]_{\mathrm{dR}}=\mathrm{ch}(x)$, and the quantization condition of the supergravity field strengths reads
\be
\lbb\frac{F}{2\pi}\rbb_{\mathrm{dR}}
=\sqrt{\widehat A(TM)}\,\mathrm{ch}(x)\,.
\ee
In particular, torsional K-theory classes admit flat differential refinements and are invisible at the level of differential forms. It is precisely these sectors which will be of primary interest in our symmetry theory discussion.

To construct the symmetry theories we utilize the formulation of the quantum RR theory in terms of an eleven-dimensional Chern-Simons theory \cite{Belov:2006xj}. The motivation for this formulation lies with the electromagnetic duality constraints relating the RR field strengths in type II supergravity. Much like a 2D chiral boson can be described as the boundary theory of a 3D Chern-Simons theory, the quantum RR theory can be formulated as the boundary theory of an eleven-dimensional K-theoretic Chern-Simons theory.

For this, assume that $M$ is spin-null bordant and consider an auxiliary eleven-dimensional spin manifold $Y$ with $\partial Y=M$ and differential K-theory gauge field
\be
\breve A\in\breve K^{j+1}(Y)\,,
\qquad
j=\begin{cases}
0 & \text{IIA}\,,\\
-1 & \text{IIB}\,.
\end{cases}
\ee
The eleven-dimensional Chern-Simons wavefunction determines the ten-dimensional RR partition function in the presence of external RR currents. The exponentiated Chern-Simons action is
\be\label{eq:KtheoryCS}
\exp\lb 2\pi i\,S_{\mathrm{CS}}[\breve A]\rb = \exp\lb i\pi\int_Y^{\breve{K}{O}} u\,\breve A\cdot\phi_{j+1}(\breve A) \rb\,.
\ee
Here $u$ denotes the inverse Bott element of degree 2, $\cdot$ denotes the graded product in differential K-theory, and $\phi_{j+1}$ implements K-theoretic duality, including appropriate Bott factors. Integration is performed in differential real K-theory in the conventions of \cite{Belov:2006xj}. For closed $Y$ the Chern-Simons functional defines a quadratic refinement of the complex differential K-theory pairing\footnote{The distinction between integration in real and complex differential K-theory is important since division by two in $\R/\Z$ is ambiguous. The self-pairing admits a natural lift to differential $KO$-theory, which resolves this ambiguity and allows one to define the quadratic refinement of the complex K-theory pairing \cite{Belov:2006xj}.}
\be\label{eq:KtheoryCSpairing}
\ba
\mathcal B_Y(\breve A,\breve A')
&=S_{\mathrm{CS}}[\breve A+\breve A'] -S_{\mathrm{CS}}[\breve A] -S_{\mathrm{CS}}[\breve A']\\
&=\int_Y^{\breve K}
u\,\breve A\cdot\phi_{j+1}(\breve A')
\quad\mathrm{mod}\,1\,.
\ea\ee
For topologically trivial configurations, $\breve A$ can be represented by an inhomogeneous differential form potential $A$ of parity $j$. The action then takes the more familiar form
\be
S_{\mathrm{CS}}[A]
=\frac12\int_Y u\,A\wedge\phi_{j+1}(dA)
\quad\mathrm{mod}\,1\,,
\ee
in the form conventions of \cite{Belov:2006xj}.\footnote{To make contact with the democratic formulation of type II supergravity we expand $A$ in its individual form degrees,
\be
\text{IIA}\,: \quad A=\sum_{k=0}^{5}u^{-k}A_{2k}\,, \qquad \text{IIB}\,: \quad A=\sum_{k=1}^{5}u^{-k}A_{2k-1}\,.
\ee
The components of $A$ are thus of the same form degrees as the democratic RR field strengths of IIA and IIB, respectively. They are auxiliary gauge fields coupling to the RR sector on $M$. At the level of differential forms the duality operation reads \cite{Belov:2006xj}
\be
\phi_{j+1}(dA) =u^{4-j}\left.dA\right|_{u\mapsto -u}\,.
\ee
The substitution $u\mapsto -u$ implements K-theoretic dualization, as familiar from $\mathrm{ch}_{2k}(V^\vee)=(-1)^k\mathrm{ch}_{2k}(V)$. Evaluating the Chern-Simons functional by extracting the coefficient of $u^0$ and integrating by parts, we obtain, up to boundary terms,
\be\ba
S_{\mathrm{CS}}^{(\mathrm{IIA})} &=\int_Y\lb -A_0\wedge dA_{10} +A_2\wedge dA_8 -A_4\wedge dA_6 \rb\,,\\[0.5em]
S_{\mathrm{CS}}^{(\mathrm{IIB})} &=\int_Y\lb -A_1\wedge dA_9 +A_3\wedge dA_7 -\frac12 A_5\wedge dA_5 \rb\,.
\ea\ee
While the IIA action exclusively pairs fields of different form degrees, the IIB action additionally contains a self-pairing of the 5-form gauge field.}

Let us now specialize to type II string theory on $\R^{1,1}\times X$ with $X$ an isolated singularity. Away from the singularity we have $X\setminus\{0\}\cong I\times\partial X$, with $I$ the radial interval. The radial spacetime is locally $\R^{1,1}\times I$. To compare inflow phases we take a closed spin three-manifold $M_3$ and a spin four-manifold $W_4$ with $\partial W_4=M_3$. The ten- and eleven-dimensional geometries under consideration are then
\be
M=M_3\times\partial X\,,\qquad
Y=W_4\times\partial X\,.
\ee
Following the approach of \cite{Yu:2023nyn,GarciaEtxebarria:2024fuk}, we reduce \eqref{eq:KtheoryCSpairing} on $\partial X$ to identify the RR pairing that the 3D symmetry theory must reproduce.

For the isolated singularities under consideration the asymptotic boundary $\partial X=S^7/\Gamma$ is a smooth spin rational homology sphere with
\be
K^0(\partial X)\cong\Z\oplus\bar K^0(\partial X)\,,
\qquad K^1(\partial X)\cong\Z\,,
\ee
where $\bar K^0(\partial X)$ is entirely torsional. We choose generators $\tau_a$ of this group and flat lifts $\breve\tau_a$. To compute their pairing we restrict the eleven-dimensional gauge field to sums of external products of the form
\be\label{eq:KtheoryExpansion}
\breve A_{\mathrm{tor}}
=\sum_a\breve a_a\boxtimes\breve\tau_a\,,
\qquad
\breve a_a\in\breve K^{j+1}(W_4)\,,
\ee
where $\boxtimes$ denotes the external product in differential K-theory.

The reduced Euler sequence \eqref{eq:KPresentation} provides a natural integral presentation of the internal torsion classes. Taking $\tau_\mu$ to be the boundary restrictions of the generators $\alpha^\mu$ of $\Lambda_\Gamma^*$, we obtain the relations in topological K-theory
\be
K_{\mu\nu}\tau_\mu=0\,.
\ee
The matrix $K$ thus generalizes the relation matrices familiar from dimensional reductions on torsional cohomology classes, now also keeping track of the extension structures across cohomological degrees.

Substituting \eqref{eq:KtheoryExpansion} into \eqref{eq:KtheoryCSpairing}, we need to evaluate products of the internal differential K-theory classes. Although their curvatures vanish, their products can be non-trivial and their integration over the asymptotic boundary gives
\be\label{eq:KtheoryInternalContraction}
\ell_{ab}
=\int_{\partial X}^{\breve K}
\breve\tau_a^\vee\cdot\breve\tau_b
=\int_{\partial X}^{K}
\tau_a^\vee\cdot\widetilde\tau_b
\quad\mathrm{mod}\,1\,,
\ee
where $\widetilde\tau_b\in K^{-1}(\partial X;\Q/\Z)$ denotes a Bockstein lift of $\tau_b$ and Bott identifications are understood. The ambiguity in a flat lift comes from $K^{-1}(\partial X;\R)$, so its product with a torsion class vanishes. We thus recover the linking pairing $\ell$ of section~\ref{sec:math} independently of the flat lifts,
\be
\ell_{\mu\nu}=(K^{-1})^{\mu\nu}
=\frac12\eta_{\;\!\bar V_\mu^\vee\otimes\bar V_\nu}
(\partial X)
\quad\mathrm{mod}\,1\,,
\ee
in the generators induced by $\Lambda_\Gamma^*$.

By multiplicativity of the K-theory pushforward, the bilinear functional \eqref{eq:KtheoryCSpairing}, evaluated on the expansion \eqref{eq:KtheoryExpansion} for closed spin $W_4$, reduces to
\be\label{eq:ReducedKtheoryPairing}
\mathcal B_Y(\breve A_{\mathrm{tor}},
\breve A'_{\mathrm{tor}})
=\sum_{a,b}\ell_{ab}\,
\mathcal I_j(x_a,x'_b)
\quad\mathrm{mod}\,1\,,
\ee
where $x_a=I(\breve a_a)$ and $\mathcal I_j$ denotes the external index pairing
\be\label{eq:ExternalIndexpairing}
\mathcal I_j(x,y)
=\int_{W_4}^{K}u^{1-j}x\cdot y^\vee
\in\Z\,.
\ee
The internal pairing $\ell$ is precisely the Dirac pairing of the defects in section~\ref{sec:DefectData}. In sections~\ref{sec:IIA} and~\ref{sec:IIB} we construct 3D symmetry theories realizing this pairing and compare their couplings to finite backgrounds that admit integral lifts.

More generally, compactification should start from the generalized cohomology theory in which the fields are quantized. For RR fields, a reduction in ordinary differential cohomology can lose the integral extensions in the filtration \eqref{eq:Filtration}.

\section{IIA on \texorpdfstring{$\mathbb{R}^{1,1}\times \mathbb{C}^4/\Gamma$}{R(1,1) x C4/Gamma}}
\label{sec:IIA}

In this section, we consider IIA string theory on $\mathbb{R}^{1,1}\times \mathbb{C}^4/\Gamma$ in greater detail. As outlined in the introduction, we focus on terminal singularities and singularities admitting smooth crepant resolutions. Backgrounds are analyzed ``radially" inwards, i.e., we start with the 3D symmetry theory of the system and its topological boundary conditions and only then turn to the physical boundary condition. 

With respect to typical field theoretic approaches this order is inverted, which is possible due to the stringy extra-dimensional starting point. Practically, constructions formulated entirely in terms of the asymptotic boundary $S^7/\Gamma$ apply independently of the existence of a crepant resolution. For example, this will allow us to construct surface operators of the symmetry theory ending on half-BPS line operators, even when a conventional gauge theoretic description of the latter is unavailable. 

A preliminary question concerns the possibility of shifted RR flux quantization. Recall that the quantization condition of the M-theory four-form flux reads
\be
\lbb\frac{G_4}{2\pi}\rbb-\frac{\lambda}{2}
\in H^4(Y_{11};\Z)\,,
\qquad \lambda=\frac{p_1(TY_{11})}{2}\,,
\ee
where $Y_{11}$ denotes the M-theory spacetime \cite{Witten:1996md}. Upon circle reduction to massless IIA, with vanishing lower-degree RR fluxes and NSNS backgrounds, this shift informs the quantization of the RR four-form field strength \cite{MooreWitten2000}. We therefore determine whether $\lambda$ is divisible by two for the geometries under consideration.

We find that $\lambda=p_1/2$ is even for isolated Calabi-Yau fourfold quotient singularities, including all isolated terminal cases. For smooth crepant resolutions of Calabi-Yau fourfold quotients, both odd and even $\lambda$ can occur.\footnote{Evenness of $\lambda$ does not hold for arbitrary Calabi-Yau fourfold quotient resolutions. Consider the wreath product quotient
\be
X=\mathbb C^4/(\mathbb Z_2\wr S_2),
\ee
which admits the smooth symplectic crepant resolution $\widetilde X=\operatorname{Hilb}^2(T^*\mathbb P^1)$  \cite{fu2005surveysymplecticsingularitiesresolutions}. Here $\mathbb Z_2\wr S_2=\Z_2^2\rtimes \Z_2$ with the $\Z_2$ acting by interchanging the $\Z_2^2$ factors.  The exceptional fiber contains a compact Lagrangian surface $S\cong\mathbb P^2$. Since the normal bundle is $N\cong T^*S$, we have $c_2(\widetilde X)|_S=2c_2(TS)-c_1(TS)^2=-3H^2$. Consequently,
\be
\int_{\mathbb P^2}\lambda(\widetilde X)=3\,,
\ee
with $\lambda=p_1/2$ and which is odd. } For this, consider the orbifold stack associated to an isolated quotient $\mathbb C^4/\Gamma$. The relevant cohomology theory for integral characteristic classes of orbifold vector bundles is ordinary integral cohomology of the orbifold stack \cite{MoerdijkPronk1999,AdemLeidaRuan2007}. As $\mathbb C^4$ is equivariantly contractible we therefore care about $H^*(B\Gamma,\mathbb Z)$. The orbifold tangent bundle is associated with the defining 4D representation $Q=\mathbb{C}^4$ of $\Gamma$. Since $c_1(Q)=0$, its characteristic class is
\be
\lambda=\frac{p_1}{2}
=-c_2(Q)\in H^4(B\Gamma,\mathbb Z)\,.
\ee
Since $\Gamma$ acts freely on $S^7$, it has periodic cohomology, and its Sylow $2$-subgroup $P$ is cyclic or generalized quaternionic \cite{Brown1982}. In the case of a non-trivial cyclic $P$, freeness implies that the four weights of $Q|_P$ are odd, and hence $c_2(Q)|_P=0\pmod 2$. In the generalized quaternionic case, $Q|_P=V_1\oplus V_2$ decomposes into two faithful two-dimensional $SU(2)$ representations. Each $c_2(V_i)$ generates $H^4(BP,\mathbb Z)\cong\mathbb Z_{|P|}$, so their sum is even. Since the restriction to a Sylow $2$-subgroup is injective in mod-$2$ cohomology, we conclude $\lambda \in 2H^4(B\Gamma,\mathbb Z)$.

This section is organized as follows. In section~\ref{sec:SymTFTIIA} we construct the 3D symmetry theories and surface operators ending on half-BPS line operators. We discuss topological boundary conditions in section~\ref{sec:TopologicalBCsIIA} and then turn to the physical boundary condition in section~\ref{sec:2DEdgeIIA}. We conclude with examples in section~\ref{sec:ExamplesIIA}.

\subsection{Symmetry Theories: BF Couplings and Symmetry Surfaces}
\label{sec:SymTFTIIA}

Our first goal is to connect the K-theoretic reduction scheme of section~\ref{sec:SymTFTnKtheory} and more familiar constructions based on differential cohomology \cite{Apruzzi:2021nmk,Baume:2023kkf,Yu:2023nyn, Cvetic:2024dzu,GarciaEtxebarria:2024fuk}. For this, we evaluate \eqref{eq:ReducedKtheoryPairing} for IIA and construct a 3D BF presentation of the resulting topological couplings.

For IIA we have $j=0$ and the external coefficients in the expansion \eqref{eq:KtheoryExpansion} lie in $\breve K^1(W_4)$. Their curvatures are differential forms of degrees one and three on $W_4$,
\be
R(\breve a_a)=f_{1,a}+u^{-1}f_{3,a}\,,
\ee
which locally derive from a scalar and a 2-form gauge potential,
\be
f_{1,a}=\frac{1}{2\pi}d\hat c_0^{(a)}\,,
\qquad
f_{3,a}=\frac{1}{2\pi}d\hat B_2^{(a)}\,.
\ee
Schematically, $\hat c_0^{(a)}$ collects the periods of $C_1/C_3/C_5$ over torsional 1/3/5-cycles in $\partial X$, and $\hat B_2^{(a)}$ those of $C_3/C_5/C_7$ over the same cycles. The associated point operators are constructed from D0/D2/D4-branes and the surface operators from D2/D4/D6-branes \cite{Heckman:2022muc}. The K-theoretic description accounts for the extension structures relating these brane configurations, as discussed in section~\ref{sec:DefectData}.

To determine the topological couplings of the scalar and 2-form gauge fields, we evaluate the external index pairing $\mathcal I_0$ in \eqref{eq:ReducedKtheoryPairing}. For two external topological K-theory classes $x,x'\in K^1(W_4)$, the corresponding odd Chern characters are represented by
\be
\mathrm{ch}(x)=f_1+u^{-1}f_3\,, \qquad \mathrm{ch}(x')=f'_1+u^{-1}f'_3\,,
\ee
where $u$ is the inverse Bott element and $f_1,f_3$ and their primed counterparts are the normalized field strengths of the scalar and 2-form gauge potentials introduced above. The index pairing evaluates to
\be
\mathcal I_0(x,x')=\int_{W_4}\lb f_3\wedge f'_1-f_1\wedge f'_3 \rb\,.
\ee
Next, recall that the internal K-theoretic torsion linking pairing $\ell$ is determined by the inverse of the reduced McKay Euler matrix $K$, i.e., $\ell_{\mu\nu}=(K^{-1})^{\mu\nu}$ modulo one, see \eqref{eq:bulk}. Expanding with respect to the torsion generators induced by the rank-zero representation lattice $\Lambda_\Gamma^*$, we evaluate the mixed contribution to the reduced Chern-Simons functional using \eqref{eq:ReducedKtheoryPairing}. The two cross terms between the degree-one and degree-three sectors contribute equally, canceling the factor of $1/2$ in the quadratic functional. We thus obtain
\be\label{eq:IIA-mixed-reduction}
\frac{S_{\mathrm{mix}}^{(4)}}{2\pi} =\int_{W_4}(K^{-1})^{\mu\nu} f_{3,\mu}\wedge f_{1,\nu}
\quad\mathrm{mod}\,1\,,
\ee
which we recognize as the four-dimensional counterpart of a BF coupling. In more familiar dimensional reductions based on ordinary cohomology, torsion classes of order $N$ are described using non-closed internal forms satisfying $d\beta=N\alpha$. Expanding gauge fields with respect to these forms produces St\"uckelberg combinations $da+Nb$ and, upon dualization, a level-$N$ BF sector \cite{Camara:2011jg,Berasaluce-Gonzalez:2012abm, Apruzzi:2021nmk, Baume:2023kkf}. In the K-theoretic setting the role of the relation $d\beta=N\alpha$ is played by the integral presentation \eqref{eq:KPresentation}, with presentation map $\beta_\mu\mapsto K_{\nu\mu}\alpha^\nu$. Importantly, the matrix $K$ also keeps track of relations between classes of different cohomological degrees.\footnote{For the diagonal action of $\Z_N$ this comparison has a direct geometric interpretation. The link $S^7/\Z_N$ is the circle bundle associated to $\mathcal O_{\P^3}(-N)$. The cohomological Gysin sequence involves multiplication by its first Chern class, which also determines the curvature relation $d\eta=N\pi^*\omega$ for the circle connection \cite{Bouwknegt:2003vb}. In the K-theoretic Gysin sequence the first Chern class is replaced by the K-theoretic Euler class \cite{Atiyah1966Power},
\be
1-(1+v)^N
=-Nv-\binom N2v^2-\binom N3v^3\,,
\ee
where $v=[\mathcal O_{\P^3}(-1)]-1$ and $v^4=0$. Multiplication by this class gives, up to a change of basis, the relation matrix $M_{4,N}$ of appendix~\ref{app:Kth}. The latter and the McKay presentation $K$ present the same torsion group. The additional off-diagonal entries of $M_{4,N}$ thus originate from replacing the cohomological Euler class with its K-theoretic counterpart.}

Let us now construct the BF presentation of \eqref{eq:IIA-mixed-reduction}. Recall that $K$ is the screening matrix assigning to compact branes their charges in the lattice $\Lambda_\Gamma^*$. By \eqref{eq:KPresentation} the defect group of lines can be written as
\be\label{eq:Lines}
\mathbb D^{(1)}
\cong\bar K^0_\Gamma(S^7)
\cong\frac{\Lambda_\Gamma^*}{K\Lambda_\Gamma}
\cong\frac{K^{-1}\Lambda_\Gamma^*}{\Lambda_\Gamma}\,.
\ee
The last expression realizes the defect group as a finite subgroup of a torus.

We introduce compact scalars $c_0^\mu$ and 2-form gauge fields $B_2^\mu$, both with period lattice $2\pi\Lambda_\Gamma$. The finite background twists associated with \eqref{eq:Lines} are implemented through fractional shifts of their field strengths. For backgrounds admitting integral lifts $f_1,f_3$ valued in $\Lambda_\Gamma^*$, these take the form
\be\ba
\frac{dc_0}{2\pi}&\rightarrow \frac{dc_0}{2\pi}-K^{-1}f_1\,,\\[0.5em]
\frac{dB_2}{2\pi}&\rightarrow \frac{dB_2}{2\pi}-K^{-1}f_3\,.
\ea\ee

To construct a 3D BF action reproducing \eqref{eq:IIA-mixed-reduction}, recall that the four-dimensional extension of a BF action pairs the field strengths of the scalar and 2-form gauge fields. In the presence of finite symmetry backgrounds we use the shifted field strengths given above. Since both fractional shifts involve $K^{-1}$, we choose $K$ as the integral BF level matrix, giving
\be
\frac{S_{\mathrm{BF}}^{(4)}}{2\pi} =\int_{W_4} \lb\frac{dB_2}{2\pi}-K^{-1}f_3\rb^T K\lb\frac{dc_0}{2\pi}-K^{-1}f_1\rb\,,
\ee
where wedge products are understood. On closed $W_4$, all terms involving $dB_2$ or $dc_0$ integrate to integers. The remaining term reproduces precisely \eqref{eq:IIA-mixed-reduction}. Turning off the backgrounds and taking $\partial W_4=M_3$, we obtain the BF action
\be\label{eq:BFK}
S^{(3)}_{\mathrm{BF}}=\frac{1}{2\pi}
\int_{M_3}K_{\mu\nu}B_2^\mu\wedge dc_0^\nu\,.
\ee
The reduced Euler matrix $K$ therefore plays the role of the integral level matrix, while its inverse determines the linking pairing. Indeed, the topological point and surface operators $\exp(i q^Tc_0)$ and  $\exp( i (q')^T\int B_2)$ with charges $q,q'\in\Lambda_\Gamma^*$ modulo $K\Lambda_\Gamma$, have mutual linking phase $\exp(2\pi i\,q^TK^{-1}q')$, reproducing \eqref{eq:linkingpairing}.

Since $B_2$ and $c_0$ transform independently, we can bring \eqref{eq:BFK} to Smith normal form. Choosing unimodular matrices $P,Q$ such that $PKQ=\mathrm{diag}(N_1,\dots,N_{r-1})$ and redefining $B_2=P^TB_{2,\mathrm{SN}}$, $c_0=Qc_{0,\mathrm{SN}}$, we obtain independent BF sectors with levels $N_k$. Unit invariant factors give trivial sectors and drop out. In what follows we denote the fields in the Smith basis by $B_2^{(k)}$ and $c_0^{(k)}$.\footnote{Note that the mixed BF sector does not require a choice of quadratic refinement of the internal linking pairing and is independent of the spin structure. This will be different in IIB, as we discuss in section~\ref{sec:IIB}.}

Overall, given the boundary equivariant K-theory group
\be
\bar K^0_\Gamma(S^7)\cong\bigoplus_k\Z_{N_k}\,,
\ee
and supplementing the above with the standard BF formulation of continuous R-symmetries \cite{Brennan:2024fgj,Antinucci:2024zjp, Bonetti:2024cjk,Apruzzi:2024htg,Jia:2025flavor, Guan:2026zsk}, we arrive at the symmetry theory
\be\label{eq:SymTFT}
S_{\text{SymTFT}} =\frac{1}{2\pi}\sum_{s=l,r}\int_{M_3} \mathrm{Tr}(H_1^{(s)}\wedge F_2^{(s)}) +\sum_k\frac{N_k}{2\pi}\int_{M_3} B_2^{(k)}\wedge dc_0^{(k)}\,,
\ee
where $F_2^{(s)}$ denotes the R-symmetry field strength and $H_1^{(s)}$ a Lie algebra valued 1-form Lagrange multiplier. Here $s=l,r$ labels the two factors of the R-symmetry automorphism algebra $\mathfrak{so}(p)_l\oplus\mathfrak{so}(p)_r$, with $p=3,4,5,6,8$ for the terminal singularities under consideration and $p=2$ for isolated non-terminal Calabi-Yau fourfold quotients. When only a subalgebra is realized as an R-symmetry, the corresponding BF sector is restricted accordingly.

\subsubsection{Symmetry Surfaces of Half-BPS Line Operators}
\label{sec:HaldBPSLines}

We now study the interplay between the R-symmetry sector and the K-theoretic BF sector of \eqref{eq:SymTFT}. For this, we extend the extra-dimensional construction of symmetry theory operators from branes \cite{Apruzzi:2022rei,GarciaEtxebarria:2022vzq, Heckman:2022muc,Bah:2023ymy,Apruzzi:2023uma}. While such constructions primarily utilize the Wess-Zumino couplings of D-branes, we show that their Dirac-Born-Infeld (DBI) actions also encode non-trivial symmetry theory data.\footnote{See also \cite{Apruzzi:2023uma} for a topological reformulation of the DBI term in the construction of condensation defects, and \cite{Bah:2026gcf} for an analysis of the DBI contribution to R-symmetry-charged operators in holography.}

Specifically, we extract a topological sigma model from the kinetic terms of the brane embedding coordinates, which dresses the surface operators coupling to $B_2^{(k)}$. The resulting surface operators may end on half-BPS line operators of the physical boundary. The dressings record which supersymmetries are preserved by the line operator and how R-symmetry transformations rotate these.

To proceed then, recall that the defect group \eqref{eq:Lines} collects the charges of line operators constructed from D6/D4/D2-branes wrapped over cones over asymptotic 5/3/1-cycles, respectively. To construct half-BPS line operators we consider branes wrapping appropriately calibrated cycles. For a given such configuration carrying charge $q\in\mathbb D^{(1)}$, denote its equivariant reference support by $\Pi_q\subset\C^4$.

The connected rotations commuting with the orbifold action form the group
\be
G_\Gamma=C_{SO(8)}(\Gamma)^0\,.
\ee
Its spin lift acts on the $\Gamma$-invariant Killing spinors, determining the geometrically realized R-symmetry algebra. We denote by $G_\Gamma^R$ a subgroup of this spin lift realizing these R-symmetry rotations. An element $g\in G_\Gamma^R$ rotates the brane support as $\Pi_q\mapsto g\Pi_q$. The corresponding $\kappa$-symmetry projectors are related by
\be
\Gamma_\kappa[g\Pi_q] =S(g)\Gamma_\kappa[\Pi_q]S(g)^{-1}\,,
\ee
where $S(g)$ denotes the action on spacetime spinors. Consequently, a configuration preserving the supersymmetry $\epsilon$ is mapped to one preserving $S(g)\epsilon$.

The resulting family of half-BPS configurations is parametrized by the orbit
\be
O_q= \frac{G_\Gamma^R} {\operatorname{Stab}_{G_\Gamma^R}(\Pi_q)}\,.
\ee
The orbit depends on the choice of brane representative, not only on its K-theory charge.

We thus label the half-BPS line operator by $\mathcal W_{q,n}(\ell)$, where $\ell$ denotes its worldline and $n:\ell\rightarrow O_q$ specifies its internal orientation. Under R-symmetry transformations we have
\be
\mathcal W_{q,n}(\ell) \mapsto\mathcal W_{q,gn}(\ell)\,, \qquad g\in G_\Gamma^R\,,
\ee
while the discrete K-theory charge $q$ remains unchanged.

In the symmetry theory the line operator $\mathcal W_{q,n}(\ell)$ extends to a surface operator $\mathcal V_{q,n}(\Sigma)$. Correspondingly, the orientation data extend to a field $\tilde n:\Sigma\rightarrow O_q$ with $\tilde n|_\ell=n$. We now determine the action governing this field from the DBI action of the wrapped D-brane.\footnote{For a parallel analysis in the more familiar setting of 6D SYM theory engineered on ADE singularities, see appendix~\ref{app:6DSYM}.}

Allowing the orientation of the wrapped cycle to vary along $\Sigma$, we expand the DBI action to quadratic order in derivatives of $\tilde n$. Subtracting the orientation-independent brane tension contribution, we obtain
\be\label{eq:DBI}
I_{\mathrm{DBI}}^{(2)}[\tilde n] =\frac12\int_\Sigma G(r)\, g_{ab}D_{A_R}\tilde n^a \wedge *D_{A_R}\tilde n^b\,,
\ee
where $g_{ab}$ is the metric on the orbit $O_q$ and $r$ denotes the radial coordinate. Here $A_R$ is the connection for the geometrically realized R-symmetry subgroup of the symmetry theory \eqref{eq:SymTFT}. Importantly, the coefficient $G(r)$ diverges as $r\rightarrow\infty$. For a D$d$-brane wrapping a $d$-dimensional cone, the volume element of its angular directions contributes a factor $r^{d-1}$, while variations of its orientation contribute a further factor $r^2$ to the induced metric. Consequently, $G(r)$ scales as $r^{d+1}$, with the precise coefficient determined by the brane tension and the metric on its angular support. The orientation modes are therefore non-normalizable in the extra-dimensional geometry.

In extracting the symmetry theory surface operator we retain the sector describing the asymptotic orientation data, rather than the canonically normalized fluctuations of the brane. To this end, we proceed as in \cite{Bonetti:2024cjk,WITTEN1992303} and integrate in a 1-form field
\be\label{etafield}
\eta\in\Omega^1(\Sigma,\tilde n^*T^*O_q)\,.
\ee
The action \eqref{eq:DBI} can then be written in first-order form as
\be
I_{\mathrm{DBI}}^{(2)}[\tilde n,\eta]
=\int_\Sigma\lb
\frac{1}{2G(r)}g^{ab}\eta_a\wedge *\eta_b
+i\eta_a\wedge D_{A_R}\tilde n^a
\rb\,.
\ee
Taking the asymptotic limit $r\rightarrow\infty$ at fixed $\tilde n$ and $\eta$, we obtain a metric-independent action in which $\eta$ becomes a Lagrange multiplier imposing $D_{A_R}\tilde n=0$.\footnote{The distinction between extracting a topological sector and taking the weak-coupling limit of the full quantum theory is analogous to that encountered in obtaining non-abelian BF theory from Yang-Mills theory \cite{Bonetti:2024cjk}. Canonically normalized fluctuations need not decouple in this limit.}

Combining this contribution of the DBI action with the Wess-Zumino coupling of the D-brane to the RR gauge fields, we obtain the surface operator
\be\label{surface_op}
\mathcal V_{q,n}(\Sigma)
=
\exp\lb i\sum_k q_k\int_\Sigma B_2^{(k)}\rb \int_{\tilde n|_\ell=n} D\tilde n\,D\eta\, \exp\lb-i\int_\Sigma \eta_a\wedge D_{A_R}\tilde n^a\rb\,,
\ee
where $q_k\in\Z_{N_k}$ are the components of the K-theory charge in the Smith basis. The first factor is the usual surface operator of the abelian BF sector. The second factor is a topological dressing which couples it to the R-symmetry sector.

Integrating out the Lagrange multipliers $H_1^{(s)}$ in \eqref{eq:SymTFT} imposes flatness of the R-symmetry connection away from its defect insertions. For trivial $A_R$, the field $\tilde n$ is therefore constant on each connected component of $\Sigma$. More generally, on a simply connected surface with flat connection its value is determined by parallel transport,
\be
\tilde n(x)=
\operatorname{PT}_{A_R}(x,x_\ell)n(x_\ell)\,,
\qquad x\in\Sigma,\quad x_\ell\in\ell\,.
\ee
In particular, the boundary orientation $n$ must itself be covariantly constant. On non-simply connected surfaces the holonomies must additionally preserve the transported orientation.

An R-symmetry line operator introducing holonomy $g\in G_\Gamma^R$ thus acts on the orientation data by $n\mapsto gn$, leaving the discrete charge $q$ unchanged. In this manner the DBI contribution endows the surface operator \eqref{surface_op} with its R-symmetry equivariant structure.

\subsection{Topological Boundary Conditions: Universes and \texorpdfstring{$\theta$}{theta}-Parameters}

\label{sec:TopologicalBCsIIA}

Let us next discuss the topological boundary conditions of the 3D symmetry theory. For the R-symmetry connections $A_1^{(s)}$ we throughout fix Dirichlet boundary conditions.\footnote{We do not consider flat gauging of the R-symmetry, see, e.g., \cite{Jia:2025flavor}.} For the finite abelian BF sector we consider various polarizations. In interpreting these polarizations we initially assume that the compactly supported screening lattice $K\Lambda_\Gamma$ is generated by charges of dynamical particles. Whether this assumption holds in the geometric engineering limit of terminal singularities is discussed in section~\ref{sec:DbranesIIA}.

Consider first the electric polarization, for which we impose Dirichlet boundary conditions on the 2-form gauge fields $B_2^{(k)}$ and Neumann boundary conditions on their conjugate scalars $c_0^{(k)}$. The surface operators of the BF sector can terminate on the topological boundary and all line operators with charges in \eqref{eq:Lines} are genuine. The resulting 2D theory has a 1-form symmetry with symmetry group $\widehat{\mathbb D^{(1)}}$, the Pontryagin dual of the defect group.

In this polarization we observe the well-known phenomenon of decomposition \cite{Hellerman:2006zs,Sharpe:2022intro, LinRobbinsRoy2025,YuParameterSpace2025}. The short exact sequence \eqref{eq:KPresentation} translates to the statement that RR electric flux sectors, enumerated by $\Lambda_\Gamma^*$, organize into universes enumerated by
\be
\mathbb D^{(1)}\cong\frac{\Lambda_\Gamma^*}{K\Lambda_\Gamma}\,.
\ee
Flux sectors within a given universe differ by elements of $K\Lambda_\Gamma$ and can be connected by dynamical charged particles. In contrast, non-dynamical line operators carrying non-trivial charges in $\mathbb D^{(1)}$ separate distinct universes.

The topological point operators distinguishing these universes are respectively constructed from D0/D2/D4-branes wrapped asymptotically on torsional 1/3/5-cycles. The restriction of an RR flux class $p\in\Lambda_\Gamma^*$ to the asymptotic boundary determines an element of $\mathbb D^{(1)}$. Using the torus realization \eqref{eq:Lines}, we identify this class with the asymptotic scalar $c_0$ of \eqref{eq:BFK}, working in unshifted flux conventions,
\be
\frac{c_0}{2\pi}=K^{-1}p \quad\mathrm{mod}\,\Lambda_\Gamma\,.
\ee
Then, a topological point operator with charge $q\in\Lambda_\Gamma^*$ evaluates in this flux sector to
\be
\exp(iq^Tc_0)= \exp\lb 2\pi i\,q^TK^{-1}p\rb\,.
\ee
The characters distinguishing the universes are thus determined by the K-theoretic linking pairing \eqref{eq:linkingpairing}.

Consider next the magnetic polarization, for which we impose Neumann boundary conditions on $B_2^{(k)}$ and Dirichlet boundary conditions on $c_0^{(k)}$. This corresponds to gauging the 1-form symmetry of the electric polarization. The choice of Dirichlet boundary value for $c_0^{(k)}$ specifies a discrete $\theta$-parameter, selecting one of the universes of the ungauged theory.

In this polarization the line operators with non-trivial charges in \eqref{eq:Lines} are non-genuine, i.e., they attach to topological surfaces. Upon insertion of such a line, one half-space must be stacked with the corresponding topological surface. Stacking these surfaces implements shifts of the discrete $\theta$-parameters, the  $(-1)$-form symmetry dual to the gauged 1-form symmetry.

These topological surface operators have concrete extra-dimensional descriptions. The non-genuine line operators are constructed from branes that cannot end at infinity for the chosen topological boundary condition. When wrapped on non-compact cycles they must therefore bend and run along the asymptotic boundary. This identifies the topological surfaces as D$(\ell+1)$-branes wrapped on asymptotic torsional $\ell$-cycles $\Sigma_\ell$, for $\ell=1,3,5$ \cite{YuParameterSpace2025}.

Taking our starting point with ordinary cohomology, the couplings of these branes to the 2-form gauge fields can be schematically written as
\be\label{topterm}
\int_{\Sigma_\ell}
\frac{C_{\ell+2}^{\mathrm{RR}}}{2\pi}=q_\ell\frac{\widetilde C_2^{(\ell)}}{2\pi}\,, \qquad q_\ell\in\Q\,,
\ee
where the rational coefficients depend on the normalization of the cohomological generators. In going from cohomology to K-theory these couplings organize into couplings to the 2-form fields $B_2^{(k)}$ of \eqref{eq:SymTFT}. Denoting their restrictions to the topological boundary by $C_2^{(k)}$, the corresponding spacetime filling topological terms are
\be\label{thetaterm}
S_{\theta\text{-term}}^{(\text{2D})} =\sum_k\theta_k\int C_2^{(k)}\,, \qquad \theta_k\in\Z_{N_k}\,.
\ee
Importantly, the group of discrete $\theta$-shifts inherits the extension structures of the K-theory group $\bar K^0_\Gamma(S^7)$.


More generally, mixed polarizations correspond to gauging subgroups
\be
H\subset\widehat{\mathbb D^{(1)}}\,,
\ee
of the 1-form symmetry. At the topological boundary this amounts to fixing the image of the 2-form gauge field in the quotient $\widehat{\mathbb D^{(1)}}/H$ and summing over its lifts to $\widehat{\mathbb D^{(1)}}$. The genuine line operators are those whose charges lie in the annihilator
\be
H^\perp=
\left\{
q\in\mathbb D^{(1)} \;\middle|\; \chi(q)=1\ \text{for all }\chi\in H
\right\}.
\ee
The resulting 2D theories have residual 1-form symmetry $\widehat{\mathbb D^{(1)}}/H$ and a dual $(-1)$-form symmetry $\widehat H$. Taking the Pontryagin dual of the short exact sequence defining the residual 1-form symmetry gives
\be\label{eq:MixedPolarizations}
0\rightarrow H^\perp
\rightarrow\mathbb D^{(1)}
\rightarrow\widehat H
\rightarrow 0 \,.
\ee
The map onto $\widehat H$ assigns to a line charge its character restricted to the gauged subgroup. Its image determines the shift of the discrete $\theta$-parameter across the corresponding line, up to a conventional sign. Its kernel collects the charges of genuine line operators separating universes at fixed $\theta$.

In this manner, the original universes of the electric polarization organize into families of $|H^\perp|$ universes for each of the $|H|$ discrete $\theta$-parameters. Importantly, the sequence \eqref{eq:MixedPolarizations} need not split. Consequently, the charges of lines interpolating between universes and those interpolating between different discrete $\theta$-parameters need not be independently generated.

To illustrate this, consider $X=\C^4/\Z_2$ and gauge the order-two subgroup $H\cong\Z_2$ of the $\Z_8$ 1-form symmetry. The sequence \eqref{eq:MixedPolarizations} then takes the form
\be
0\rightarrow\Z_4
\xrightarrow{\ \times2\ }\Z_8
\xrightarrow{\ \mathrm{mod}\,2\ }\Z_2
\rightarrow 0\,.
\ee
We obtain two choices of discrete $\theta$-parameter, with four universes for each choice. Line operators constructed from D4/D2-branes are genuine, while those carrying the generating D6-brane charge are non-genuine and interpolate between the two choices of $\theta$. Stacking two copies of the generating D6-brane line charge leaves the discrete $\theta$-parameter invariant but produces a non-trivial D4-brane line charge, interpolating between distinct universes at fixed $\theta$. In particular, there is no order-two line charge implementing the non-trivial $\theta$-shift. The analogous phenomenon occurs upon gauging the order-four subgroup, in which case four copies of the generating D6-brane charge produce a non-trivial genuine D2-brane charge.

\subsection{Relative Edge Systems: RR Fluxes and Charged Particles}
\label{sec:2DEdgeIIA}

Having constructed the 3D symmetry theories and discussed their topological boundary conditions, we now turn to the effective 2D theories at their physical boundaries. We will be interested in determining the localized degrees of freedom, their effective couplings, and the spectrum of charged particles. In particular, we wish to understand to what extent the screening relations of \eqref{eq:KPresentation} are realized dynamically.

We consider isolated terminal singularities $\C^4/\Gamma$ and smooth crepant resolutions $\widetilde{\C^4/\Gamma}$. In both cases we distinguish closed-string and D-brane contributions.

For terminal singularities we work directly at the orbifold point and consider the geometric engineering limit $g_s\rightarrow0$. The localized perturbative degrees of freedom are accessible through the twisted sectors of the orbifold CFT, which we organize using Chen-Ruan orbifold cohomology and K-theory. While compactly supported K-theory determines the possible charges of localized D-brane particles, it does not determine their masses. We therefore distinguish different scenarios according to which charges are carried by dynamical particles surviving the geometric engineering limit and determine the resulting 1-form symmetries.

For smooth crepant resolutions we work at weak but finite string coupling and consider the effective physics as a function of the K\"ahler moduli. The localized closed-string degrees of freedom are accessible through dimensional reduction with respect to square-integrable harmonic forms. In large volume regimes the charged spectrum can be studied using D-branes wrapping calibrated compact cycles \cite{HarveyLawson1982,Aspinwall:1995rb, Aspinwall:2001dz}. We discuss the resulting gauge theories and the quantization of the supersymmetric worldline theories of wrapped D-branes \cite{Witten:1996qb,Huang:2026mwe}, which determines their contribution to the 2D BPS particle spectrum.

\subsubsection{Closed-String Contributions}
\label{sec:ClosedStringsIIA}

We first determine the localized closed-string contributions at terminal singularities $\C^4/\Gamma$, with $\mathcal N=(p,p)$ supersymmetry, $p=3,4,5,6,8$. We then discuss how the effective description changes for smooth crepant resolutions. Our main concern is the RR gauge sector, its flux quantization, and its couplings to the NSNS sector.

\medskip
\noindent{\bf Terminal Singularities $\C^4/\Gamma$:}
We first determine the localized perturbative string spectrum, extending discussion of \cite{Sen:1996na,Bergman:2001ax}. Consider closed strings in the twisted sector associated to $\gamma\neq 1$ in $\Gamma$. Diagonalizing
\be\label{gamma}
\gamma=
\lb
e^{2\pi i\alpha_\gamma},
e^{-2\pi i\alpha_\gamma},
e^{2\pi i\beta_\gamma},
e^{-2\pi i\beta_\gamma}
\rb\,,
\qquad
0<\alpha_\gamma,\beta_\gamma\leq\frac12\,,
\ee
we recall that a complex worldsheet boson and its NS fermion with twist $\nu$ contribute $-1/8+\min(\nu,1-\nu)/2$ to the chiral NS vacuum energy. The total chiral NS vacuum energy is then
\be\label{eq:NSmin}
E_{0,\mathrm{NS}}
=-\frac12+\alpha_\gamma+\beta_\gamma\,.
\ee
The minimum energy cost of satisfying the GSO projection is $1/2-\max(\alpha_\gamma,\beta_\gamma)$, including the possibility of fermionic zero modes. Consequently,
\be
E_{\mathrm{NS,min}}
\geq -\frac12+\alpha_\gamma+\beta_\gamma
+\frac12-\max(\alpha_\gamma,\beta_\gamma)
=\min(\alpha_\gamma,\beta_\gamma)>0\,.
\ee
Therefore, none of the twisted NSNS, NSR and RNS sectors contain massless physical states. Propagating massless twisted RR bosons are also excluded by this absence of massless twisted fermions. Indeed, the preserved supersymmetry is nonchiral $\mathcal N=(p,p)$, with
\be
\{Q_\pm^A,Q_\pm^B\}
=2\delta^{AB}(H\pm P)\,,
\qquad A,B=1,\ldots,p\,.
\ee
For any propagating massless excitation, $E=|P|>0$, at least one chirality of supercharges has a positive anticommutator. Any such excitation must therefore have a fermionic superpartner in the same twisted sector.

It thus remains to discuss the RR sector. The localized RR ground states instead give rise to non-propagating 1-form gauge fields in 2D \cite{Sen:1996na,Bergman:2001ax}. These are geometrized by the middle-degree Chen-Ruan orbifold cohomology classes, with the reduction schematically taking the form
\be
C_5^{\mathrm{RR}}
=A_1^{(\mu)}\wedge\phi_\mu^{(2,2)}+\dots\,,
\qquad
\phi_\mu^{(2,2)}
\in H_{\mathrm{CR}}^{2,2}(\C^4/\Gamma)
\cong\C^{r-1}\,,
\ee
where $\mu=1,\ldots,r-1$ and $r=|\mathrm{Irrep}(\Gamma)|$. The untwisted modes are non-normalizable and are treated as background fields.

We normalize the localized RR modes with respect to the compactly supported K-theory generators $\beta_\mu$ introduced around \eqref{eq:KPresentation}. For $\C^4/\Z_2$ the normalization of the twisted RR kinetic term was determined in \cite{Bergman:2001ax} by relating it to the open-string supersymmetry index of fractional D-particles. The corresponding index for general $\Gamma$ is the McKay Euler pairing \eqref{math:euler-matrix}. Extending this normalization to general $\Gamma$, the computation in appendix~\ref{app:termsing} gives
\be\label{G_munu}
\int_X\phi_\mu^{(2,2)}\wedge*\phi_\nu^{(2,2)}
=\int_X\phi_\mu^{(2,2)}\wedge\phi_\nu^{(2,2)}
=K_{\mu\nu}\,,
\ee
where the integrals denote the corresponding twisted-sector pairings and we have used the self-duality of the localized middle-degree RR modes.

The 2D gauge sector further couples to the NSNS 2-form $B_2^{\mathrm{NS}}$. These couplings originate from the ten-dimensional terms \cite{VafaWitten1995,Dasgupta:1996yh,Bergman:2001ax}
\be
S_{\mathrm{IIA}}^{(\mathrm{top})}
\supset
\int B_2^{\mathrm{NS}}\wedge
\lb
\frac{p_1^2-4p_2}{192}
+\frac12
\frac{F_4^{\mathrm{RR}}}{2\pi}
\wedge
\frac{F_4^{\mathrm{RR}}}{2\pi}
\rb\,,
\ee
where we have set lower-degree RR fluxes to zero and normalized $B_2^{\mathrm{NS}}$ such that a fundamental string couples through $\int B_2^{\mathrm{NS}}$.

The gravitational contribution to the fundamental-string charge is
\be
Q_{\mathrm{NS}}^{(\mathrm{grav})}
=\int_X\frac{p_1^2-4p_2}{192}
=-\frac1{24}\int_X c_4(TX)\,,
\ee
where the last equality holds for Calabi-Yau fourfolds. At the orbifold point the relevant Euler characteristic is the stringy orbifold Euler characteristic
\be
\chi_{\mathrm{orb}}(\C^4/\Gamma)
=\frac1{|\Gamma|}
\sum_{\substack{g,h\in\Gamma\\gh=hg}}
\chi\lb(\C^4)^{g,h}\rb
=|\mathrm{Conj}(\Gamma)|\,.
\ee
As $X$ is non-compact, we need to distinguish bulk and boundary contributions to the Euler characteristic. Recall that for a flat ball $B^8$ the Gauss-Bonnet boundary term accounts for its entire Euler characteristic, $\chi(B^8)=1$. As $\Gamma$ acts freely on $S^7$, the corresponding boundary integral on $S^7/\Gamma$ evaluates to $1/|\Gamma|$. Subtracting this contribution from the stringy Euler characteristic gives the localized gravitational charge \cite{Bergman:2009zh}
\be\label{Q_ns}
Q_{\mathrm{NS}}^{(\mathrm{grav})}
=-\frac1{24}\lb
|\mathrm{Conj}(\Gamma)|-\frac1{|\Gamma|}
\rb\,.
\ee
We collect examples of these charges in table~\ref{tab:NScharges}.

\begin{table}[t]
\centering
\small
\setlength{\tabcolsep}{9pt}
\renewcommand{\arraystretch}{1.5}
\begin{tabular}{l|ccccc}
\hline
$\Gamma$
& $\Z_N$
& $\mathrm{Dic}_n$
& $2T$
& $2O$
& $2I$\\
\hline
$\chi_{\mathrm{orb}}$
& $N$
& $n+3$
& $7$
& $8$
& $9$\\
$Q_{\mathrm{NS}}^{(\mathrm{grav})}$
\rule[-1.5em]{0pt}{3.5em}
& $-\dfrac{N^2-1}{24N}$
& $-\dfrac{4n(n+3)-1}{96n}$
& $-\dfrac{167}{576}$
& $-\dfrac{383}{1152}$
& $-\dfrac{1079}{2880}$\\
\hline
\end{tabular}
\caption{Gravitational contributions to the fundamental-string
charge of isolated terminal quotients $\C^4/\Gamma$.
We use the group conventions of table~\ref{tab:noncyclic-links}
and include the cyclic quotients for completeness.}
\label{tab:NScharges}
\end{table}

Further, expanding the internal RR four-form flux with respect to the localized modes,
\be
F_4^{\mathrm{RR}}
=F_0^{(\mu)}\phi_\mu^{(2,2)}+\dots\,,
\qquad
f^\mu=\frac{F_0^{(\mu)}}{2\pi}\,,
\ee
the leading localized effective action takes the form
\be\ba
S\:\!^\prime_{\!\text{2D}}
&=S_{\text{flux}}^{\text{(RR)}}
+S_{\text{top}}^{\text{(NS)}}
+S_{\text{top}}^{(\text{mix})}\,,\\[0.5em]
S\:\!^\prime_{\!\text{2D}}
&=-\sum_{\mu\nu}\frac{K_{\mu\nu}}{2g_{\text{2D}}^2}
\int F_2^{(\mu)}\wedge *F_2^{(\nu)} +\int B_2^{\text{NS}}\lb
Q_{\text{NS}}^{\text{(grav)}}
+\frac12K_{\mu\nu}
\frac{F_0^{(\mu)}}{2\pi}
\frac{F_0^{(\nu)}}{2\pi}
\rb\,.
\ea\ee
Here $F_2^{(\mu)}=dA_1^{(\mu)}$ and the democratic RR duality constraints are understood. Finally, the one-loop gravitational $B_2^{\mathrm{NS}}$ coupling is accompanied by purely gravitational higher-derivative terms. In particular, the term proportional to the eight-dimensional Euler density contributes to the tension of the singularity \cite{Gukov:2002iq}. Using the same localized Euler characteristic as in \eqref{Q_ns}, this gives
\be
S_{\mathrm{tension}}^{(\mathrm{grav})}
=-T_{\mathrm{F1}}Q_{\mathrm{NS}}^{(\mathrm{grav})}
\int\mathrm{vol}_2\,.
\ee
Our final result for the localized 2D effective action including background couplings is then
\be\label{eq:finalaction}
S_{\text{2D}}= S_{\text{flux}}^{\text{(RR)}}
+S_{\text{top}}^{\text{(NS)}}
+S_{\text{top}}^{(\text{mix})}+S_{\mathrm{tension}}^{(\mathrm{grav})}\,.
\ee

The variables $F_0^{(\mu)}$ are not independent scalar degrees of freedom. They are related to the electric fields by the ten-dimensional RR duality constraint \cite{Bergshoeff:2001pv,Gukov:2002iq}. In conventions where the RR potentials are normalized with respect to their D-brane Wess-Zumino couplings, this constraint reads
\be\label{f6}
F_6^{\mathrm{RR}}
=\pm\frac{\mu_4}{\mu_2}*_{10}F_4^{\mathrm{RR}}
=\pm\frac{T_{\mathrm{F1}}}{2\pi}
*_{10}F_4^{\mathrm{RR}}\,,
\ee
where $\mu_p=(2\pi)^{-p}\ell_s^{-(p+1)}$ and $T_{\mathrm{F1}}=1/(2\pi\ell_s^2)$. Using the self-duality of the internal modes and choosing the corresponding orientation conventions, we obtain
\be\label{f0}
*_2F_2^{(\mu)}=T_{\mathrm{F1}}f^\mu\,.
\ee
Overall the system at an isolated terminal singularity is thus described by the action \eqref{eq:finalaction} subject to the constraint \eqref{f0}.

From here, to characterize the RR flux sectors we compactify the spatial direction on a circle. In the electric polarization Wilson-line charges take values in $\Lambda_\Gamma^*$, so that the gauge field holonomies have period lattice $2\pi\Lambda_\Gamma$. At vanishing external NSNS background the conjugate
electric fluxes are therefore quantized,
\be
p_\mu=\frac{K_{\mu\nu}}{g_{\mathrm{2D}}^2}
*_2F_2^{(\nu)}\,,
\qquad p\in\Lambda_\Gamma^*\,.
\ee
The K-theoretic quantization of the internal RR flux gives $f=K^{-1}p$ in the basis of compactly supported generators of \eqref{eq:KPresentation}, working in unshifted flux conventions \cite{SzaboValentino2010}. Matching the two descriptions using \eqref{f0} fixes
\be\label{eq:couplings}
g_{\mathrm{2D}}^2=T_{\mathrm{F1}}
=\frac1{2\pi\ell_s^2}\,,
\ee
which remains finite in the geometric engineering limit $g_s\rightarrow0$. This can also be computed directly from compactification. For this, use the Wess-Zumino normalization of the RR potentials, with $\mu_p=(2\pi)^{-p}\ell_s^{-(p+1)}$. In the $C_5^{\mathrm{RR}}$ duality frame at vanishing NSNS background, \eqref{G_munu} gives the reduction \cite{Bergshoeff:2001pv,Gukov:2002iq}
\be
-\frac{1}{4\kappa_{10}^2\mu_4^2}
\int F_6^{\mathrm{RR}}\wedge *_{10}F_6^{\mathrm{RR}}
\quad\longrightarrow\quad
-\frac{K_{\mu\nu}}{4\kappa_{10}^2\mu_4^2}
\int F_2^{(\mu)}\wedge *_2 F_2^{(\nu)}\,.
\ee
With $2\kappa_{10}^2=(2\pi)^7\ell_s^8$, the 2D gauge coupling is therefore  $g_{\mathrm{2D}}^2=2\kappa_{10}^2\mu_4^2 =1/2\pi\ell_s^2=T_{\mathrm{F1}}$.

The electric flux is constant away from charged sources. The RR energy density and fundamental-string charge are
\be\label{Q_nsf}
\ba
\mathcal H_{\mathrm{flux}}(p)
&=\frac{g_{\mathrm{2D}}^2}{2}p^TK^{-1}p\,,\\
Q_{\mathrm{NS}}(f)
&=Q_{\mathrm{NS}}^{(\mathrm{grav})}
+\frac12f^TKf
=Q_{\mathrm{NS}}^{(\mathrm{grav})}
+\frac12p^TK^{-1}p\,.
\ea
\ee
Including the gravitational tension, we obtain the tension-charge relation $T(p)=T_{\mathrm{F1}}Q_{\mathrm{NS}}(f)$, generalizing the result of \cite{Bergman:2001ax} for $\C^4/\Z_2$. Further, the restriction of $p$ to the asymptotic boundary determines the class $[p]\in\mathbb D^{(1)}$, as discussed in section~\ref{sec:TopologicalBCsIIA}.

A charged particle with worldline $W$ and charge $q\in\Lambda_\Gamma^*$ sources an electric flux jump
\be
dp_\mu=q_\mu\delta_1(W)\,.
\ee
For compact D-brane configurations of charge $n\in\Lambda_\Gamma$ we have $q=Kn$. Across their worldlines the fluxes shift as $p\mapsto p+Kn$, or equivalently $f\mapsto f+n$. The induced fundamental-string charge changes by\footnote{For odd $K$ these charge jumps can be half-integral in unshifted flux conventions. Their quantization requires additional data concerning the RR quadratic refinement and brane worldvolume couplings. The mutual string-creation pairing below is unaffected by this ambiguity.}
\be\label{deltaQ}
\Delta Q_{\mathrm{NS}}
=f^TK\Delta f+\frac12\Delta f^TK\Delta f
=p^Tn+\frac12n^TKn\,.
\ee
Consequently, under $B_2^{\mathrm{NS}}\mapsto B_2^{\mathrm{NS}}+d\Lambda_1$ we have
\be\label{deltaS}
\delta_\Lambda S_{\mathrm{2D}}^{(\mathrm{NS})}
=-\int dQ_{\mathrm{NS}}\wedge\Lambda_1\,.
\ee
This variation must be canceled by the charged particle and its attached fundamental strings.

Exchanging two D-brane particles of charges $n,m\in\Lambda_\Gamma$ changes their attached fundamental-string charges. Denoting by $\Delta_n$ the difference across a flux jump by $Kn$, we obtain the following string-creation formula for isolated terminal Calabi-Yau fourfold quotients,
\be\label{eq:McKayStringCreation}
N_{\mathrm{F1}}(n,m)
=\Delta_m\Delta_n Q_{\mathrm{NS}}
=n^TKm\,.
\ee
The signed number of fundamental strings created upon crossing two D-brane particles is thus their McKay Euler pairing, generalizing the string-creation effect of \cite{Bergman:2001ax}.

It remains to determine which transitions between the RR flux sectors are dynamically realized in the geometric engineering limit. Finally, recall that on smooth Calabi-Yau fourfolds supersymmetric four-form fluxes are of type $(2,2)$ and primitive \cite{Gukov:1999ya}. The analogous primitivity condition is trivially satisfied at the level of Chen-Ruan orbifold cohomology for terminal singularities, as there are no localized $(1,1)$-classes.

\medskip
\noindent{\bf Calabi-Yau fourfolds
$\widetilde{\C^4/\Gamma}$:} For smooth crepant resolutions of isolated quotient singularities we work at weak but finite string coupling. In contrast to terminal singularities, the localized closed-string sector now also contains propagating degrees of freedom, namely the complexified K\"ahler moduli
\be
t^a=\int_{\Sigma_2^{(a)}}(B_2^{\mathrm{NS}}+iJ)\,,
\ee
and their superpartners. The $r-1$ localized RR gauge fields are now constructed from the periods of $C_3^{\mathrm{RR}}$, $C_5^{\mathrm{RR}}$ and $C_7^{\mathrm{RR}}$ over compact 2-, 4- and 6-cycles, respectively. For ALE crepant resolutions the corresponding internal harmonic forms are square-integrable \cite{HauselHunsickerMazzeo2004}.

The RR kinetic pairing depends on K\"ahler moduli and is no longer given by the reduced Euler pairing $K$. Denoting the RR kinetic matrix in the integral K-theory basis by $\mathcal G_{\mu\nu}(t,\bar t)$, incorporating the dependence on the internal NSNS $B$-field, we obtain the RR flux energy density
\be
\mathcal H_{\mathrm{flux}}(t,\bar t;p)
=\frac12p^T\mathcal G(t,\bar t)^{-1}p\,,
\ee
in the absence of shifts in the RR flux quantization \cite{HaackLouisMarquart2001,Gukov:2002iq}. In contrast to the terminal case, the RR flux energy density now depends on the K\"ahler moduli and hence contributes to their scalar potential, for the terminal case we have $\mathcal{G}\rightarrow K/g_{\text{2D}}^2$.

The gravitational contribution to the fundamental-string charge is again given by \eqref{Q_ns}, since the ALE boundary contribution is $1/|\Gamma|$ and, by the McKay correspondence, $\chi(\widetilde X)=|\mathrm{Conj}(\Gamma)|$. The flux contribution now receives additional terms from RR fluxes of degrees two and six. Setting the Romans mass to zero, the fundamental-string charge is \cite{Gukov:2002iq}
\be
Q_{\mathrm{NS}}=
Q_{\mathrm{NS}}^{(\mathrm{grav})}
+\int_{\widetilde X}\lb
\frac12\frac{F_4^{\mathrm{RR}}}{2\pi}
\wedge\frac{F_4^{\mathrm{RR}}}{2\pi}
-\frac{F_2^{\mathrm{RR}}}{2\pi}
\wedge\frac{F_6^{\mathrm{RR}}}{2\pi}
\rb\,,
\ee
where only the internal components of the RR field strengths enter.

For non-isolated quotients the asymptotic boundary itself contains singular strata. In the context of curvature-induced D3-brane charges, \cite{ApruzziGiacomelliSchaferNameki2020} computed the resulting boundary contributions for several cyclic fourfold quotients, distinguishing contributions from the smooth and singular strata of the boundary. Here we propose a general prescription for computing their sum directly from the orbifold action.

From the orbifold CFT perspective, commuting pairs $(g,h)$ with positive-dimensional common fixed loci have additional fermionic zero modes. Such sectors do not contribute to the localized 2D tadpole in the flat orbifold background. Geometrically, their contribution to the Euler characteristic ``leaks" to infinity along the non-compact fixed loci. This motivates identifying the total boundary contribution with the corresponding terms in the stringy Euler characteristic. We then obtain
\be\label{eq:NSchargeNonIsolated}
Q_{\mathrm{NS}}^{(\mathrm{grav})}
=-\frac{\chi_{\mathrm{bulk}}}{24}\,,
\qquad
\chi_{\mathrm{bulk}}
=\frac1{|\Gamma|}
\sum_{\substack{g,h\in\Gamma\\[0.3em]gh=hg\\[0.3em]
(\C^4)^{g,h}=\{0\}}}1\,,
\ee
where $(\C^4)^{g,h}$ denotes the common fixed locus of $g$ and $h$. For isolated singularities this excludes only the completely untwisted sector and we recover \eqref{Q_ns}.

As a check, consider the product of two ADE singularities $X=\C^2/\Gamma_1\times\C^2/\Gamma_2$. The sum in \eqref{eq:NSchargeNonIsolated} factorizes, giving
\be
\chi_{\mathrm{bulk}}
=\prod_{i=1}^2\lb
|\mathrm{Conj}(\Gamma_i)|-\frac1{|\Gamma_i|}
\rb\,.
\ee
This agrees with Gauss-Bonnet on the product of the two ALE resolutions, where the Euler density factorizes. The three cyclic quotients in table~\ref{tab:NSchargesNonIsolated} admit no crepant resolution, since their symplectic reflections generate only proper subgroups of $\Gamma$ \cite{Verbitsky2000}. For these quotients \eqref{eq:NSchargeNonIsolated} reproduces the bulk Euler characteristics $3$, $9/2$ and $16/3$ in equation~(A11) of \cite{ApruzziGiacomelliSchaferNameki2020}. Together, these checks support the validity of \eqref{eq:NSchargeNonIsolated} for general Calabi-Yau fourfold quotients, irrespective of the existence of a crepant resolution.

\begin{table}[t]
\centering
\small
\setlength{\tabcolsep}{4pt}
\renewcommand{\arraystretch}{1.5}
\begin{tabular*}{\linewidth}{@{\extracolsep{\fill}}l|ccccc@{}}
\hline
$\Gamma$
& $\Z_N\times\Z_M$
& $\Z_4$
& $\Z_6$
& $\Z_6$
& $\Z_2\wr S_2$\\
Action
& Product wrt $\C^2\oplus \mathbb{C}^2$
& $(1,3,2,2)$
& $(1,5,3,3)$
& $(1,5,2,4)$
& Wreath\\
\hline
$\chi_{\mathrm{orb}}$
& $NM$
& $4$
& $6$
& $6$
& $5$\\
$\chi_{\mathrm{bulk}}$
& $\dfrac{(N^2-1)(M^2-1)}{NM}$
& $3$
& $\dfrac92$
& $\dfrac{16}{3}$
& $\dfrac{27}{8}$\\[0.8em]
$Q_{\mathrm{NS}}^{(\mathrm{grav})}$
\rule[-1.2em]{0pt}{2.8em}
& $-\dfrac{(N^2-1)(M^2-1)}{24NM}$
& $-\dfrac18$
& $-\dfrac3{16}$
& $-\dfrac29$
& $-\dfrac9{64}$\\
\hline
\end{tabular*}
\caption{Localized gravitational contributions to the
fundamental-string charge for non-isolated quotient singularities.
The wreath product $\Z_2\wr S_2=\Z_2^2\rtimes S_2$
acts on $\C^2\oplus \mathbb{C}^2$ with $S_2$ exchanging
the two factors.}
\label{tab:NSchargesNonIsolated}
\end{table}

\subsubsection{D-brane Contributions}
\label{sec:DbranesIIA}

We now turn to the spectrum of dynamical charged particles. For terminal singularities, we ask to what extent the screening relations \eqref{eq:KPresentation} are realized in the geometric engineering limit $g_s\rightarrow0$. For smooth Calabi-Yau fourfolds, we consider D-branes wrapped on calibrated cycles and the quantization of their moduli spaces \cite{Witten:1996qb,Huang:2026mwe}.\medskip

\noindent {\bf Terminal Singularities $\mathbb{C}^4/\Gamma$:}
Let $\Lambda_{\mathrm{dyn}}\subseteq\Lambda_\Gamma$ denote the sublattice generated by the charges of dynamical matter surviving the geometric engineering limit, including confined constituents. The universes of the effective 2D theory are then labelled by
\be\label{eq:dynamicaluniverses}
\mathcal U_{\mathrm{IR}}
=\frac{\Lambda_\Gamma^*}{K\Lambda_{\mathrm{dyn}}}\,.
\ee
Since $K$ is non-degenerate, we have the short exact sequence
\be\label{eq:dynamicalscreening}
0\longrightarrow
\Lambda_\Gamma/\Lambda_{\mathrm{dyn}}
\xrightarrow{\;K\;}
\mathcal U_{\mathrm{IR}}
\longrightarrow
\mathbb D^{(1)}
\longrightarrow0\,.
\ee
For $\Lambda_{\mathrm{dyn}}=\Lambda_\Gamma$ we recover the K-theoretic defect group \eqref{eq:KTH}. For $\Lambda_{\mathrm{dyn}}=0$ each RR electric flux defines a distinct universe and the effective theory exhibits a continuous $U(1)^{r-1}$ electric 1-form symmetry.

A microscopic determination of $\Lambda_{\mathrm{dyn}}$ lies beyond the scope of this work.\footnote{ The localized charge lattice $\Lambda_\Gamma\cong R(\Gamma)/\mathbb Z[\mathrm{Reg}]$ is generated by fractional D0-branes of mass and untwisted D0-charge \cite{Diaconescu:1999dt,Bergman:2001ax}
\be\label{eq:Mass}
M_{\mathrm{D0}}^\rho
=\frac{\dim(\rho)}{|\Gamma|g_s\ell_s}\,,
\qquad
Q_{\mathrm{D0}}^\rho
=\frac{\dim(\rho)}{|\Gamma|}\,.
\ee
These decouple as $g_s\rightarrow0$. One may also consider fractional D0-brane-anti-D0-brane pairs labelled by distinct irreducible representations $\rho,\sigma$ of equal dimension. Such pairs carry vanishing net D0-charge and are tachyon-free, since the open-string NS tachyon has multiplicity $\dim\operatorname{Hom}_\Gamma(\rho,\sigma)=0$ after the orbifold projection \cite{Schwarz:2001sf}. Massless stretched fermions contribute a repulsive linear interaction at annulus order \cite{Bergman:2001ax}, leaving the leading $g_s^{-1}$ scaling of the constituent masses unchanged. The existence of lighter non-perturbative representatives remains open.} Even so, we can characterize the interactions of charged particles independently of their intrinsic masses. In 2D their worldlines are domain walls across which the RR electric flux jumps by $Kn$. The energy densities on either side generically differ, giving rise to a constant force on the particle.

Consider a particle-antiparticle pair of charges $n,-n$ and intrinsic mass $m_n$ in a background of flux $p$. At separation $L$, with intervening flux $p+Kn$, its static energy in the Maxwell approximation, relative to the background, is\footnote{Here we have isolated the contribution of the RR electric flux to the interaction energy. Depending on the choice of background, additional contributions arise from fundamental strings ending on the particles, as discussed around \eqref{deltaS}.}
\be\label{eq:confiningpotential}
E(L)=2m_n+\sigma_p(n)L\,,
\qquad
\sigma_p(n)=T_{\mathrm{F1}}
\left(p^Tn+\frac12n^TKn\right)\,.
\ee
Whenever $p$ is the unique minimum-tension representative of its asymptotic flux class, we have $\sigma_p(n)>0$ for all $n\neq0$. The Maxwell contribution to the interaction is thus linearly confining, even for intrinsically massless particles.

As an example, consider $\mathbb C^4/\mathbb Z_2$ with $K=(8)$ and asymptotic flux class $2\in\mathbb Z_8$. The unique minimum-tension representative is $p=2$. The two orderings of a pair of primitive charges give
\be
\ba
2\xrightarrow{~+1~}10\xrightarrow{~-1~}2\,,
&\qquad \sigma_2(1)=6T_{\mathrm{F1}}\,,\\
2\xrightarrow{~-1~}-6\xrightarrow{~+1~}2\,,
&\qquad \sigma_2(-1)=2T_{\mathrm{F1}}\,.
\ea
\ee
For massless constituents, balancing the localization energy $O(1/L)$ against the potential energy $\sigma_p(n)L$ gives the characteristic bound-state mass scale
\be
M_{\mathrm{bound}}\sim\sqrt{\sigma_p(n)}
\sim\ell_s^{-1}\,.
\ee
This dimensional estimate suggests a string-scale gap even for intrinsically massless constituents, barring further screening or light neutral states.

An interesting exception arises for degenerate minimum-tension flux vacua satisfying
\be\label{eq:degenerateflux}
2p^Tn=-n^TKn\,.
\ee
Returning to $\mathbb C^4/\mathbb Z_2$, the asymptotic flux class $4\in\mathbb Z_8$ admits two minimum-tension representatives $p=\pm4$. Particles of primitive charge can then be separated arbitrarily at fixed bulk energy provided their charges alternate,
\be
-4\xrightarrow{~+1~}4\xrightarrow{~-1~}-4
\xrightarrow{~+1~}4\xrightarrow{~-1~}\dots\,.
\ee
This is the mechanism underlying Coleman's half-asymptotic particles in the massive Schwinger model at $\theta=\pi$ \cite{Coleman:1976uz}. In particular, particles with intrinsic masses below the cut-off can survive as dynamical domain walls interpolating between these degenerate RR flux vacua.\medskip

\noindent {\bf Calabi-Yau fourfolds
$\widetilde{X}=\widetilde{\mathbb{C}^4/\Gamma}$:} Let us next consider smooth crepant resolutions at large volume and weak but finite string coupling. In this regime, charged BPS particles arise from D2-, D4- and D6-branes wrapping compact holomorphic cycles, together with D0-branes and their bound states.

While the McKay Euler pairing determines RR charges of these particles, a given charge may be realized by a family of supersymmetric brane configurations. Quantizing this family determines the multiplicities and quantum numbers of the corresponding BPS particles \cite{Witten:1996qb,Huang:2026mwe}. Here, our goal will be to determine these multiplicities, refined by the R-symmetry of the 2D theory. In particular, we will encounter examples in which the internal Witten index vanishes despite a non-trivial spectrum of BPS particles.

Let us first determine the universal contribution to the BPS spectrum from the broken supercharges. For $SU(4)$ holonomy the 2D theory has $\mc N=(2,2)$ supersymmetry, with vector and axial R-symmetries $U(1)_V\times U(1)_A$ generated by $F_V$ and $F_A$, respectively.  Denoting the complex supercharges by $Q_\pm$ and their adjoints by $\overline Q_\pm$, we use the conventions \cite{HoriVafa2000}
\be\label{eq:2d22alg}
\{Q_\pm,\overline Q_\pm\}=2(H\pm P)\,,\qquad
\{Q_+,Q_-\}=2Z\,,\qquad
\{Q_-,\overline Q_+\}=2\widetilde Z\,,
\ee
together with their conjugates. Here $H$ and $P$ denote the Hamiltonian and spatial momentum, while $Z$ and $\widetilde Z$ denote the central and twisted central charges, respectively. A BPS brane wrapping a holomorphic cycle carries twisted central charge $\widetilde Z$ and has $Z=0$ \cite{Gukov1999}. Denoting the corresponding compactly supported B-brane by $\mc F\in D^b\operatorname{Coh}_{\mathrm{cpct}} (\widetilde X)$, the twisted central charge in the large volume approximation is given by
\be\label{eq:Ztilde}
\widetilde Z(\mc F)\propto
\int_{\widetilde X}e^{-(B_2^{\mathrm{NS}}+iJ)}
\operatorname{ch}(\mc F)
\sqrt{\operatorname{Td}(\widetilde X)}\,.
\ee
For a brane wrapping a holomorphic cycle $\iota:S\hookrightarrow\widetilde X$ with holomorphic bundle $V$ we have $\mc F=\iota_*V$. Then, for example, in the case of a D2-brane wrapping a holomorphic curve $S=C$ with vanishing D0-charge, we obtain
\be
[C]=\sum_a n_a[\Sigma_2^{(a)}]\,,
\qquad
\widetilde Z\propto
\int_C(B_2^{\mathrm{NS}}+iJ)
=\sum_a n_at^a\,,
\ee
with complexified K\"ahler moduli $t^a$.\footnote{Throughout this discussion we work semiclassically at fixed values of the K\"ahler moduli. Whenever massless, these dynamical fields are subject to the infrared fluctuations underlying the Coleman-Mermin-Wagner theorem \cite{Coleman:1973ci,Witten:1997yu}. However, the RR flux potential discussed in section~\ref{sec:ClosedStringsIIA} may lift these moduli \cite{Gukov:2002iq}.}

Consider a massive BPS particle at rest and write $\widetilde Z=Me^{i\vartheta}$. While the absolute value of the twisted central charge determines the mass of the particle, its phase determines the preserved and broken supercharges, respectively,
\be
\mc Q=\frac{Q_+-e^{-i\vartheta}Q_-}{\sqrt2}\,,
\qquad
\mc Q_{\mathrm{br}}
=\frac{Q_++e^{-i\vartheta}Q_-}{\sqrt2}\,.
\ee
Indeed, by \eqref{eq:2d22alg} we have $\{\mc Q,\overline{\mc Q}\}=2(H-M)$ and $\{\mc Q_{\mathrm{br}},\overline{\mc Q}_{\mathrm{br}}\} =2(H+M)$. The preserved supercharges generate the $1$D $\mc N=2B$ supersymmetric quantum mechanics (SQM) on the worldline of the particle. Its supersymmetric ground states saturate the BPS bound $H=M$. On these states the broken supercharges give a single fermionic oscillator
\be
b=\frac{\mc Q_{\mathrm{br}}}{2\sqrt M}\,,
\qquad
\{b,b^\dagger\}=1\,,
\ee
generating the universal center-of-mass goldstino doublet $\mc H_{\mathrm{com}}$. Consequently, at fixed momentum the BPS Hilbert space factorizes as
\be
\mc H_{\mathrm{BPS}}
=\mc H_{\mathrm{com}}\otimes\mc H_0^{\mathrm{int}}\,,
\ee
where $\mc H_0^{\mathrm{int}}$ denotes the space of internal supersymmetric ground states. Each such state gives rise to one 2D short multiplet and it remains to determine these states and their R-charges.

Let us first determine which R-symmetry preserves a given BPS sector. The vector and axial R-symmetries act on the supercharges and hence on the twisted central charge by
\be
\ba
 \relax[F_V,Q_\pm]&=-Q_\pm\,,
&[F_V,\widetilde Z]&=0\,,\\
[F_A,Q_\pm]&=\mp Q_\pm\,,
&[F_A,\widetilde Z]&=2\widetilde Z\,.
\ea
\ee
An axial rotation shifts $\vartheta$ by twice the rotation angle. Consequently, at fixed nonzero twisted central charge only a $\Z_2$ subgroup of $U(1)_A$ survives. The vector R-symmetry instead preserves the BPS sector and descends to the R-symmetry of the worldline SQM. In particular,
\be
 \relax[F_V,\mc Q]=-\mc Q\,,
\qquad
[F_V,b^\dagger]=b^\dagger\,,
\ee
so that with symmetric ordering the two goldstino states carry vector R-charges $\pm1/2$.

To compute the vector R-charges of the internal ground states we require a geometric realization of $U(1)_V$. For this, recall that the holomorphic volume form $\Omega_{4,0}$ is bilinear in the covariantly constant spinor $\eta$ on $\widetilde X$. Consider a holomorphic isometry preserving $B_2^{\mathrm{NS}}$ and acting by
\be
\Omega_{4,0}\mapsto e^{2i\alpha}\Omega_{4,0}\,,
\qquad
\eta\mapsto e^{i\alpha}\eta\,.
\ee
Since this isometry preserves $J$, it leaves the complexified K\"ahler moduli and hence $\widetilde Z$ invariant. It thus realizes $U(1)_V$ up to mixing with flavor symmetries preserving $\Omega_{4,0}$. For $\C^4/\Gamma$ we take the overall phase rotation of $\C^4$ whenever it lifts to an isometry of the resolution. In our normalization each coordinate $z_i$ has charge $1/2$. The vector R-charges can therefore be determined from the action of this isometry on the worldline zero modes.

Let us now turn to the internal ground states. A characteristic feature of wrapped branes on Calabi-Yau fourfolds is the presence of fermionic zero modes in addition to the superpartners of the bosonic moduli \cite{Huang:2026mwe}. For instance, for a D2-brane wrapping a smooth rational curve $C\subset\widetilde X$, the spaces of infinitesimal deformations and obstructions are respectively $ H^0(C,N_{C/\widetilde X})$ and  $H^1(C,N_{C/\widetilde X})$, with $N_{C/\widetilde X}$ denoting the normal bundle of the curve. Both spaces contribute fermionic zero modes, while only the former supplies bosonic deformations. By adjunction and Riemann-Roch we have
\be
\deg N_{C/\widetilde X}=-2\,,
\qquad
h^0(C,N_{C/\widetilde X})
-h^1(C,N_{C/\widetilde X})=1\,.
\ee
Thus, whenever all infinitesimal deformations integrate to actual deformations, the rank of the obstruction bundle is one less than the complex dimension of the moduli space. To quantize a family of such branes we therefore require both the moduli space $\mc M$ and the bundle $\mc E$ of additional fermionic zero modes over $\mc M$.

More generally, both can be determined from a quiver description of the worldline SQM. For this, we expand the charge of the brane in a basis of fractional B-branes $\mc B_I$,
\be
[\mc F]=\sum_I N_I[\mc B_I]\,,
\qquad N_I\geq0\,.
\ee
Here we work in a stability chamber admitting such a description.\footnote{ Under the derived McKay correspondence \cite{BridgelandKingReid2001}, when available, the $\mc B_I$ are the images of the fractional D0-branes $\rho_I\otimes\mc O_0$.} The worldline theory is the dimensional reduction of a 2D $\mc N=(0,2)$ quiver gauge theory \cite{Franco:2015tna,Closset:2017bse}. Its gauge group and matter content are determined by
\be
\ba
\text{Vector multiplets:}\qquad
&\prod U(N_I)\,,\\[0.35em]
\text{Chiral multiplets:}\qquad
&\operatorname{Ext}^1_{\widetilde X}
(\mc B_J,\mc B_I)\,,\\[0.5em]
\text{Fermi multiplets:}\qquad
&\operatorname{Ext}^2_{\widetilde X}
(\mc B_J,\mc B_I)\,.
\ea
\ee
The latter two arise from open strings stretching from $\mc B_J$ to $\mc B_I$ and transform in bifundamental representations. By Serre duality,
\be
\operatorname{Ext}^2_{\widetilde X}
(\mc B_J,\mc B_I)
\cong
\operatorname{Ext}^2_{\widetilde X}
(\mc B_I,\mc B_J)^*\,,
\ee
so we choose one independent Fermi multiplet per dual pair. Each Fermi multiplet $\Lambda$ has two holomorphic couplings $E_\Lambda,J_\Lambda$ in the chiral fields, subject to the supersymmetry constraint
\be
\sum_\Lambda\Tr(E_\Lambda J_\Lambda)=0\,.
\ee
The overall diagonal $U(1)$ acts trivially on the matter fields. Its vector multiplet contains the position of the particle and its goldstino modes. We remove this multiplet in computing the internal ground states.

With this, the moduli space $\mathcal{M}$ of the brane is obtained as the Higgs branch of the quiver SQM. Denoting the chiral scalars by $\phi$, the remaining gauge group by $G$, its moment map by $\mu$ and the Fayet-Iliopoulos parameters by $\zeta$, we have
\be
\mc M=\left\{\phi\ \big|\ 
E_\Lambda(\phi)=J_\Lambda(\phi)=0\ \ \forall\,\Lambda\,,
\quad \mu(\phi)=\zeta\right\}/G\,,
\ee
where $\phi$ denotes the chiral scalars. Linearizing these equations modulo gauge transformations determines the tangent modes to $\mc M$. At the same time, the derivatives of the holomorphic couplings pair Fermi modes with chiral fermions in the massive directions. The unpaired Fermi modes of constant multiplicity form the bundle $\mc E$ over $\mc M$.

To make this explicit, consider vanishing $E$-potentials and collect the $J$-potentials into a section $\mathbf J$ of a bundle $\mc V$ over the ambient K\"ahler quotient $\mc A$ defined by the D-terms. The Fermi fields then take values in $\mc V^*$. Assuming the linearized equations capture the tangent space to $\mc M$, we obtain
\be\label{eq:FermiBundleSequence}
0\longrightarrow T\mc M\longrightarrow
T\mc A|_{\mc M}
\xrightarrow{\ d\mathbf J\ }
\mc V|_{\mc M}
\longrightarrow\mc E^*
\longrightarrow0\,.
\ee
Thus the tangent modes and massless Fermi modes are determined by the kernels of $d\mathbf J$ and its dual, respectively. For the family of rational curves considered below, $\mc E$ is precisely the obstruction bundle, with fiber $H^1(C,N_{C/\widetilde X})$ over $C$.

We restrict to smooth compact Higgs branches for which the low-energy dynamics is described by a $1$D $\mc N=2B$ non-linear sigma model on $\mc M$ coupled to $\mc E$. Quantizing the tangent fermions gives $(0,p)$-forms on $\mc M$, while exciting $s$ Fermi modes gives sections of $\Lambda^s\mc E^*$. With symmetric ordering the fermion vacuum transforms in the line bundle
\be
\lb K_{\mc M}\otimes\det\mc E\rb^{1/2}\,,
\ee
where $K_{\mc M}$ denotes the canonical bundle of $\mc M$. The existence of this square root is the condition for global fermion anomaly cancellation in the absence of an additional twist \cite{Hori:2014tda}.

We consider the case in which the internal supercharge acts, up to normalization, as the Dolbeault operator on the resulting bundle of fermion states.\footnote{ More generally, residual holomorphic couplings can introduce an additional differential. One then takes the cohomology of the full supercharge \cite[eqs.~(2.69) \& (2.70)]{Hori:2014tda}.} Consequently, writing $d=\dim_{\C}\mc M$ and $f=\operatorname{rk}\mc E$, the internal supersymmetric ground states are given by \cite{Hori:2014tda,Huang:2026mwe}
\be\label{eq:H0intGeneral}
\mc H_0^{\mathrm{int}}
=\bigoplus_{p=0}^{d}\bigoplus_{s=0}^{f}
H^p\lb\mc M,\,
(K_{\mc M}\otimes\det\mc E)^{1/2}
\otimes\Lambda^s\mc E^*\rb\,,
\ee
where $p$ and $s$ count the excited tangent and Fermi zero modes, respectively. Their sum determines the fermion parity of the state relative to the fermion vacuum.

Finally, introducing a fugacity $y$ for $U(1)_V$ and tensoring with the universal goldstino doublet, we obtain the R-charge character of the 2D BPS particles
\be\label{eq:BPScharacter}
\Tr_{\mc H_{\mathrm{BPS}}}y^{F_V}
=\lb y^{-1/2}+y^{1/2}\rb
\Tr_{\mc H_0^{\mathrm{int}}}y^{F_V}\,.
\ee
Here the action of $U(1)_V$ on the internal ground states is induced by its geometric action on $\mc M$ and $\mc E$ and the associated fermion vacuum. In particular, internal ground states of opposite fermion parity can cancel in the Witten index while contributing to \eqref{eq:BPScharacter}.\footnote{ It would be interesting to relate the full $(p,s)$-graded spectrum and its R-charges to refined Donaldson-Thomas invariants of local Calabi-Yau fourfolds.} We illustrate this for a D2-brane wrapping a line in $\P^3$ in section~\ref{sec:ExamplesIIA}.

\subsection{Examples: Terminal Singularities and Smooth Fourfolds}
\label{sec:ExamplesIIA}

We illustrate the preceding discussion with three terminal singularities and one smooth Calabi-Yau fourfold. For the former we focus on the extension structure of the defect group, the geometry of half-BPS line operators and the spectrum of RR electric fluxes. For the latter we study the quantization of wrapped D2-branes.

\subsubsection{Terminal Singularities: $\C^4/\Z_2$, $\C^4/\Z_3$ and $\C^4/\Z_5$}

Consider the isolated terminal singularities $\C^4/\Z_N$ of table~\ref{tab:TerminalExamplesIIA}. All non-trivial group elements have age two. Consequently, each contributes a single twisted $(2,2)$ class and hence a localized RR gauge field. The three examples differ in the amount of preserved supersymmetry and realize three distinct extension structures of the defect group.

\begin{table}[t]
\centering
\renewcommand{\arraystretch}{1.4}
\begin{tabular}{c|c|c|c}
$\Gamma$ & $\Z_2$ & $\Z_3$ & $\Z_5$\\
\hline\hline
Weights & $(1,1,1,1)$ & $(1,-1,1,-1)$
& $(1,-1,2,-2)$\\
SUSY $\mc N$ & $(8,8)$ & $(6,6)$ & $(4,4)$\\
\# RR gauge fields & $1$ & $2$ & $4$\\
\hline
Defect Group $\mathbb D^{(1)}$ & $\Z_8$
& $\Z_3\oplus\Z_9$ & $\Z_5^3$\\
BF levels & $8$ & $3,9$ & $5,5,5$\\
Universes $H^\perp$ & $\Z_4$ & $\Z_3^2$ & $\Z_5^2$\\
\hline
D2-brane orbits & $\operatorname{Gr}_2^+(\R^8)$
& $\P^3$ & $\P^1\sqcup\P^1$\\
Charge $Q_{\mathrm{NS}}^{(\mathrm{grav})}$
& $-\frac1{16}$ & $-\frac19$ & $-\frac15$
\end{tabular}
\caption{Terminal cyclic quotients and their
associated symmetry and flux data. Here $H^\perp$
labels the universes at fixed discrete
$\theta$-parameter upon gauging a subgroup
$H\cong\Z_N$ contained in a cyclic factor of
maximal order of the electric 1-form symmetry.}
\label{tab:TerminalExamplesIIA}
\end{table}

\medskip
\noindent {\bf Defect Groups and Symmetry Theories:}
In the basis of non-trivial irreducible representations, the reduced McKay Euler pairings \eqref{math:euler-matrix} are
\be\label{eq:TerminalEulerExamples}
K_{\Z_2}=(8)\,,
\qquad
K_{\Z_3}=
\begin{pmatrix}
6&-3\\
-3&6
\end{pmatrix}\,,
\qquad
K_{\Z_5}=5I_4-J_4\,,
\ee
where $I_n$ and $J_n$ denote the $n\times n$ identity matrix and the matrix with all entries equal to one, respectively. Their Smith normal forms determine the defect groups of table~\ref{tab:TerminalExamplesIIA} and the BF sectors of \eqref{eq:SymTFT},
\be\ba
S_{\mathrm{BF}}^{\Z_2}
&=\frac{8}{2\pi}\int_{M_3}B_2\wedge dc_0\,,\\[0.4em]
S_{\mathrm{BF}}^{\Z_3}
&=\frac{1}{2\pi}\int_{M_3}
\lb 3B_2^{(1)}\wedge dc_0^{(1)}
+9B_2^{(2)}\wedge dc_0^{(2)}\rb\,,\\[0.4em]
S_{\mathrm{BF}}^{\Z_5}
&=\frac{5}{2\pi}\sum_{k=1}^3
\int_{M_3}B_2^{(k)}\wedge dc_0^{(k)}\,,
\ea\ee
accompanied by the R-symmetry sectors with algebras $\mathfrak{so}(p)_l\oplus\mathfrak{so}(p)_r$ for $p=8,6,4$.

In all three examples the successive quotients of the filtration \eqref{eq:Filtration} (after the Poincar\'{e} duality) are $H_{2\ell-1}(S^7/\Z_N;\Z) \cong\Z_N$ for $\ell=1,2,3$. Choosing representatives $v,v^2,v^3$ for the D6-, D4- and D2-brane charges, respectively, with $v=t-1$, we obtain from appendix~\ref{app:Kth}
\be\ba
\Z_2:\qquad &v^2=-2v\,,\qquad v^3=4v\,,
\qquad 8v=0\,,\\
\Z_3:\qquad &v^3=-3v\,,\qquad 3v^2=9v=0\,,\\
\Z_5:\qquad &5v=5v^2=5v^3=0\,.
\ea\ee
Thus, for $\Z_2$ all three brane charges combine into a single cyclic factor, for $\Z_3$ only the D6- and D2-brane charges combine, while for $\Z_5$ all extensions split.

Finally, we exemplify the gauging of a subgroup $H\cong\Z_N$ of the electric 1-form symmetry, choosing in the respective Smith bases
\be
H_{\Z_2}=\langle4\rangle\,,\qquad
H_{\Z_3}=\langle(0,3)\rangle\,,\qquad
H_{\Z_5}=\langle(1,0,0)\rangle\,.
\ee
By \eqref{eq:MixedPolarizations} the remaining universes at fixed discrete $\theta$-parameter are labelled by $H^\perp$, given in table~\ref{tab:TerminalExamplesIIA}. Assuming the K-theoretic screening relations, we thus obtain $4$, $9$ and $25$ universes, respectively. Only in the last example does \eqref{eq:MixedPolarizations} split.\medskip

\noindent {\bf Half-BPS Line Operators:}
To determine the geometric orbits entering the surface operators \eqref{surface_op}, consider D2-branes wrapping cones over the asymptotic torsional one-cycles. Their linear supports lift to $\Z_N$-invariant oriented two-planes in $\R^8$.

For $\Gamma=\Z_2$ the generator acts by inversion and hence preserves every oriented two-plane. The D2-brane carries charge $q=4\in\Z_8$ and its orientation space is the full oriented Grassmannian
\be
O_4=\operatorname{Gr}_2^+(\R^8)
=\frac{SO(8)}{SO(2)\times SO(6)}\,.
\ee

For the quaternionic and hyperk\"ahler quotients, introduce real-linear coordinates
\be
w=(z_1,\bar z_2)\,,\qquad
u=(z_3,\bar z_4)\,.
\ee
Writing $\zeta_N=e^{2\pi i/N}$, the respective generators act by
\be\ba
\Z_3:\qquad &(w,u)\mapsto(\zeta_3w,\zeta_3u)\,,\\
\Z_5:\qquad &(w,u)\mapsto(\zeta_5w,\zeta_5^2u)\,.
\ea\ee
For $\Z_3$ the invariant two-planes are complex lines in $\C^4$, giving $O_q=\P^3$ for a fixed choice of orientation. For $\Z_5$ the two blocks carry inequivalent real representations. An invariant 2-plane must then be a complex line in either, giving 2 distinct orbits $O_{q_w}=\P^1_w$ and $O_{q_u}=\P^1_u$.

In all three examples the angular period of the D2-brane cone is $2\pi/N$. Integrating over the angular coordinate gives the coefficient $G(r;\Z_N)=\pi T_{\mathrm{D2}}r^3/N$ in \eqref{eq:DBI}, with the orbit metric induced from the oriented Grassmannian.\medskip

\noindent {\bf RR Electric Fluxes:}
Let us next determine which RR flux backgrounds cancel the gravitational F1 charge and whether charged particles can separate freely in these backgrounds.

In all three examples the inverse Euler pairing is proportional to the ordinary representation ring pairing on the augmentation ideal,
\be
K_{\Z_N}^{-1}
=\frac{N^2-1}{24N}
\lb I_{N-1}+J_{N-1}\rb\,.
\ee
Consequently, writing the electric flux as $p=\sum_{i=0}^{N-1}p_i\rho_i$ with $\sum_i p_i=0$, we obtain 
\be\label{eq:TerminalFluxExamples}
\frac{T(p)}{T_{\mathrm{F1}}}
=Q_{\mathrm{NS}}(p)
=\frac{N^2-1}{24N}
\lb\frac12\sum_{i=0}^{N-1}p_i^2-1\rb\,,
\ee
from \eqref{Q_nsf}. The gravitational contribution is therefore precisely cancelled by the shortest non-zero electric fluxes, i.e., the roots $p=\rho_i-\rho_j$ of $A_{N-1}$. These give $2$, $6$ and $20$ distinct asymptotic flux classes admitting backgrounds of vanishing tension, respectively.

Each such background is the unique minimum-tension representative of its asymptotic class. Indeed, the smallest linear force between oppositely charged particles due to the intervening RR electric flux is
\be
\min_{n\neq0}\frac{\sigma_p(n)}{T_{\mathrm{F1}}}
=3,\;2,\;1
\qquad\text{for}\qquad N=2,\;3,\;5\,,
\ee
by \eqref{eq:confiningpotential} respectively. Therefore, even in backgrounds of vanishing total tension, separating charged constituents generically costs an energy linear in their separation, with a coefficient of order the fundamental-string tension.

The Euler pairings also determine the signed multiplicities of fundamental strings created upon crossing D-branes. For identical elementary compactly supported charges these are $8$, $6$ and $4$, respectively, while for distinct elementary charges they are $-3$ and $-1$ for $\Z_3$ and $\Z_5$, respectively.

\subsubsection{Smooth Calabi-Yau Fourfolds: $\operatorname{Tot}(K_{\P^3})$}

Consider next the non-terminal singularity $\C^4/\Z_4(1,1,1,1)$ and its crepant resolution\footnote{ Writing $H=c_1(\mc O_D(1))$ for the hyperplane class of the exceptional divisor $D=\P^3$, the tangent sequence gives $c_2(T\widetilde X_4) =-10H^2$. Thus $\lambda=p_1/2=10H^2$ is even and there is no shifted flux quantization condition.}
\be
\widetilde X_4=\operatorname{Tot}(K_{\P^3})
=\operatorname{Tot}\lb\mc O_{\P^3}(-4)\rb\,.
\ee
The exceptional divisor $D=\P^3$ contains a single generator of each of the compact 2-, 4- and 6-cycle lattices, corresponding to the 3 non-trivial twisted sectors of ages 1, 2, 3, respectively.

We consider a D2-brane wrapping a line $L\simeq\P^1$ in $D$ with vanishing D0-charge. Working at large volume and vanishing background flux and $B$-field, we determine its electric charges and apply the construction of section~\ref{sec:DbranesIIA} to compute the multiplicities and R-charges of the resulting 2D BPS particles.\medskip

\noindent {\bf Defect Group and Electric Charges:}
The McKay Euler pairing and SNF are
\be\label{Z4-chi}
E_{\Z_4}=
\begin{pmatrix}
 2 & -4 &  6 & -4 \\
-4 &  2 & -4 &  6 \\
 6 & -4 &  2 & -4 \\
-4 &  6 & -4 &  2
\end{pmatrix}\,,
\qquad
\operatorname{SNF}(E_{\Z_4})
=\operatorname{diag}(2,2,16,0)\,.
\ee
The null vector is the regular representation and corresponds to a bulk D0-brane. We thus obtain three localized RR gauge fields and the defect group
\be
\mathbb D^{(1)}\cong
\Z_2\oplus\Z_2\oplus\Z_{16}\,,
\ee
in agreement with \eqref{eq:Abelian}.

To see how the wrapped D2-brane realizes one of the screening relations \eqref{eq:KPresentation}, we compute its electric charge. As $\widetilde X_4$ retracts onto $D$, we have
\be
K^0(\widetilde X_4)\cong K^0(\P^3)
\cong\Z[v]/(v^4)\,,
\qquad
v=t-1\,,\quad t=[\mc O_D(-1)]\,.
\ee
Upon restriction to infinity the filtration classes $v,v^2,v^3$ have additive orders $16,8,4$, respectively, as derived in appendix~\ref{app:Kth}.

The wrapped D2-brane is described by the sheaf $\mc F=\iota_*\mc O_L(-1)$, where $\iota:L\hookrightarrow\widetilde X_4$, with vanishing D0-charge since $\chi(\mc O_L(-1))=0$. As $L$ is cut out by two linear equations in $D$, its structure sheaf has class $(1-t)^2$. Pushing forward from $D$ to $\widetilde X_4$ we obtain
\be\label{eq:lineP3RRcharge}
[\mc F]=(1-t^{-4})t(1-t)^2=4v^3\,.
\ee
Comparing with \eqref{eq:v_Z16}, we see that four D2-brane line defects of charge $v^3$ can terminate on a single wrapped D2-brane.\medskip

\noindent {\bf Moduli Space and Fermi Bundle:}
Having identified the charge of the screening particle, we next determine its multiplicity. By \eqref{eq:H0intGeneral} this needs the moduli space $\mc M$ of the wrapped D2-brane and the bundle $\mc E$ of additional fermionic zero modes over $\mc M$.

Both are readily determined from the geometry of $\widetilde X_4$. Indeed, the normal bundle of the line $L$ receives two contributions from its embedding in $D$ and one from the canonical fiber,
\be\label{eq:lineP3normal}
N_{L/\widetilde X_4}
=\mc O_L(1)^{\oplus2}\oplus\mc O_L(-4)\,,
\qquad
h^0(L,N_{L/\widetilde X_4})=4\,,
\qquad
h^1(L,N_{L/\widetilde X_4})=3\,.
\ee
All 4 infinitesimal deformations integrate to motions of the line inside $\P^3$. Further, there are no Wilson-line moduli since $H^1(L,\mc O_L)=0$. Thus, the moduli space is the Grassmannian of lines in $\P^3$,
\be
\mc M=G=\operatorname{Gr}(2,4)\,.
\ee

The three additional fermionic zero modes originate entirely from the canonical fiber. As the line varies over $G$, the obstruction spaces $H^1(L,\mc O_L(-4))$ assemble into a rank-three bundle. Denoting the tautological rank-two subbundle on $G$ by $S$, the universal family of lines is $\pi:\P(S)\rightarrow G$. Relative Serre duality then gives\footnote{ The relative canonical bundle is $K_\pi=\mc O_\pi(-2)\otimes\pi^*\det S^\vee$. Consequently, $(R^1\pi_*\mc O_\pi(-4))^\vee \simeq\pi_*(\mc O_\pi(4)\otimes K_\pi) \simeq\operatorname{Sym}^2S^\vee\otimes\det S^\vee$.}
\be\label{eq:lineP3Fermibundle}
\mc E=R^1\pi_*\mc O_\pi(-4)
\simeq\operatorname{Sym}^2S\otimes\mc O_G(-1)\,,
\qquad
\det\mc E=\mc O_G(-6)\,,
\ee
where $\mc O_G(1)=\det S^\vee$ denotes the Pl\"ucker line bundle.

\medskip
\noindent {\bf Worldline Quiver:}
Let us recover the above from the microscopic worldline SQM of section~\ref{sec:DbranesIIA}. In particular, we would like to understand how the obstruction bundle \eqref{eq:lineP3Fermibundle} arises from the open strings stretching between fractional branes.

Consider the McKay quiver of $\C^4/\Z_4$ \cite{Franco:2015tna,Closset:2017bse}. Denote by $\rho_k$ the one-dimensional representation in which the generator of $\Z_4$ acts by $e^{2\pi i k/4}$. The defining representation $Q=\C^4$ and its exterior powers decompose as
\be
Q=\rho_1^{\oplus4}\,,\qquad
\Lambda^2 Q=\rho_2^{\oplus6}\,,\qquad
\Lambda^3 Q=\rho_3^{\oplus4}\,.
\ee
We label the fractional branes $\mc B_i$ by $\rho_i^\vee$, and then find
\be\ba
\dim\operatorname{Ext}^1_{\widetilde X_4}
(\mc B_i,\mc B_j)&=4\delta_{j,i+1}\,,\\
\dim\operatorname{Ext}^2_{\widetilde X_4}
(\mc B_i,\mc B_j)&=6\delta_{j,i+2}\,,
\ea\ee
with indices understood modulo four. Hence there are four chiral arrows from each vertex to the next and, after Serre duality, six independent Fermi arrows per pair of opposite vertices.

To determine the ranks of the gauge groups, let $\pi_D:\widetilde X_4\rightarrow D$ denote the bundle projection. In the quiver description associated with the line bundles $\pi_D^*\mc O_D(-i)$, the vertex spaces are
\be
V_i=\operatorname{Hom}_{\widetilde X_4}
(\pi_D^*\mc O_D(-i),\mc F)
\cong H^0(L,\mc O_L(i-1))\,.
\ee
Since the higher cohomology vanishes for $i=0,\ldots,3$, we obtain the dimension vector
\be
(\dim V_0,\dim V_1,\dim V_2,\dim V_3)
=(0,1,2,3)\,.
\ee
Thus the three non-empty vertices correspond to constant, linear and quadratic polynomials on $L$, respectively. As a cross-check, applying the Euler pairing \eqref{Z4-chi} to this dimension vector gives
\be
E_{\Z_4}
\begin{pmatrix}0\\1\\2\\3\end{pmatrix}
=\begin{pmatrix}-4\\12\\-12\\4\end{pmatrix}\,,
\ee
precisely the coefficients of $4(t-1)^3$ in \eqref{eq:lineP3RRcharge}.

\begin{figure}[t]
\centering
\begin{tikzpicture}[
  gauge node/.style={draw,circle,minimum size=10mm,inner sep=1pt,line width=.55pt},
  chiral arrow/.style={-{Stealth[length=2.6mm,width=1.8mm]},line width=.7pt},
  fermi arrow/.style={chiral arrow,dashed},
  field label/.style={font=\small,inner sep=2pt}
]
  \node[gauge node] (one)   at (0,0)   {$U(1)$};
  \node[gauge node] (two)   at (4.1,0) {$U(2)$};
  \node[gauge node] (three) at (8.2,0) {$U(3)$};

  \node[field label,below=2pt] at (one.south)   {$V_1=\C$};
  \node[field label,below=2pt] at (two.south)   {$V_2=\C^2$};
  \node[field label,below=2pt] at (three.south) {$V_3=\C^3$};

  \draw[chiral arrow] (one.east) -- node[field label,above=2pt] {$4$ chiral $A_a$} (two.west);
  \draw[chiral arrow] (two.east) -- node[field label,above=2pt] {$4$ chiral $B_a$} (three.west);
  \draw[fermi arrow] (three.north west)
    .. controls (6.4,2.05) and (1.8,2.05) ..
    node[field label,above=3pt] {$6$ Fermi $\Lambda_{ab}$} (one.north east);
\end{tikzpicture}
\caption{Worldline quiver of a D2-brane wrapping
a line in $\widetilde X_4$ with vanishing D0-charge.
Solid and dashed arrows denote chiral and Fermi
multiplets, respectively. The empty vertex $V_0$
is omitted.}
\label{fig:lineP3quiver}
\end{figure}
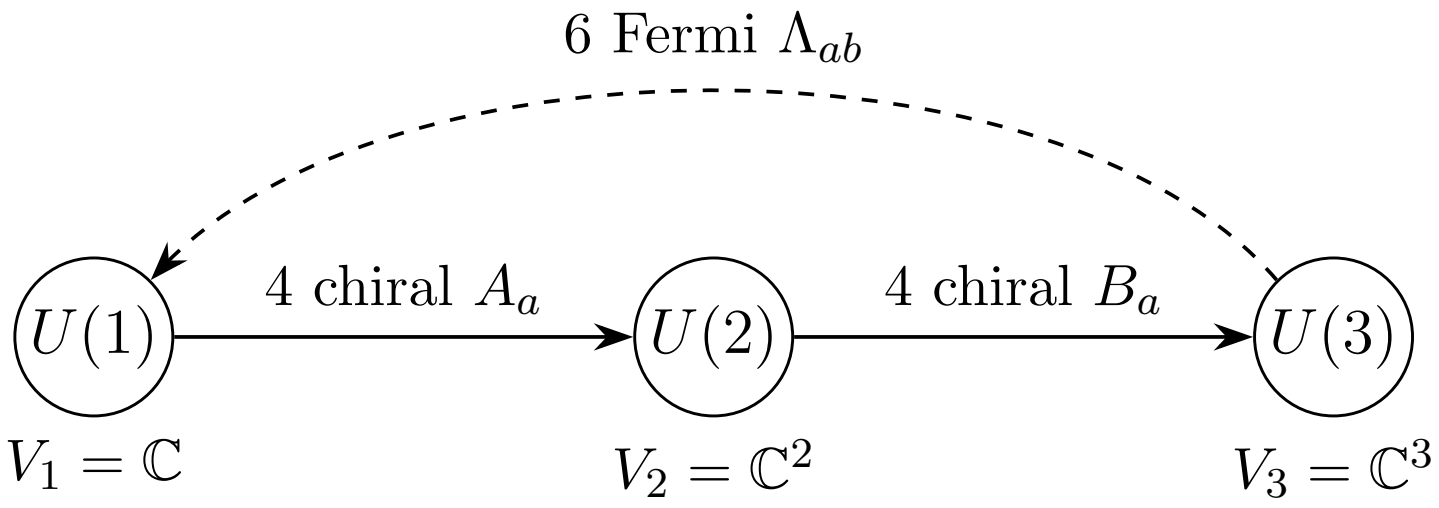

The chiral arrows act by multiplication with the four homogeneous coordinates $x_a$ of $\P^3$. The six Fermi multiplets impose commutativity of these multiplications,
\be\label{eq:lineP3J}
\ba
&A_a:V_1\rightarrow V_2\,,
\qquad B_a:V_2\rightarrow V_3\,,
\qquad \Lambda_{ab}:V_3\rightarrow V_1\,,\\
&J_{ab}=B_aA_b-B_bA_a\,,
\qquad E_{ab}=0\,,
\qquad 1\leq a<b\leq4\,.
\ea
\ee
The $E$-potentials vanish since the corresponding paths pass through the empty vertex $V_0$. The resulting quiver is shown in figure~\ref{fig:lineP3quiver}.

Removing the overall diagonal $U(1)$ and counting each multiplet with its gauge multiplicity gives
\be\ba
n_V&=1^2+2^2+3^2-1=13\,,\\
n_C&=4(1\cdot2+2\cdot3)=32\,,\\
n_F&=6(1\cdot3)=18\,.
\ea\ee
The virtual dimension $n_C-n_V-n_F=1$ agrees with Riemann-Roch for the normal bundle \eqref{eq:lineP3normal}.

To determine the Higgs branch we work in the stability chamber in which $V_1$ generates the representation.\footnote{ For instance, take the stability weight $\theta=(-5,1,1)$ and require every non-zero proper subrepresentation to have positive weight. Precisely those proper subrepresentations containing $V_1$ have negative weight.} Identifying $V_1=\C$ and denoting the space of linear forms by $W=H^0(\P^3,\mc O(1))$, the chiral arrows define maps
\be
A:W\rightarrow V_2\,,
\qquad
B:W\rightarrow\operatorname{Hom}(V_2,V_3)\,.
\ee
Stability requires $A$ to be surjective, while the $J$-potentials impose
\be
B(u)A(u')=B(u')A(u)\,,
\qquad u,u'\in W\,.
\ee
Taking $u\in\ker A$ we immediately obtain $B(u)=0$. Thus multiplication descends to a map $\operatorname{Sym}^2V_2\rightarrow V_3$, which is an isomorphism. 

Up to gauge transformations the representation is therefore determined by the two linear forms spanning $\ker A$. These cut out a line in $\P^3$, recovering the Grassmannian $G$.

As the line varies over $G$, the vertex spaces $V_i$ assemble into vector bundles, which we denote by $\mc V_i$. Restricting constant, linear and quadratic polynomials to the line gives
\be
\mc V_1\simeq\mc O_G\,,
\qquad
\mc V_2\simeq S^\vee\,,
\qquad
\mc V_3\simeq\operatorname{Sym}^2S^\vee\,,
\ee
where the restriction of linear forms fits into the exact sequence
\be
0\longrightarrow\ker A\longrightarrow
W\otimes\mc O_G\overset{A}{\longrightarrow}
S^\vee\longrightarrow0\,.
\ee

It remains to identify the massless Fermi modes. Regard the $J$-potentials as a map from $\Lambda^2 W$ to $V_3$ and choose a complement $U$ to $\ker A$ in $W$. Then
\be
\Lambda^2 W=\Lambda^2 U\oplus(U\otimes\ker A)
\oplus\Lambda^2\ker A\,.
\ee
Since $A$ and $B$ both vanish on $\ker A$, the linearization $d\mathbf J$ vanishes on the last summand. On the first two summands varying $B$ alone gives arbitrary variations, since $A|_U:U\rightarrow V_2$ is an isomorphism. Thus $d\mathbf J$ has rank $(1+4)\cdot3=15$. The numbers of massless chiral and Fermi multiplets are therefore
\be
n_C-n_V-15=32-13-15=4\,,
\qquad
n_F-15=18-15=3\,,
\ee
respectively, in agreement with \eqref{eq:lineP3normal}. By \eqref{eq:FermiBundleSequence} the unpaired Fermi modes form the bundle
\be
\Lambda^2\ker A\otimes\mc V_3^\vee
\simeq\det S\otimes\operatorname{Sym}^2S
\simeq\mc E\,,
\ee
in agreement with the geometric obstruction bundle \eqref{eq:lineP3Fermibundle}.\medskip

\noindent {\bf Quantization and BPS Spectrum:}
Following \cite{Huang:2026mwe}, we now quantize the worldline zero modes via \eqref{eq:H0intGeneral}. As $G$ is a quadric hypersurface in $\P^5$ for the Pl\"ucker embedding, adjunction gives $K_G=\mc O_G(-4)$. Together with \eqref{eq:lineP3Fermibundle} this determines the fermion vacuum bundle,
\be
(K_G\otimes\det\mc E)^{1/2}=\mc O_G(-5)\,.
\ee
The internal supersymmetric ground states are therefore obtained from
\be\label{eq:lineP3sqm}
\mc H_{\mathrm{int}}^{p,s}
=H^p(G,\mc W_s)\,,
\qquad
\mc W_s=\mc O_G(-5)\otimes\Lambda^s\mc E^\vee\,.
\ee
Using Serre duality it suffices to determine the cohomology of
\be
\mc W_3=\mc O_G(1)\,,
\qquad
\mc W_2\simeq\operatorname{Sym}^2S\,,
\qquad
\mc W_{3-s}\simeq K_G\otimes\mc W_s^\vee\,.
\ee
The first bundle has six independent sections, given by the Pl\"ucker coordinates, and no higher cohomology. The second has vanishing cohomology in all degrees.\footnote{ By Borel-Weil-Bott, the weight of $\operatorname{Sym}^2S$ shifted by the Weyl vector $(4,3,2,1)$ is $(4,1,2,1)$. The repeated entries imply vanishing cohomology.} Thus the only non-trivial internal ground-state spaces in the sigma model are
\be\ba
\mc H_{\mathrm{int}}^{4,0}
&\cong H^4(G,\mc O_G(-5))
\cong\Lambda^2\C^4\,,\\
\mc H_{\mathrm{int}}^{0,3}
&\cong H^0(G,\mc O_G(1))
\cong\Lambda^2(\C^4)^\vee\,.
\ea\ee
Both transform in the $\mathbf 6$ of $SU(4)$. Their fermion parities are opposite and hence the internal Witten index vanishes, despite the presence of 12 supersymmetric ground states.

To distinguish these states, let us finally determine their vector R-charges. The resolution $\widetilde X_4$ has the special feature of being the total space of a canonical bundle. Rotation of the canonical fiber leaves the exceptional divisor fixed and gives the holomorphic volume form unit charge. Consequently, in the normalization of section~\ref{sec:DbranesIIA},
\be
F_V=2J_{\mathrm{fib}}\,,
\ee
where $J_{\mathrm{fib}}$ generates rotations of the canonical fiber.

The bosonic moduli are neutral under this rotation. Their chiral fermions have vector R-charge $-1$, so the conjugate operators creating tangent excitations have charge $+1$. The $J$-potentials in \eqref{eq:lineP3J} are also neutral. Invariance of the Yukawa coupling $\Lambda\,\partial J\,\psi$, with $\psi$ a chiral fermion, thus assigns charge $+1$ to $\Lambda$. In our polarization these Fermi fields act as creation operators. The goldstino creation operator also carries charge $+1$ by section~\ref{sec:DbranesIIA}. With symmetric ordering the eight complex fermionic oscillators therefore give
\be
F_V=F_V^{\mathrm{int}}+F_V^{\mathrm{com}}\,,
\qquad
F_V^{\mathrm{int}}=p+s-\frac72\,,
\qquad
F_V^{\mathrm{com}}=n-\frac12\,,
\ee
where $n=0,1$ denotes the goldstino occupation number. The internal ground states with $(p,s)=(4,0)$ and $(0,3)$ thus carry vector R-charges $+\tfrac12$ and $-\tfrac12$, respectively.

In summary, a single D2-brane wrapping the line class of $\widetilde X_4$ with vanishing D0-charge gives 12 short multiplets of electric charge $4v^3$. Their vector R-charge character follows from \eqref{eq:BPScharacter},
\be\label{eq:lineP3Rcharacter}
\Tr_{\mc H_{\mathrm{BPS}}}y^{F_V}
=6\lb y^{-1/2}+y^{1/2}\rb^2
=6\lb y^{-1}+2+y\rb\,.
\ee
The 12 bosonic states are thus neutral under $U(1)_V$, while the 12 fermionic states carry charges $\pm1$ with equal multiplicities.

\section{IIB on \texorpdfstring{$\mathbb{R}^{1,1}\times \mathbb{C}^4/\Gamma$}{R(1,1) x C4/Gamma}}
\label{sec:IIB}

We now turn to IIB string theory on $\mathbb R^{1,1}\times\C^4/\Gamma$, focusing on isolated terminal singularities. Compared to previous discussions, qualitative new structures will primarily derive from the self-duality of the RR 5-form field strength. For example, the K-theoretic sector of the 3D symmetry theory takes the form of an abelian Chern-Simons theory, while the perturbative degrees of freedom localized at the singularity are chiral bosons \cite{Sen:1996na}.

To demonstrate this, we first construct the symmetry theories, including the quadratic refinement of the K-theoretic linking pairing and the gravitational contribution. We study the localized 2D systems, in particular, we relate the integral lattice governing the winding sectors of the chiral bosons to the level matrix of the Chern-Simons theory. This motivates a description of the localized RR sector in terms of a lattice vertex operator algebra and an identification of its vertex operators with D-brane configurations.

Throughout we restrict to the RR sector and defects constructed from D-branes. An $SL(2,\Z)$-covariant completion of our K-theoretic analysis is beyond the scope of this work.

\subsection{Symmetry Theories: CS Couplings and Quadratic Refinement}
\label{sec:SymTFTIIB}

We now construct the 3D symmetry theory from the asymptotic boundary $\partial X=S^7/\Gamma$ of the isolated singularity $X=\C^4/\Gamma$. Our starting point is the eleven-dimensional Chern-Simons description of the quantum RR theory \cite{Belov:2006xj}, reviewed in section~\ref{sec:SymTFTnKtheory}.

For this, recall that the IIB RR gauge field $\breve C\in\breve K^{-1}(M)$ is described by the boundary theory of an eleven-dimensional gauge field $\breve A\in\breve K^0(Y)$ with Chern-Simons action \eqref{eq:KtheoryCS}, which reproduce for convenience of the reader here:
\be
\exp\lb 2\pi i S_{\mathrm{CS}}[\breve A]\rb
=\exp\lb i\pi\int_Y^{\breve{K}{O}}
u\,\breve A\cdot\phi_0(\breve A)\rb\,.
\ee
Here $\phi_0$ implements K-theoretic dualization, $u$ is the inverse Bott element and integration is performed in differential $KO$-theory. In particular, the latter defines a quadratic refinement of the differential K-theory pairing \eqref{eq:KtheoryCSpairing}. We now discuss how this quadratic refinement descends to the symmetry theory.

The sectors of interest are associated with the point defect group $\mathbb D^{(0)}$. Let $\tau_a$ generate this group and denote their flat differential K-theory refinements by $\breve\tau_a$. We expand  $\breve A_{\mathrm{tor}} =\sum_a\breve a_a\boxtimes\breve\tau_a$ as in \eqref{eq:KtheoryExpansion}. The external gauge fields $\breve a_a$ have even-degree curvatures. We focus on their degree-two components, associated with $U(1)$ 1-form gauge fields. Schematically, these collect the periods of $C_2,C_4,C_6$ over torsional $1$-,$ 3$-, and $ 5$-cycles of $\partial X$, respectively. Their 3D Wilson lines are constructed from D1-, D3-, D5-branes wrapping these cycles respectively.

To evaluate the Chern-Simons functional we first take the auxiliary spacetime $W_4$ to be closed. For rank-zero external K-theory classes $x,x'\in K^0(W_4)$ with normalized degree-two field strengths $f_2,f'_2$, the external index pairing \eqref{eq:ExternalIndexpairing} evaluates to
\be
\mathcal I_{-1}(x,x')
=\int_{W_4}\widehat A(TW_4)\,
\mathrm{ch}(x)\,\mathrm{ch}(x'^\vee)
=-\int_{W_4}f_2\wedge f'_2\,.
\ee
The sign follows from K-theoretic dualization. Since the degree-two sector pairs with itself, its contribution to the Chern-Simons functional involves half of the self-pairing.

To make this precise, recall that integration of flat differential K-theory classes over $\partial X$ is computed by Dirac $\eta$\:\!-invariants \eqref{eq:linkingpairing}. For rank-zero virtual flat bundles $\bar V,\bar W$ on $\partial X$, introduce the rational pairing
\be\label{eq:etaLift}
b(\bar V,\bar W)
=\frac12\eta_{\;\!\bar V^\vee\otimes\bar W}
(\partial X)\,.
\ee
Its reduction modulo one gives the torsion linking pairing $\ell$ of \eqref{eq:linkingpairing}. Here we retain the integral part of the $\eta$\:\!-invariant, which will be important for the quadratic refinement.

Consider first a single summand $\breve A=\breve a\boxtimes\breve\tau$, with $\breve\tau$ represented by the virtual flat bundle $\bar V$. The eleven-dimensional quadratic refinement admits an $\eta$\:\!-invariant description \cite{Belov:2006xj,Hsieh:2020jpj}. On the product geometry $W_4\times\partial X$ the relevant $\eta$\:\!-invariant factorizes as
\be
\eta_{\;\!(x^\vee\otimes x)\boxtimes
(\bar V^\vee\otimes\bar V)}(W_4\times\partial X)
=\mathcal I_{-1}(x,x)\,
\eta_{\;\!\bar V^\vee\otimes\bar V}(\partial X)\,.
\ee
Indeed, the non-zero modes of the external Dirac operator give rise to pairs of opposite eigenvalues of the eleven-dimensional Dirac operator and hence cancel in the $\eta$-invariant. On the external zero modes the latter reduces to the internal Dirac operator with a sign determined by their chirality. Their net contribution is thus weighted by the external Dirac index $\mc I_{-1}(x,x)$. We therefore obtain
\be
S_{\mathrm{CS}}[\breve A]
=-\frac12 b(\bar V,\bar V)
\int_{W_4}f_2\wedge f_2
\quad\mathrm{mod}\,1\,.
\ee
For several summands the mixed terms are fixed by the bilinear pairing \eqref{eq:ReducedKtheoryPairing}, giving
\be\label{eq:IIBquadraticreduction}
S_{\mathrm{CS}}[\breve A_{\mathrm{tor}}]
=-\frac12\sum_{a,b}b(\bar V_a,\bar V_b)
\int_{W_4}f_{2,a}\wedge f_{2,b}
\quad\mathrm{mod}\,1\,.
\ee

We next determine the quadratic refinement of the linking pairing $\ell$ on $\mathbb D^{(0)}$. For this, we need to understand how the self-pairing $b(\bar V,\bar V)$ changes under a change of flat-bundle representative. While integral shifts drop out of \eqref{eq:IIBquadraticreduction} by evenness of the intersection pairing on closed spin four-manifolds, odd integral shifts obstruct the assignment $[\bar V]\mapsto b(\bar V,\bar V)/2$ modulo one.

For this, let $\mathcal Q=S^7\times_\Gamma Q$ denote the rank-four flat bundle associated with the defining representation $Q=\C^4$. Further, for each irreducible representation $\rho$ of $\Gamma$ introduce the flat bundle and its rank-zero counterpart
\be
V_\rho=S^7\times_\Gamma\rho\,,
\qquad
\bar V_\rho=V_\rho-\dim(\rho)\mathbf1\,.
\ee
The $\bar V_\rho$ with $\rho\neq\mathbf1$ generate the torsion K-theory group of $\partial X$. By the equivariant Euler sequence \eqref{math:euler-sequence}, their relations are generated by the virtual flat bundles
\be
U_\rho=V_\rho\otimes\lambda_{-1}(\mathcal Q^\vee)\,,
\qquad
\lambda_{-1}(\mathcal Q^\vee)
=\sum_{k=0}^4(-1)^k\Lambda^k\mathcal Q^\vee\,.
\ee
Geometrically, the tautological section of $\mathcal Q$ is nowhere vanishing, so its K-theoretic Euler class vanishes and the $U_\rho$ are trivial in $K^0(\partial X)$.

The $\eta$\:\!-invariants of these bundles retain the integral data of the relations. Indeed, the character formula for spherical space forms \cite{Gilkey1984,Degeratu:2008} gives
\be\label{eq:CSKmatrix}
\ba
b(U_\rho,U_\sigma)
&=\frac1{|\Gamma|}\sum_{g\neq1}
\overline{\chi_\rho(g)}\chi_\sigma(g)
\det_Q(1-g^{-1})
=K_{\rho\sigma}\,,\\
b(U_\rho,\bar V_\sigma)
&=\frac1{|\Gamma|}\sum_{g\neq1}
\overline{\chi_\rho(g)}
\lb\chi_\sigma(g)-\dim(\sigma)\rb
=\delta_{\rho\sigma}\,,
\ea
\ee
with $\rho,\sigma\neq\mathbf1$. In the first line we recognize the reduced McKay Euler pairing of \eqref{eq:KPresentation}. In the second line the Euler class cancels the denominator in the character formula and we have used character orthogonality.

We have thus recovered two integral lattices from the asymptotic boundary. The $U_\rho$ generate the lattice of relations $\Lambda_\Gamma$ and the $\bar V_\rho$ generate its dual $\Lambda_\Gamma^*$. Their respective pairings, prior to imposing the relations, are
\be
b(U_\rho,U_\sigma)=K_{\rho\sigma}\,,
\qquad
b(\bar V_\rho,\bar V_\sigma)
=(K^{-1})^{\rho\sigma}\,.
\ee
In particular, imposing the relations amounts to taking the quotient $\mathbb D^{(0)}\cong\Lambda_\Gamma^*/K\Lambda_\Gamma$.

Consider now the assignment $\bar V\mapsto b(\bar V,\bar V)/2$ suggested by the reduction \eqref{eq:IIBquadraticreduction}. Changing representatives by $\bar V\mapsto\bar V+U_\rho$ shifts this expression by $ b(\bar V,U_\rho)+\frac12 K_{\rho\rho}$. The first term is integral, while the second can be half-integral. To compensate for this shift we introduce a characteristic covector $c\in\Lambda_\Gamma^*$ and its associated virtual flat bundle
\be\label{eq:CharKTH}
c_\rho=K_{\rho\rho}\quad\mathrm{mod}\,2\,,
\qquad
\bar V_c=\sum_{\rho\neq\mathbf1}
c_\rho\bar V_\rho\,,
\ee
where we choose an integral lift $c=Kw$ with $w\in\Lambda_\Gamma$.
Such a lift always exists since, modulo two, $\diag(K)$ is
orthogonal to the kernel of $K$. This choice ensures that the
resulting quadratic refinement is homogeneous and thus admits
an interpretation in terms of topological line spins. Since $b(U_\rho,\bar V_c)=c_\rho$, the assignment
\be\label{eq:quadratic-eta}
\ba
q_c([\bar V])
&=\frac12 b(\bar V,\bar V-\bar V_c)\\
&=\frac14\eta_{\;\!\bar V^\vee\otimes\bar V}
(\partial X)
-\frac14\eta_{\;\!\bar V^\vee\otimes\bar V_c}
(\partial X)
\quad\mathrm{mod}\,1
\ea
\ee
is independent of the representative and satisfies
\be
q_c(x+y)-q_c(x)-q_c(y)
=\ell(x,y)\quad\mathrm{mod}\,1\,.
\ee
We have thus constructed a quadratic refinement of the torsion linking pairing entirely from boundary $\eta$\:\!-invariants.\footnote{ For abelian $\Gamma$ the diagonal entries of $K$ are even. Indeed, since $\det Q=\mathbf1$, the six characters of $\Lambda^2 Q$ organize into three complementary pairs of mutually inverse characters. The trivial character therefore occurs with even multiplicity. In this case $\bar V_c=0$.}

Different choices of characteristic vector $w$ shift $q_c$ by
a character of $\mathbb D^{(0)}$ valued in
$\frac12\Z/\Z$, corresponding to attaching a local fermion
to a subset of Wilson lines. The eleven-dimensional
reduction on closed spin four-manifolds is insensitive to this
choice. Here we normalize $q_c(0)=0$.

Collecting the above results, the point defect group, its Dirac pairing (geometrically the linking pairing) and quadratic refinement are given by
\be\label{eq:CSquadratic}
\ba
\mathbb D^{(0)}
&\cong\Lambda_\Gamma^*/K\Lambda_\Gamma\,,\\
\ell([q],[q'])
&=q^TK^{-1}q'\quad\mathrm{mod}\,1\,,\\
q_c([q])
&=\frac12q^TK^{-1}(q-c)\quad\mathrm{mod}\,1\,,
\ea
\ee
where $q,q'\in\Lambda_\Gamma^*$ are expressed in the basis of rank-zero virtual representations $\bar V_\rho$. 

We next construct the 3D Chern-Simons theory realizing these data. For this, we write
\be
\mathbb D^{(0)}
\cong\frac{K^{-1}\Lambda_\Gamma^*}{\Lambda_\Gamma}
\subset\frac{\Lambda_\Gamma\otimes\R}
{\Lambda_\Gamma}\,,
\ee
realizing the defect group as a finite subgroup of a torus. We introduce $r-1$ abelian 1-form gauge fields $A_1^\mu$ with period lattice $2\pi\Lambda_\Gamma$, where $r$ denotes the number of irreducible representations of $\Gamma$. Finite 2-form backgrounds for this subgroup are implemented through fractional shifts of the gauge field strengths. For backgrounds admitting integral lifts $f_2$ valued in $\Lambda_\Gamma^*$ these read
\be
\frac{dA_1}{2\pi}
\rightarrow
\frac{dA_1}{2\pi}-K^{-1}f_2\,.
\ee
The four-dimensional extension of a level-$K$ Chern-Simons action in the presence of these backgrounds reads
\be
\frac{S_{\mathrm{CS}}^{(4)}}{2\pi}
=\frac12\int_{W_4}
\lb\frac{dA_1}{2\pi}-K^{-1}f_2\rb^T
K\lb\frac{dA_1}{2\pi}-K^{-1}f_2\rb\,,
\ee
where wedge products are understood. On closed spin four-manifolds all terms involving $dA_1$ integrate to integers. The remaining term
\be
\frac12\int_{W_4}f_2^TK^{-1}f_2
\ee
precisely cancels the inflow from the eleven-dimensional RR theory computed in \eqref{eq:IIBquadraticreduction}. Turning off the backgrounds, we obtain locally
\be
S_{\mathrm{CS}}^{\mathrm{spin}}[A;K,\mathfrak s]
=\frac{1}{4\pi}\int_{M_3}
K_{\mu\nu}A_1^\mu\wedge dA_1^\nu\,.
\ee
The global definition requires a spin structure $\mathfrak s$ precisely when $K$ is odd \cite{Belov:2005it}.

Wilson lines of this theory carry charge labels $q\in\Lambda_\Gamma^*$ modulo screening by $K\Lambda_\Gamma$. Their braiding and quadratic refinement are given by \eqref{eq:CSquadratic}. In particular, the cyclic decomposition of the defect group generally does not give a decomposition into independent Chern-Simons theories. A change of basis of the gauge fields acts on the level matrix by integral congruence $K\mapsto P^TKP$, which need not bring $K$ to Smith normal form.

The quantum Chern-Simons theory further has a framing anomaly with chiral central charge $c_{\mathrm{RR}}=\operatorname{sign}(K)$ \cite{Witten:1988hf,Belov:2005it}. For terminal singularities the determinant $\det_Q(1-g^{-1})$ is positive for all $g\neq1$. By the character formula \eqref{eq:CSKmatrix} the reduced Euler pairing is therefore positive definite and we obtain
\be
c_{\mathrm{RR}}=r-1\,.
\ee
We account for this framing anomaly by the gravitational Chern-Simons term, locally 
\be\label{eq:3DgravCS}
S_{\mathrm{CS}}^{\mathrm{grav}}[\omega;\mathfrak f]
=-\frac{\operatorname{sign}(K)}{96\pi}
\int_{M_3}\mathrm{tr}\left(
\omega\wedge d\omega
+\frac23\omega\wedge\omega\wedge\omega
\right)\,,
\ee
where $\omega$ denotes the spin connection and $\mathfrak f$ a choice of 2-framing. The sign is chosen for anomaly inflow into the chiral RR sector discussed below.

Finally, supplementing the above with the standard BF description of continuous R-symmetries \cite{Brennan:2024fgj,Antinucci:2024zjp, Bonetti:2024cjk,Apruzzi:2024htg}, we arrive at the 3D symmetry theory
\be\label{eq:3DCS}
S_{\mathrm{SymTFT}}^{(\mathrm{IIB})}
=\frac1{2\pi}\int_{M_3}
\mathrm{Tr}(H_1\wedge F_2)
+S_{\mathrm{CS}}^{\mathrm{spin}}[A;K,\mathfrak s]
+S_{\mathrm{CS}}^{\mathrm{grav}}[\omega;\mathfrak f]\,.
\ee
Here $F_2$ is the field strength associated with the R-symmetry automorphism algebra $\mathfrak{so}(2p)$ of the 2D $\mathcal N=(0,2p)$ supersymmetry algebra and $H_1$ a Lie-algebra-valued 1-form Lagrange multiplier.

\subsection{Topological Boundary Conditions: Classifying Polarizations}
\label{sec:TopologicalBCsIIB}

We next discuss the topological boundary conditions of the symmetry theory \eqref{eq:3DCS}. Throughout we impose Dirichlet boundary conditions on the R-symmetry connections and retain the invertible gravitational anomaly theory. For the abelian Chern-Simons sector we ask which and how many subsets of the D-brane constructed point defects can simultaneously be made genuine and how to interpret the polarizations geometrically. 

To frame the discussion to follow, recall that a point defect of charge $x\in\mathbb D^{(0)}$ attaches to a Wilson line of the 3D Chern-Simons theory. The defect becomes genuine upon allowing this line to terminate on the topological boundary. The charges of such lines form a Lagrangian subgroup $L=L^\perp\subseteq\mathbb D^{(0)}$ with  $ L^\perp=\left\{ x\in\mathbb D^{(0)}\,\big|\, \ell(x,y)=0\ \ \forall\,y\in L \right\}$ \cite{Kapustin:2010hk,Levin:2013gaa}. The remaining Wilson lines, modulo those which can terminate, generate a 0-form symmetry with symmetry group $\mathbb D^{(0)}/L\cong\widehat L$ where the isomorphism follows from the linking pairing.

For even $K$, the quadratic refinement $q_0$ of \eqref{eq:CSquadratic} further determines the statistics of the lines terminating on the boundary. A bosonic polarization requires $q_0|_L=0$. Allowing spin boundary conditions, the restriction
\be
q_0|_L:L\rightarrow\tfrac12\Z/\Z\,,
\ee
determines the fermion parity of the corresponding genuine point defects \cite{Kawabata:2025fermionic}.

To relate polarizations to the charge lattice of the chiral bosons discussed below, recall that isotropic subgroups $L\subseteq\mathbb D^{(0)}$ are in one-to-one correspondence with integral lattice extensions \cite{Kawabata:2025fermionic}
\be
\Lambda_\Gamma\subseteq\Lambda_L
\subseteq K^{-1}\Lambda_\Gamma^*\,,
\qquad
\Lambda_L/\Lambda_\Gamma\cong L\,.
\ee
Lagrangian subgroups correspond to unimodular extensions, with even extensions giving bosonic polarizations and odd extensions requiring a spin structure.

Two immediate obstructions to the existence of polarizations follow. First,
\be
|L|^2=|\mathbb D^{(0)}|=|\det K|\,,
\ee
so the order of the defect group must be a perfect square. Second, for even $K$, the Gauss-Milgram relation \cite{Belov:2005it} reads
\be\label{eq:GaussMilgram}
\frac1{\sqrt{|\mathbb D^{(0)}|}}
\sum_{x\in\mathbb D^{(0)}}\exp(2\pi i q_0(x))
=\exp\left(\frac{2\pi i}{8}
\operatorname{sign}(K)\right)\,.
\ee
For a bosonic polarization, summing over cosets of $L$ reduces the left-hand side to one. Consequently, for terminal singularities a necessary condition for a bosonic polarization is
\be
r-1=0~(\text{mod}\,8)\,.
\ee

For concreteness, let us now determine when these conditions are sufficient for isolated terminal cyclic quotients $\C^4/\Z_N$. By \eqref{eq:Abelian} the defect group has order $N^3$, requiring $N$ to be a perfect square. The obstruction for $N=2$ was previously discussed in \cite{Zhang:2024Ktheory}. More generally, recall that the weights of the $\Z_N$ action are $(a,-a,b,-b)$, with $a,b$ coprime to $N$, see section \ref{sec:2}. The K-theoretic Euler class therefore factorizes as
\be
e_{\Z_N}=P^\vee P\,,
\qquad P=(1-t^a)(1-t^b)\,,
\ee
where $t$ generates the character group of $\Z_N$. Consequently, the McKay Euler pairing takes the form
\be
K(x,y)=\langle Px,Py\rangle_{\Z_N}\,,
\ee
with $\langle\cdot,\cdot\rangle_{\Z_N}$ the ordinary representation ring pairing.

Denoting the augmentation ideal of $R(\Z_N)$ by $I=(t-1)$, multiplication by $P$ has image $I^2$ and kernel $\Z[\mathrm{Reg}]$. We thus obtain an isometry of integral lattices
\be\label{eq:BarnesLattice}
(\Lambda_{\Z_N},K)
\cong\lb I^2,\langle\cdot,\cdot\rangle_{\Z_N}\rb\,.
\ee
In particular, the entire charge lattice is independent of the weights of the action. The lattice on the right is known as the Barnes lattice \cite{Bottcher:2014lattices}. More explicitly, in the orthonormal basis $1,t,\dots,t^{N-1}$ of the representation ring,
\be
I^2=\left\{
(x_0,\dots,x_{N-1})\in\Z^N\,\bigg|\,
\sum_{j=0}^{N-1}x_j=0\,,\quad
\sum_{j=0}^{N-1}jx_j=0\ \ \mathrm{mod}\,N
\right\}\,.
\ee
We immediately obtain an intermediate lattice extension by dropping the second condition,
\be
I^2\subset I\cong A_{N-1}\,,
\qquad I/I^2\cong\Z_N\,,
\ee
where $A_{N-1}$ denotes the root lattice of $\mathfrak{su}(N)$. Since $I$ is even, this extension corresponds to condensing an isotropic subgroup $H\cong\Z_N$ of bosonic Wilson lines.

To identify these lines in terms of the filtration of appendix~\ref{app:Kth}, recall that $\mathbb D^{(0)}\cong I/I^4$. Under the isometry \eqref{eq:BarnesLattice}, a vector $y\in I$ defines the covector $x\mapsto\langle Px,y\rangle_{\Z_N} =\langle x,P^\vee y\rangle_{\Z_N}$. Consequently, setting $v=t-1$, we obtain
\be\label{eq:PartialCyclicPolarization}
H=\frac{P^\vee I}{I^4}
=\frac{I^3}{I^4}=\langle v^3\rangle\,,
\qquad
H^\perp=\frac{I^2}{I^4}\,.
\ee
Geometrically, this partial polarization allows the D1-branes wrapping the asymptotic torsional one-cycle to terminate on the topological boundary. The D5-branes wrapping the dual torsional five-cycle braid non-trivially with these and are confined upon condensation. The D3-branes wrapping the torsional three-cycle survive, with their charges now identified modulo induced D1-brane charges. Consequently, the remaining defect group is
\be
H^\perp/H\cong I^2/I^3
\cong H^4(S^7/\Z_N;\Z)\cong\Z_N\,.
\ee
The induced quadratic refinement is that of the $A_{N-1}$ root lattice,
\be
q_{\mathrm{res}}(j)=\frac{N-1}{2N}j^2\quad\mathrm{mod}\,1\,,
\ee
where we have chosen the generator associated with the first fundamental weight. Completing $H$ to a Lagrangian subgroup of $\mathbb D^{(0)}$ is therefore equivalent to the polarization problem for $SU(N)_1$ Chern-Simons theory.

The polarizations of this theory are well understood, see section~5.2 of \cite{Kawabata:2025fermionic}. For $N=m^2$ the unique Lagrangian subgroup of the remaining $\Z_N$ is generated by $m$. Its preimage in the original defect group gives the polarization
\be\label{eq:CyclicPolarization}
L_{\mathrm{can}}=\langle mv^2,v^3\rangle
\cong\Z_m\oplus\Z_N\,,
\ee
where we have used the relations $Nv^3=0$ and $Nv^2=-\binom{N}{2}v^3$ of appendix~\ref{app:Kth}. The generator of the remaining subgroup has quadratic refinement
\be
q_{\mathrm{res}}(m)=\frac{N-1}{2}\quad\mathrm{mod}\,1\,,
\ee
and hence gives a bosonic polarization for odd $N$. In fact, for odd $N$ every Lagrangian subgroup has odd order, so its fermion parity homomorphism is necessarily trivial. For even $N$ the Gauss-Milgram relation already excludes any bosonic polarization.

We conclude that for isolated terminal cyclic quotients the necessary conditions derived above are also sufficient,
\be\label{eq:CyclicPolarizations}
\ba
\text{A spin polarization exists}
&\quad\Longleftrightarrow\quad N=m^2\,,\\
\text{A bosonic polarization exists}
&\quad\Longleftrightarrow\quad N=m^2
\quad\text{with $m$ odd}\,.
\ea
\ee
Here the first line allows both even and odd lattice extensions.

While \eqref{eq:CyclicPolarization} is the unique polarization containing the full D1-brane subgroup $H$, there are in general additional polarizations. Denote by $\mathcal P(N)$ the number of Lagrangian subgroups of $\mathbb D^{(0)}$, without quotienting by automorphisms of the discriminant form. General prescriptions for counting bosonic topological boundary conditions of abelian Chern-Simons theories were recently developed in \cite{DymarskyShapere2026}. For the family of terminal cyclic quotients considered here, we obtain a closed expression including spin polarizations. Writing $m=\prod_p p^{e_p}$, we find
\be\label{eq:PolarizationCount}
\mathcal P(m^2)=\prod_{p|m}\mathcal P_p(e_p)\,,
\qquad
\mathcal P_p(e)=
\begin{cases}
2^{e+1}-3 & p=2\,,\\[0.3em]
3^e-1 & p=3\,,\\[0.3em]
p^e+2\frac{p^e-1}{p-1} & p\geq5\,.
\end{cases}
\ee
We derive this in appendix~\ref{app:Kth}. Interestingly, the primes 2 and 3 which govern the extension structures in \eqref{eq:Abelian} also play a distinguished role in the counting of polarizations. We list the first few examples in table~\ref{tab:CyclicPolarizations}. We discuss explicit polarizations and their implications for the chiral spectrum in section~\ref{sec:ExamplesIIB}, after identifying the physical interpretation of the above unimodular lattice extensions.

\begin{table}[t]
\centering
\renewcommand{\arraystretch}{1.35}
\begin{tabular}{c|c|c|c}
$N$ & $\mathbb D^{(0)}$ & $\mathcal P(N)$
& Polarizations\\
\hline\hline
$4$ & $\Z_2^2\oplus\Z_{16}$ & $1$ & Spin\\
$9$ & $\Z_3\oplus\Z_9\oplus\Z_{27}$ & $2$
& Bosonic\\
$16$ & $\Z_8^2\oplus\Z_{64}$ & $5$ & Spin\\
$25$ & $\Z_{25}^3$ & $7$ & Bosonic\\
$36$ & $\Z_6\oplus\Z_{18}\oplus\Z_{432}$ & $2$
& Spin\\
$49$ & $\Z_{49}^3$ & $9$ & Bosonic\\
$64$ & $\Z_{32}^2\oplus\Z_{256}$ & $13$ & Spin\\
$81$ & $\Z_{27}\oplus\Z_{81}\oplus\Z_{243}$ & $8$
& Bosonic\\
$100$ & $\Z_{50}^2\oplus\Z_{400}$ & $7$ & Spin\\
$121$ & $\Z_{121}^3$ & $13$ & Bosonic
\end{tabular}
\caption{Point defect groups and polarization
counts for isolated terminal cyclic quotients
$\C^4/\Z_N$ with $N=m^2$.
For odd $N$ all polarizations are bosonic,
while for even $N$ all require a spin structure.}
\label{tab:CyclicPolarizations}
\end{table}

\subsection{Relative Edge Systems: Chiral Bosons and Lattice VOAs}

We now turn to the physical boundary condition of the 3D symmetry theory. In the following we restrict our analysis to isolated terminal singularities $\C^4/\Gamma$. We first determine the localized closed-string spectrum and its chiral algebra, and then discuss D-brane contributions.

\subsubsection{Closed-String Sector}
\label{sec:ClosedStringsIIB}

Let us first determine the massless closed-string spectrum localized at the singularity. As in IIA, all twisted sectors involving NS excitations are massive, see section~\ref{sec:ClosedStringsIIA}. We are thus left with the twisted RR ground states.

For isolated terminal singularities each non-trivial conjugacy class of $\Gamma$ contributes a single $(2,2)$ class to the Chen-Ruan orbifold cohomology. Denoting the number of irreducible representations of $\Gamma$ by $r$, we thus have $r-1$ self-dual middle-degree modes,
\be\label{eq:self-dualbasis}
\phi_\mu^{(2,2)}
\in H^{2,2}_{\mathrm{CR}}(\C^4/\Gamma)\,,
\qquad
*_8\phi_\mu^{(2,2)}=\phi_\mu^{(2,2)}\,,
\qquad
\mu=1,\ldots,r-1\,.
\ee
We again normalize these with respect to the compactly supported K-theory generators $\beta_\mu$ of \eqref{eq:KPresentation}. Their pairing is therefore the reduced McKay Euler pairing $K_{\mu\nu}$ by \eqref{G_munu}.

Reducing the RR 4-form potential with respect to these gives $r-1$ compact scalars,
\be\label{eq:IIB-C4-reduction}
C_4^{\mathrm{RR}}
=\theta^\mu\phi_\mu^{(2,2)}+\dots\,,
\qquad
F_5^{\mathrm{RR}}
=d\theta^\mu\wedge\phi_\mu^{(2,2)}+\dots\,,
\ee
with period lattice $2\pi\Lambda_\Gamma$. By self-duality of the RR 5-form field strength, these scalars satisfy
\be\label{eq:IIB-chirality}
d\theta^\mu=*_2d\theta^\mu\,.
\ee
Consequently, the localized perturbative spectrum consists of $r-1$ left-moving chiral bosons. As all preserved supercharges are right-moving, these are supersymmetry singlets \cite{Sen:1996na,Dasgupta:1996yh,Gates:2000fj}.

The corresponding first-order action is the Floreanini-Jackiw action \cite{Floreanini:1987as,Wen1995Edge}
\be\label{eq:IIB-chiral-action}
S_{\mathrm{ch}}^{\mathrm{RR}}
=-\frac1{4\pi}\int dt\,dx\,K_{\mu\nu}
\partial_x\theta^\mu
\lb\partial_t+\partial_x\rb\theta^\nu\,.
\ee
The normalization follows from anomaly inflow from the abelian Chern-Simons theory \eqref{eq:3DCS}. The action is independent of $g_s$ and survives the geometric engineering limit.

While the local reduction determines the chiral currents, we must still determine the global structure of the chiral theory and, in particular, its spectrum of vertex operators. For this, we compactify the spatial direction on a circle $S^1_R$ of radius $R$. The winding of the chiral bosons then measures the RR 5-form flux through the spatial circle and the internal 4-cycles. Its quantization is therefore inherited from the K-theoretic quantization of the RR fields \cite{MooreWitten2000,SzaboValentino2010, FreedMooreSegal2006}. By the state-operator correspondence, the resulting winding sectors determine the vertex operators of the chiral theory.

The topological RR flux classes on a spatial slice take values in
\be
K^1_\Gamma(S^1_R\times\C^4)
\cong K^0_\Gamma(\C^4)
\cong R(\Gamma)\,.
\ee
Setting the untwisted flux to zero restricts these to the rank-zero representation lattice $\Lambda_\Gamma^*$. Recall from \eqref{eq:KPresentation} that restriction to the asymptotic boundary gives the short exact sequence
\be
0\longrightarrow\Lambda_\Gamma
\xrightarrow{\;K\;}\Lambda_\Gamma^*
\longrightarrow\mathbb D^{(0)}
\longrightarrow0\,.
\ee
Consequently, fixing an asymptotic RR flux class $a\in\mathbb D^{(0)}$ restricts the bulk fluxes to a coset $p_a+K\Lambda_\Gamma$, where $p_a$ is any representative of $a$.

To translate this into a statement about the chiral bosons, let $u$ generate $K^1(S^1_R)$, normalized such that $\mathrm{ch}(u)=dx/(2\pi R)$. A flux class $u\boxtimes p$, with $p\in\Lambda_\Gamma^*$, has localized spatial 5-form flux
\be
\left.\frac{F_5^{\mathrm{RR}}}{2\pi}
\right|_{t=\mathrm{const.}}
=\frac{dx}{2\pi R}\wedge
(K^{-1}p)^\mu\phi_\mu^{(2,2)}\,,
\ee
up to exact terms. Here $K^{-1}$ converts the integral flux coordinates to the basis of compactly supported generators. Comparing with \eqref{eq:IIB-C4-reduction}, we obtain the winding sectors
\be\label{eq:IIB-winding}
w^\mu=\frac1{2\pi}\oint_{S^1_R}d\theta^\mu\,,
\qquad
w\in K^{-1}p_a+\Lambda_\Gamma\,.
\ee
In particular, the trivial asymptotic flux sector gives ordinary integral windings. The remaining sectors have fractional windings determined by the point defect group
\be
\mathbb D^{(0)}
\cong K^{-1}\Lambda_\Gamma^*/\Lambda_\Gamma\,,
\ee
precisely its realization as a finite subgroup of the scalar torus encountered in section~\ref{sec:SymTFTIIB}.

Evaluating the Hamiltonian of \eqref{eq:IIB-chiral-action} on configurations of constant winding gives the zero-mode energies
\be\label{eq:IIB-winding-energy}
E_{\mathrm{zero}}(w)
=\frac1{2R}w^TKw
=\frac1{2R}p^TK^{-1}p\,.
\ee
These agree with the RR electric-flux energies in IIA upon T-duality along the spatial circle. Indeed, writing $R_{\mathrm{IIA}}=\ell_s^2/R$ for the dual radius, we obtain from \eqref{Q_nsf}
\be
2\pi R_{\mathrm{IIA}}\mc H_{\mathrm{flux}}(p)
=\frac1{2R}p^TK^{-1}p\,,
\ee
providing an independent check of the normalization of \eqref{eq:IIB-chiral-action}.

We can now characterize the chiral algebra of the localized RR sector. Quantizing the oscillator modes gives a rank-$(r-1)$ Heisenberg algebra generated by the currents
\be
J_\mu(z)=iK_{\mu\nu}\partial\theta^\nu(z)\,,
\qquad
J_\mu(z)J_\nu(0)\sim\frac{K_{\mu\nu}}{z^2}\,.
\ee
Denote by $\mc F_q$ the Fock module of charge $q$ under the current zero modes. By \eqref{eq:IIB-winding-energy} its ground state has conformal weight
\be
h_q=RE_{\mathrm{zero}}(K^{-1}q)
=\frac12q^TK^{-1}q\,.
\ee
Including the allowed winding sectors \eqref{eq:IIB-winding}, we thus obtain for each asymptotic RR flux class $a$ the state space
\be\label{eq:IIBRRHilbert}
\mc H_a^{\mathrm{RR}}
=\bigoplus_{n\in\Lambda_\Gamma}
\mc F_{p_a+Kn}\,.
\ee

With the standard lattice vertex operators, the trivial asymptotic flux sector gives the lattice vertex operator algebra (VOA) of the McKay lattice,
\be\label{eq:IIBlatticeVOA}
\mc H_0^{\mathrm{RR}}
=\bigoplus_{n\in\Lambda_\Gamma}\mc F_{Kn}
\cong V_{(\Lambda_\Gamma,K)}\,.
\ee
The remaining sectors furnish its irreducible modules \cite{Dong1993,GarnerPaquette2023}. For odd $K$ we obtain a lattice vertex operator superalgebra and the above describes the untwisted sector.\footnote{ Throughout we use unshifted flux conventions. For odd lattices one must further specify the spin structure. The Ramond sectors involve a half-characteristic shift of the charge lattice \cite{Belov:2005it,Kawabata:2025fermionic}.}

Let us verify that this construction reproduces the symmetry theory of section~\ref{sec:SymTFTIIB}. The monodromy of two vertex operators of charges $q,q'\in\Lambda_\Gamma^*$ is determined by
\be
h_{q+q'}-h_q-h_{q'}
=q^TK^{-1}q'
=\ell([q],[q'])\quad\mathrm{mod}\,1\,,
\ee
recovering the K-theoretic linking pairing. For even $K$, the conformal weights themselves descend modulo one to the quadratic refinement $q_0$ of \eqref{eq:CSquadratic}. More generally, recall the characteristic covector $c$ of \eqref{eq:CharKTH}. The corresponding quadratic refinement is
\be\label{eq:IIBweightrefinement}
q_c([q])
=h_{q-c/2}-h_{-c/2}
=\frac12q^TK^{-1}(q-c)
\quad\mathrm{mod}\,1\,.
\ee
Thus the quadratic refinement constructed from boundary $\eta$\:\!-invariants in \eqref{eq:quadratic-eta} admits a direct interpretation in terms of the relative conformal weights in the corresponding shifted sector. Finally, the $r-1$ chiral bosons contribute chiral central charge
$
c_{\mathrm{RR}}=r-1=\operatorname{sign}(K)
$
in agreement with the framing anomaly of the Chern-Simons theory.

We can now also interpret the unimodular lattice extensions encountered in section~\ref{sec:TopologicalBCsIIB}. Choosing a polarization $L\subseteq\mathbb D^{(0)}$ makes the point defects of charges $a\in L$ genuine. The corresponding sectors extend the chiral algebra to
\be\label{eq:IIBpolarizedVOA}
\bigoplus_{a\in L}\mc H_a^{\mathrm{RR}}
\cong V_{(\Lambda_L,K)}\,,
\qquad
\Lambda_L/\Lambda_\Gamma\cong L\,.
\ee
Since $\Lambda_L$ is unimodular, the resulting lattice theory is holomorphic for even $\Lambda_L$ and self-dual as a vertex operator superalgebra for odd $\Lambda_L$ \cite{Kawabata:2025fermionic}. The remaining 0-form symmetry $\widehat L$ acts by its characters on the summands in \eqref{eq:IIBpolarizedVOA}. The gravitational anomaly is unchanged.

This identifies the natural lattice extension of the perturbative RR current algebra from K-theoretic flux quantization. It remains to understand the microscopic origin of the operators changing the winding sectors and whether D-brane instantons generate interactions which survive the geometric engineering limit.

\subsubsection{D-brane Contributions}
\label{sec:DbranesIIB}

We continue to work on the cylinder $\R\times S^1_R$, now in Euclidean signature, and consider D-brane configurations localized at points in 2D. Their insertions mediate transitions between the winding sectors of the chiral RR bosons. We first identify the corresponding vertex operators and then discuss which interactions D-brane instantons can generate in the geometric engineering limit.

By self-duality of the RR 5-form field strength, Euclidean D3-branes are both electric and magnetic sources. Consider a compactly supported D-brane configuration of reduced K-theory charge $n\in\Lambda_\Gamma$. By \eqref{eq:KPresentation} its insertion changes the RR flux by $Kn$ and hence the winding of the chiral bosons by $n$. Equivalently, an insertion at $x$ imposes the monodromy
\be\label{eq:IIB-D3-monodromy}
\frac1{2\pi}\oint_{S^1_x}d\theta^\mu=n^\mu\,,
\ee
where $S^1_x$ is a small circle surrounding $x$. In particular, such insertions preserve the asymptotic RR flux class $a\in\mathbb D^{(0)}$.

The corresponding lowest-weight operator in the chiral RR sector is the lattice vertex operator
\be\label{eq:IIB-D3-vertex}
V_{Kn}(z)=\,:\!\exp\lb iK_{\mu\nu}
n^\nu\theta^\mu(z)\rb\!:\,,
\qquad
h_{Kn}=\frac12n^TKn\,,
\ee
where we suppress the standard lattice cocycles. The exponential reproduces the localized Wess-Zumino coupling of the D-brane to the RR 4-form potential \cite{Minasian:1997mm}. These are precisely the vertex operators extending the Heisenberg current algebra to the lattice VOA \eqref{eq:IIBlatticeVOA}.

The conformal weights of these operators admit a simple interpretation upon T-duality. Recall that T-duality along the external spatial circle exchanges fundamental-string winding in IIA with Kaluza-Klein momentum in IIB \cite{Dasgupta:1996yh}. Further, the internal RR 4-form flux $f$ in IIA maps to the winding $w$ of the chiral RR bosons in IIB.

Denoting the contribution of the winding modes to the spatial momentum by $P_{\mathrm{ch}}^{(0)}$ and choosing positive momentum for the chiral modes, we have by \eqref{eq:IIB-winding-energy}
\be
RP_{\mathrm{ch}}^{(0)}(w)
=RE_{\mathrm{zero}}(w)
=\frac12w^TKw\,.
\ee
A D-brane insertion therefore changes the dimensionless momentum by
\be\label{eq:IIB-momentum-jump}
R\Delta_n P_{\mathrm{ch}}^{(0)}
=w^TKn+\frac12n^TKn
=\Delta_n Q_{\mathrm{NS}}\,,
\ee
reproducing the jump in fundamental-string charge \eqref{deltaQ} across the T-dual particle in IIA. In particular, starting from vanishing RR flux, this jump is precisely the conformal weight $h_{Kn}$.

Interestingly, the string-creation effect of section~\ref{sec:ClosedStringsIIA} is also encoded in the operator product expansion of the D-brane vertex operators. Indeed,
\be\label{eq:IIB-D3-OPE}
V_{Kn}(z)V_{Km}(0)
\sim z^{n^TKm}V_{K(n+m)}(0)\,,
\ee
up to a cocycle phase. The exponent is thus, by \eqref{eq:McKayStringCreation}, the signed number of fundamental strings created upon crossing the corresponding D-brane particles in IIA,
\be
h_{K(n+m)}-h_{Kn}-h_{Km}
=n^TKm=N_{\mathrm{F1}}(n,m)\,.
\ee

Similarly, the linear confining potential \eqref{eq:confiningpotential} of IIA is encoded in the two-point functions of the vertex operators on the cylinder. To see this, consider a particle-antiparticle pair of charges $n,-n$ with Euclidean worldlines wrapping the IIA spatial circle and separated by Euclidean time $\tau>0$. In a background of electric flux $p$, the intervening RR flux contributes an excess Euclidean action
\be
\Delta S_{\mathrm{flux}}^{\mathrm{IIA}}
=2\pi R_{\mathrm{IIA}}\sigma_p(n)\tau\,,
\ee
proportional to the area between the worldlines.

Upon T-duality we obtain an instanton-anti-instanton pair separated by $\tau$. Between the two insertions the winding shifts from $w=K^{-1}p$ to $w+n$. By \eqref{eq:IIB-winding-energy} the corresponding energy difference is
\be\label{eq:IIB-confinement}
\ba
\Delta_n E_{\mathrm{zero}}
&=E_{\mathrm{zero}}(w+n)-E_{\mathrm{zero}}(w)\\
&=\frac1R\lb w^TKn+\frac12n^TKn\rb
=2\pi R_{\mathrm{IIA}}\sigma_p(n)\,.
\ea
\ee
Consequently, denoting the winding ground state by $|w\rangle$, the large-separation behavior of the cylinder correlator is
\be
\langle w|V_{-Kn}(\tau)V_{Kn}(0)|w\rangle
\propto
e^{-2\pi R_{\mathrm{IIA}}\sigma_p(n)\tau}\,,
\qquad \tau\gg R\,.
\ee
For instance, at vanishing background flux this follows immediately from the standard two-point function of a chiral primary,
\be
\langle V_{-Kn}(\tau)V_{Kn}(0)\rangle
=\lb 2R\sinh\frac{\tau}{2R}\rb^{-2h_{Kn}}\,,
\ee
at equal spatial positions and with unit normalization on the plane.

The degenerate flux vacua of \eqref{eq:degenerateflux} correspond to winding ground states of equal conformal weight,
\be
h_{p+Kn}=h_p\,.
\ee
The corresponding two-point functions then approach a non-zero constant at large separations. Returning to $\C^4/\Z_2$, the two minimum-tension representatives $p=\pm4$ give winding ground states of conformal weight one. Alternating insertions of $V_8$ and $V_{-8}$ connect these states,
\be
|{-\tfrac12}\rangle
\xrightarrow{\;V_8\;}
|{\tfrac12}\rangle
\xrightarrow{\;V_{-8}\;}
|{-\tfrac12}\rangle
\xrightarrow{\;V_8\;}\dots\,,
\ee
where we display only the ground-state transitions. This is the T-dual counterpart of the half-asymptotic configurations discussed in section~\ref{sec:DbranesIIA}.

Let us next distinguish the insertion of a D-brane operator from a contribution of D-brane instantons to the effective action. The latter can generate interactions of the form \cite{GreenGutperle1997}
\be\label{eq:IIB-instanton-interaction}
\Delta S_n=\lambda_n\int d^2x\,
V_{Kn}(x)\mc O_n(x)\,,
\qquad
\lambda_n\sim\mc A_n e^{-S_n}\,,
\ee
where $S_n$ denotes the real part of the instanton action and $\mc A_n$ the fluctuation prefactor. Here $\mc O_n$ incorporates the additional fields required to saturate the instanton zero modes.

A strong constraint on such interactions follows from 2D Lorentz invariance. Since $V_{Kn}$ is chiral, the remaining operator must carry opposite spin,
\be
s(\mc O_n)=-h_{Kn}=-\frac12n^TKn\,.
\ee
For terminal singularities the McKay Euler pairing is positive definite. Consequently, for any non-zero charge $n$, such an operator cannot be constructed solely from the localized massless closed-string fields, all of which have the same chirality. Instanton corrections of the form \eqref{eq:IIB-instanton-interaction} therefore require additional degrees of freedom, for example from the untwisted bulk sector which can survive the decoupling limit to supply background fields.

The intrinsic instanton actions are determined in the wrapped particle approximation by
\be\label{eq:IIB-instanton-action}
S_n^{\mathrm{IIB}}
=2\pi R_{\mathrm{IIA}}M_n^{\mathrm{IIA}}\,,
\ee
where $M_n^{\mathrm{IIA}}$ denotes the intrinsic mass of the corresponding particle. The interaction due to the intervening RR flux is already accounted for by the cylinder correlator as in \eqref{eq:IIB-confinement}. Determining which charges admit finite-action representatives as $g_s\rightarrow0$ thus leads back to the question of the charged particle spectrum in section~\ref{sec:DbranesIIA}.\footnote{ For example, the fractional D0-branes of \eqref{eq:Mass} map to fractional D$(-1)$-branes with classical actions
\be
S_{\mathrm{D}(-1)}^\rho
=\frac{2\pi\dim(\rho)}
{|\Gamma|g_s^{\mathrm{IIB}}}\,,
\ee
where we have used $g_s^{\mathrm{IIB}}=g_s^{\mathrm{IIA}} \ell_s/R_{\mathrm{IIA}}$. Their contributions, as well as those of perturbative brane-antibrane configurations, are exponentially suppressed in this limit.}

Finally, consider the implications for the continuous shift symmetries of the RR scalars. Under a constant shift $\theta\mapsto\theta+\alpha$ the D-brane vertex operators transform as
\be
V_{Kn}\mapsto e^{in^TK\alpha}V_{Kn}\,.
\ee
If instanton interactions with shift-neutral dressings survive the geometric engineering limit and their charges generate $K\Lambda_\Gamma$, the unbroken shifts are therefore
\be
\frac{\alpha}{2\pi}
\in\frac{K^{-1}\Lambda_\Gamma^*}{\Lambda_\Gamma}
\cong\widehat{\mathbb D^{(0)}}\,,
\ee
where the last identification uses the K-theoretic linking pairing. These shifts act trivially on the vacuum lattice VOA and by characters on its modules.

Conversely, if the localized low-energy theory consists entirely of the chiral RR bosons, the above spin constraint excludes such interactions. The continuous current symmetries of the lattice VOA then survive in the decoupled 2D theory. In this case the Chern-Simons symmetry theory \eqref{eq:3DCS} captures the finite relative defect sectors and must be supplemented to account for these continuous symmetries.

\subsection{Examples: Terminal Singularities}
\label{sec:ExamplesIIB}

We first revisit the three terminal singularities of section~\ref{sec:ExamplesIIA}. These admit no full polarization and give relative chiral theories. We then consider three further examples admitting polarizations and determine the resulting extensions of the chiral algebra.

\subsubsection{Relative Theories: $\C^4/\Z_2$, $\C^4/\Z_3$ and $\C^4/\Z_5$}

Consider the terminal cyclic quotients of table~\ref{tab:TerminalExamplesIIB}. The reduced McKay Euler pairings are precisely those of \eqref{eq:TerminalEulerExamples}. In IIB these determine both the Chern-Simons levels of the symmetry theory and the current algebras of the localized RR bosons.

\begin{table}[t]
\centering
\renewcommand{\arraystretch}{1.4}
\begin{tabular}{c|c|c|c}
$\Gamma$ & $\Z_2$ & $\Z_3$ & $\Z_5$\\
\hline\hline
Weights & $(1,1,1,1)$ & $(1,-1,1,-1)$
& $(1,-1,2,-2)$\\
SUSY $\mc N$ & $(0,16)$ & $(0,12)$ & $(0,8)$\\
Central Charge $c_{\mathrm{RR}}$ & $1$ & $2$ & $4$\\
\hline
Defect Group $\mathbb D^{(0)}$
& $\Z_8$ & $\Z_3\oplus\Z_9$ & $\Z_5^3$\\
Gauss Sum & $e^{\pi i/4}$ & $i$ & $-1$\\
Residual Defect Group $H^\perp/H$ & $\Z_2$ & $\Z_3$ & $\Z_5$\\
Residual Spin $q_{\mathrm{res}}(1)$
& $\frac14$ & $\frac13$ & $\frac25$\\
\hline
Conformal Weight $h_{K\beta_\mu}$ & $4$ & $3$ & $2$
\end{tabular}
\caption{Terminal cyclic quotients, their
supersymmetry, chiral central charges and
point defect groups. We list the normalized
Gauss sums, the residual discriminant forms
upon condensing the D1-brane subgroup $H$, the conformal weights of the elementary
compact D-brane vertex operators.}
\label{tab:TerminalExamplesIIB}
\end{table}

\medskip
\noindent {\bf Defect Groups and Symmetry Theories:}
Substituting the Euler pairings \eqref{eq:TerminalEulerExamples} into \eqref{eq:3DCS}, the abelian Chern-Simons sectors read
\be\ba
S_{\mathrm{CS}}^{\Z_2}
&=\frac8{4\pi}\int_{M_3}A_1\wedge dA_1\,,\\[0.4em]
S_{\mathrm{CS}}^{\Z_3}
&=\frac6{4\pi}\int_{M_3}
\lb A_1^1\wedge dA_1^1
+A_1^2\wedge dA_1^2
-\frac{1}{2}\lb A_1^1\wedge dA_1^2+A_1^2\wedge dA_1^1\rb\rb\,,\\[0.4em]
S_{\mathrm{CS}}^{\Z_5}
&=\frac1{4\pi}\int_{M_3}
\lb5\sum_{\mu=1}^4 A_1^\mu\wedge dA_1^\mu
-\sum_{\mu,\nu=1}^4 A_1^\mu\wedge dA_1^\nu\rb\,,
\ea\ee
accompanied by the gravitational contributions \eqref{eq:3DgravCS} and R-symmetry sectors with algebras $\mathfrak{so}(16)$, $\mathfrak{so}(12)$ and $\mathfrak{so}(8)$, respectively.

All three lattices are even. Denoting the integral RR fluxes by $p_\mu$, their quadratic refinements \eqref{eq:CSquadratic} are
\be\label{eq:TerminalQuadraticExamples}
\ba
q_0^{\Z_2}([p])
&=\frac1{16}p_1^2\,,\\[0.4em]
q_0^{\Z_3}([p])
&=\frac19\lb p_1^2+p_1p_2+p_2^2\rb\,,\\[0.4em]
q_0^{\Z_5}([p])
&=\frac1{10}\lb
\sum_{\mu=1}^4p_\mu^2+
\lb\sum_{\mu=1}^4p_\mu\rb^2\rb\,,
\ea
\ee
with all expressions understood modulo one. These are precisely the flux-dependent contributions to the fundamental-string charges \eqref{eq:TerminalFluxExamples} in IIA.

Since none of the defect groups have square order, no full polarization exists, even allowing for spin boundary conditions. We can nevertheless condense the subgroup $H=\langle v^3\rangle$ generated by D1-branes wrapping the asymptotic torsional one-cycle. Writing $v=t-1$ as in appendix~\ref{app:Kth}, generators of the remaining defect groups $H^\perp/H$ are
\be
\Z_2:\quad v^2\,,
\qquad
\Z_3:\quad v^2\,,
\qquad
\Z_5:\quad 2v^2\,.
\ee
Evaluating \eqref{eq:TerminalQuadraticExamples} on these generators gives the residual quadratic refinements of table~\ref{tab:TerminalExamplesIIB}, in agreement with the discriminant forms of the $A_1$, $A_2$ and $A_4$ root lattices, respectively.\medskip

\noindent {\bf Chiral Bosons and D-brane Operators:}
Before condensation, the winding ground states have conformal weights given by the right-hand sides of \eqref{eq:TerminalQuadraticExamples}, now retaining their integral parts. The corresponding windings follow from \eqref{eq:IIB-winding},
\be\ba
\Z_2:\qquad
&w^1=\frac{p_1}{8}\,,\\[0.4em]
\Z_3:\qquad
&(w^1,w^2)=\frac19
\lb2p_1+p_2,p_1+2p_2\rb\,,\\[0.4em]
\Z_5:\qquad
&w^\mu=\frac15\lb p_\mu+\sum_{\nu=1}^4p_\nu\rb\,.
\ea\ee

Consider next the compact D-brane configurations of elementary charges $\beta_\mu$. Their vertex operators \eqref{eq:IIB-D3-vertex} are
\be\ba
\Z_2:\qquad
&V_8=\,:\!e^{8i\theta}\!:\,,\\[0.4em]
\Z_3:\qquad
&V_{K\beta_\mu}
=\,:\!\exp\lb 3i(2\theta^\mu-\theta^\nu)\rb\!:\,,
\qquad \nu\neq\mu\,,\\[0.4em]
\Z_5:\qquad
&V_{K\beta_\mu}
=\,:\!\exp\lb i\lb5\theta^\mu-
\sum_{\nu=1}^4\theta^\nu\rb\rb\!:\,.
\ea\ee
Their conformal weights are $4$, $3$ and $2$, respectively. For two distinct elementary charges the operator product expansion \eqref{eq:IIB-D3-OPE} has a third-order pole for $\Z_3$ and a simple pole for $\Z_5$. These reproduce the signed string-creation multiplicities computed in section~\ref{sec:ExamplesIIA}.

Interestingly, none of the three vacuum lattice VOAs contain additional currents beyond those of the chiral RR bosons. Indeed, additional currents would require lattice vectors of squared length 2. By \eqref{eq:BarnesLattice} these would be differences of two distinct irreducible representations lying in $I^2$, which is excluded by the defining congruence of the Barnes lattice.

Upon condensing the D1-brane subgroup $H$, the lattice instead extends from $I^2$ to $I\cong A_{N-1}$. All such differences now give weight-one vertex operators, enhancing the current algebras to
\be
\widehat{\mathfrak{su}}(2)_1\,,
\qquad
\widehat{\mathfrak{su}}(3)_1\,,
\qquad
\widehat{\mathfrak{su}}(5)_1\,,
\ee
respectively, giving the chiral counterpart of the partial polarization discussed in section~\ref{sec:TopologicalBCsIIB}.

\subsubsection{Polarizations: $\C^4/\Z_4$, $\C^4/\Z_9$ and $\C^4/\Z_{25}$}

Let us next consider the terminal cyclic quotients with weights $(1,1,-1,-1)$ and $N=4,9,25$. By \eqref{eq:PolarizationCount} these admit one, two and seven polarizations, respectively. We wish to determine to what extent different polarizations give rise to distinct chiral theories.

Recall from \eqref{eq:IIBpolarizedVOA} that choosing a polarization $L$ extends the chiral algebra to the lattice VOA associated with the unimodular lattice $\Lambda_L$. Its continuous current algebra is determined by the roots of $\Lambda_L$, since each vector of squared length two contributes a weight-one vertex operator \cite{FrenkelKac1980}.\medskip

\noindent {\bf The Spin Polarization:}
For $\C^4/\Z_4$ the unique polarization is
\be
L=\langle2v^2,v^3\rangle
\cong\Z_2\oplus\Z_4\,.
\ee
The corresponding lattice is the unique positive definite unimodular lattice of rank three,
\be
I^2\subset A_3\subset\Z^3\,,
\ee
with successive indices four and two. The resulting vertex operator superalgebra is that of three complex chiral fermions. Indeed, the six lattice vectors of squared length one give six fields of conformal weight $\tfrac12$. Their bilinears generate the current algebra $\widehat{\mathfrak{so}}(6)_1$.\medskip

\noindent {\bf The $E_8$ Lattice:}
For $\C^4/\Z_9$ both polarizations give even unimodular extensions of rank eight, necessarily the $E_8$ lattice. For the canonical polarization \eqref{eq:CyclicPolarization} we have
\be
L_{\mathrm{can}}=\langle3v^2,v^3\rangle
\cong\Z_3\oplus\Z_9\,,
\qquad
I^2\subset A_8\subset E_8\,,
\ee
with successive indices nine and three. The eight chiral RR currents are supplemented by the 240 vertex operators associated with the roots of $E_8$. Together they generate $\widehat{\mathfrak e}_8{}_1$. Thus distinct polarizations can give isomorphic chiral algebras.\medskip

\noindent {\bf Niemeier Lattices:}
For $\C^4/\Z_{25}$ the unimodular extensions are even and of rank 24. They are therefore Niemeier lattices \cite{Niemeier1973}. Among the seven polarizations we find
\be\ba
L_{\mathrm{can}}
&=\langle5v^2,v^3\rangle
\cong\Z_5\oplus\Z_{25}\,,\\
L_2&=\langle5v,5v^2,5v^3\rangle
\cong\Z_5^3\,.
\ea\ee
The remaining five polarizations intersect the D1-brane subgroup $H$ trivially.

To distinguish the resulting chiral theories, we count the roots of their charge lattices. As shown in appendix~\ref{app:Kth}, the canonical polarization gives 600 roots, while $L_2$ gives 120. The remaining five extensions have no roots and hence give the Leech lattice. We collect the results in table~\ref{tab:NiemeierIIB}.

\begin{table}[t]
\centering
\renewcommand{\arraystretch}{1.35}
\begin{tabular}{c|c|c|c|c}
$|L\cap H|$ & $\#$ & $\widehat L$
& Roots & Current algebra\\
\hline\hline
$25$ & $1$ & $\Z_5\oplus\Z_{25}$
& $A_{24}$ & $\widehat{\mathfrak{su}}(25)_1$\\
$5$ & $1$ & $\Z_5^3$
& $A_4^6$ & $\widehat{\mathfrak{su}}(5)_1^{\oplus6}$\\
$1$ & $5$ & $\Z_5\oplus\Z_{25}$
& $\varnothing$ & $\widehat{\mathfrak u}(1)^{24}$
\end{tabular}
\caption{The seven polarizations of
$\C^4/\Z_{25}(1,1,-1,-1)$, their associated
0-form symmetry groups and the current
algebras of the polarized chiral theories.
Here $H$ is the D1-brane subgroup and
$\#$ denotes the number of polarizations.}
\label{tab:NiemeierIIB}
\end{table}

Interestingly, the canonical polarization and those giving the Leech lattice have isomorphic 0-form symmetry groups. They are even related by automorphisms of the discriminant form. Nevertheless, their chiral theories have 624 and 24 independent currents, respectively. The corresponding automorphisms of the defect group therefore do not lift to isometries of the McKay lattice.

\section{On M-theory Uplifts: The Origins of K-theoretic Extensions}
\label{sec:Mtheory}

Throughout this work we have emphasized the role of K-theoretic extensions in determining the generalized symmetries of geometrically engineered 2D theories. For IIA backgrounds it is natural to ask how these extensions arise upon circle reduction from M-theory, where symmetry theories are conventionally constructed using differential cohomology.

For this, consider M-theory on an isolated Calabi-Yau fourfold singularity $X=\C^4/\Gamma$ admitting a smooth crepant resolution $\widetilde X$. We first recall the relevant symmetry data of the resulting 3D theory with at least $\mc N=2$ supersymmetry \cite{vanBeest:2022fss,Najjar:2023hee}. We then return to the example of local $\P^3$ and discuss the M-theory origin of both the screening relations and the BPS spectrum derived in section~\ref{sec:ExamplesIIA}.\medskip

\noindent {\bf Cohomological Symmetry Data:}
Denote the compact 2-, 4- and 6-cycles of $\widetilde X$ by $C_i$, $S_\alpha$ and $D_j$, respectively. Assuming torsion-free even homology and vanishing odd homology, the long exact sequence of the pair $(\widetilde X,\partial X)$ gives
\be
\ba
H^2(\partial X;\Z)
&\cong\operatorname{coker}
\lb C_i\cdot D_j\rb\,,\\
H^4(\partial X;\Z)
&\cong\operatorname{coker}
\lb S_\alpha\cdot S_\beta\rb\,,\\
H^6(\partial X;\Z)
&\cong\operatorname{coker}
\lb D_j\cdot C_i\rb\,.
\ea
\ee
The first and last groups are Pontryagin dual by the torsion linking pairing.

Reducing the M-theory 4-form flux on torsional 2- and 4-cocycles gives the background fields for finite 1-form and $(-1)$-form symmetries, respectively \cite{vanBeest:2022fss,Najjar:2024vmm}. Their magnetic duals give background fields for 0-form and 2-form symmetries. In particular, M2-branes wrapping non-compact 2-cycles give line defects, while M5-branes wrapping non-compact 4-cycles give surface defects in the 3D theory.

Upon circle reduction both give line defects in IIA, provided the M5-branes also wrap the M-theory circle. The remaining D6-brane line defects lift to Kaluza-Klein monopoles. Recalling the skeletal filtration \eqref{eq:Filtration}, we thus obtain
\be
\begin{array}{c|c|c}
\text{M-theory} & \text{IIA}
& \text{Associated graded charge}\\
\hline\hline
\text{M2} & \text{D2}
& H^6(\partial X;\Z)\\
\text{M5 on }S^1 & \text{D4}
& H^4(\partial X;\Z)\\
\text{KK monopole} & \text{D6}
& H^2(\partial X;\Z)
\end{array}
\ee
The question is how these charges combine into the IIA line defect group $\mathbb D^{(1)}\cong\bar K^0(\partial X)$. In particular, we see that recovering the full filtration requires including the gravitational sector of M-theory.\medskip

\noindent {\bf Local $\P^3$:}
Consider again the crepant resolution of $\C^4/\Z_4(1,1,1,1)$,
\be
\widetilde X_4=\operatorname{Tot}(K_{\P^3})\,.
\ee
Denote the exceptional divisor by $D$ and the pullback of a hyperplane divisor by $F$. The compact 4-cycle $S=\P^2$ and the line $L=\P^1$ are represented by $D\cdot F$ and $D\cdot F^2$, respectively. From
\be
D\cdot F^3=1\,,\qquad
D^2\cdot F^2=-4\,,\qquad
D^3\cdot F=16\,,
\ee
we obtain $D\cdot L=S\cdot S=-4$ and hence
\be
H^2(\partial X;\Z)
\cong H^4(\partial X;\Z)
\cong H^6(\partial X;\Z)
\cong\Z_4\,.
\ee

Interestingly, the 4D symmetry theory already exhibits a mixing between these sectors. Denoting the $\Z_4$ backgrounds for the 1-form and $(-1)$-form symmetries by $B_2$ and $b_0$, respectively, the M-theory Chern-Simons coupling reduces to \cite{Najjar:2023hee}
\be\label{SymTFT}
\frac{S_{\mathrm{anom}}}{2\pi}
=-\frac18 b_0\int_{M_4}\mathfrak P(B_2)
\quad\mathrm{mod}\,1\,,
\ee
where $\mathfrak P$ denotes the Pontryagin square and $M_4$ is spin. The 1-form symmetry anomaly thus depends on the choice of torsional 4-form flux.

To determine the extensions upon circle reduction, let us extend the computation of the wrapped D2-brane charge \eqref{eq:lineP3RRcharge} to the remaining compact D-branes. Recall that
\be
K^0(\widetilde X_4)\cong\Z[v]/(v^4)\,,
\qquad
v=t-1\,,\quad t=[\mc O_D(-1)]\,.
\ee
Denoting the inclusions of the compact cycles by $\iota_L,\iota_S,\iota_D$, we obtain the screening charges
\be\label{eq:MtheoryScreening}
\ba
 \relax[\iota_{L*}\mc O_L(-1)]
&=(1-t^{-4})t(1-t)^2
=4v^3\,,\\
[\iota_{S*}\mc O_S(-1)]
&=(1-t^{-4})t(1-t)
=-4v^2+6v^3\,,\\
[\iota_{D*}\mc O_D(-2)]
&=(1-t^{-4})t^2
=4v-2v^2+4v^3\,.
\ea
\ee
Together with the bulk D0-brane these generate the compactly supported K-theory lattice.

Restricting to infinity, all three charges vanish. We thus recover the appendix~\ref{app:Kth}, relations 
\be
4v^3=0\,,\qquad
4v^2=2v^3\,,\qquad
4v=2v^2\,.
\ee
Consequently, successively including the M2-brane, wrapped M5-brane and KK monopole charges gives the filtration
\be\label{eq:MtheoryFiltration}
\begin{array}{ccccc}
\langle v^3\rangle
&\subset&\langle v^2,v^3\rangle
&\subset&\langle v,v^2,v^3\rangle\\[0.3em]
\rotatebox{90}{$\cong$}&&
\rotatebox{90}{$\cong$}&&
\rotatebox{90}{$\cong$}\\[0.3em]
\Z_4
&\subset&\Z_8\oplus\Z_2
&\subset&\Z_{16}\oplus\Z_2^2
\end{array}
\ee
with successive quotients $\Z_4$.

The first extension admits a natural interpretation in terms of the quantization of the M5-brane worldvolume fields. Indeed, the compact 4-cycle $S=\P^2$ is non-spin. The D4-brane wrapping $S$ therefore carries half-integral worldvolume flux and hence induced D2-brane charge \cite{Freed:1999vc}. Concretely, writing $H=c_1(\mc O_S(1))$, the degree-two component of its charge vector on $S$ is
\be
c_1(\mc O_S(-1))+\frac12c_1(TS)
=-H+\frac32H=\frac12H\,.
\ee
The M-theory origin of this shift lies in the quantization of the self-dual field on the wrapped M5-brane \cite{Witten:1999vg}.

The second extension involves the KK monopole. Indeed, the M2- and wrapped M5-brane charges generate a subgroup of exponent eight, while the D6-brane charge $v$ has order sixteen. Recovering the $\Z_{16}$ factor thus requires going beyond the M2- and M5-brane sectors. It would be interesting to derive the full extension structure directly in eleven dimensions, accounting for the mixed coupling \eqref{SymTFT} and the KK monopole worldvolume couplings.\medskip

\noindent {\bf Wrapped M2-branes:}
Finally, let us recover the 3D interpretation of the BPS spectrum derived in section~\ref{sec:ExamplesIIA}. The D2-brane wrapping $L$ with vanishing D0-charge lifts to an M2-brane with vanishing Kaluza-Klein momentum. Its worldline quantum mechanics is that of an M2-brane wrapping a rational curve in a local Calabi-Yau fourfold \cite{Huang:2026mwe}.

In three dimensions the BPS particles carry an additional quantum number, their spin $J_{\mathrm M}$ under the massive little group. In the fermion polarization of \cite[section~6.2.2]{Huang:2026mwe}, the tangent, Fermi and goldstino creation operators carry spins $+\tfrac12,-\tfrac12,-\tfrac12$, respectively. Choosing the fermion vacuum to have zero spin, we obtain
\be
J_{\mathrm M}=\frac12(p-s-n)\,,
\qquad
F_V=p+s+n-4\,,
\ee
where $p,s,n$ denote the corresponding occupation numbers.

Recall that the internal ground states occur in two copies of the $\mathbf6$ of $SU(4)$, with $(p,s)=(4,0)$ and $(0,3)$. Including the goldstino doublet gives
\be
\begin{array}{c|c|c|c}
(p,s)&\text{Multiplicity}
&(J_{\mathrm M},F_V)_{n=0}
&(J_{\mathrm M},F_V)_{n=1}\\
\hline\hline
(4,0)&6&(2,0)&(\tfrac32,1)\\[0.3em]
(0,3)&6&(-\tfrac32,-1)&(-2,0)
\end{array}
\ee
Upon circle reduction the 3D spin grading is lost, while the vector R-charges reproduce the character \eqref{eq:lineP3Rcharacter}.

\section{Discussion and Outlook}

In this paper we studied the generalized symmetries of 2D theories engineered by type II string theory on Calabi-Yau fourfold orbifolds $X=\C^4/\Gamma$. Our starting point throughout was the asymptotic boundary $\partial X$. Working radially inwards, we constructed the 3D symmetry theories, determined their topological boundary conditions and studied the 2D systems at their physical boundaries starting in perturbative string theory. This approach applied in particular to terminal singularities, for which the usual description in terms of a crepant resolution is unavailable.

A central observation was that the extension structures of K-theory have direct physical consequences for (non-)perturbative degrees of freedom. Geometrically, D-branes wrapping torsional cycles of different dimensions can carry charges in the same cyclic factor of the defect group. Consequently, computing the individual cohomology groups of the asymptotic boundary generally does not suffice to determine the generalized symmetries. We incorporated these effects into the defect group and branes at infinity constructions \cite{DelZotto:2015isa,Morrison:2020ool, Albertini:2020mdx,GarciaEtxebarria:2022vzq, Apruzzi:2022rei,Heckman:2022muc} and derived the corresponding symmetry theories from differential K-theory.

Interestingly, much of the resulting physics is governed by a single integral pairing, the reduced McKay Euler pairing $K$. Its cokernel gives the D-brane defect group and its inverse determines the torsion linking pairing. For isolated terminal singularities it further determines the kinetic terms of the localized RR gauge fields in IIA and the current algebra of the chiral RR bosons in IIB.

In IIA the K-theoretic extensions govern the decomposition into universes and the shifts of discrete $\theta$-parameters, subject to the dynamical realization of the screening relations. We further constructed symmetry surfaces ending on half-BPS line operators directly from D-brane worldvolume actions. On the physical boundary we determined the tensions and fundamental-string charges of RR flux backgrounds and proposed a prescription for computing the localized gravitational charge of non-isolated quotients directly from the orbifold action \eqref{eq:NSchargeNonIsolated}.

In IIB we derived the level matrix of the abelian Chern-Simons symmetry theory and constructed the quadratic refinement of the linking pairing from boundary $\eta$-invariants. The K-theoretic quantization of RR fluxes then led us to a description of the localized chiral sector in terms of the lattice VOA of the McKay lattice. Its modules reproduce the point defect group, their monodromies the linking pairing and their relative conformal weights the quadratic refinement.

T-duality relates several seemingly distinct applications of the McKay Euler pairing. In particular, the signed number of fundamental strings created upon crossing two D-brane particles of charges $n,m$ in IIA is precisely the exponent in the operator product expansion of their T-dual vertex operators in IIB. Similarly, the linear interaction due to the intervening RR electric flux in IIA determines the large-separation behavior of the corresponding two-point functions on the IIB cylinder.

The IIB construction also illustrates how a choice of topological boundary condition can enhance the continuous symmetry of the physical boundary theory. Polarizations extend the McKay lattice to a unimodular lattice, making additional point operators genuine. Among these there can be conserved currents. For isolated terminal cyclic quotients $\C^4/\Z_N$ we classified and counted the polarizations \eqref{eq:PolarizationCount}. They exist precisely for square $N$, with bosonic polarizations requiring $N$ to be an odd square. For $N=9$ we obtained the $E_8$ lattice VOA. For $N=25$ different polarizations give the Niemeier lattices with root systems $A_{24}$ and $A_4^6$, as well as the Leech lattice.

For smooth crepant resolutions we studied the charged BPS particle spectrum in IIA by quantizing the worldline theories of wrapped D-branes. In the example of local $\P^3$ we recovered the moduli space and obstruction bundle of a wrapped D2-brane directly from the McKay quiver. The resulting 12 short multiplets have a vanishing internal Witten index but a non-trivial R-charge character \eqref{eq:lineP3Rcharacter}. For the same geometry we traced the K-theoretic extensions to the successive inclusion of M2-brane, wrapped M5-brane and Kaluza-Klein monopole charges.

Several open questions remain. Most immediately, which compactly supported D-brane charges admit finite-mass representatives in the geometric engineering limit of terminal singularities? In IIA the answer determines whether the effective theory exhibits additional universes beyond those captured by the K-theoretic defect group. In IIB the corresponding question concerns finite-action D-brane instantons. 

It would further be interesting to extend the construction to include the full $SL(2,\Z)$ multiplets of strings and 5-branes in IIB. This requires a description of the charge lattice and its pairings which treats NSNS and RR charges on equal footing. A complementary question concerns the relation to the quiver theories on D-branes probing the same singularities. These involve different decoupling limits and retain charge sectors removed in passing to reduced K-theory.

Finally, can the K-theoretic extensions be derived directly in eleven dimensions? Already for local $\P^3$ the M2- and wrapped M5-brane charges generate a subgroup of exponent eight, while the full IIA defect group contains an element of order sixteen. Understanding the contribution of the gravitational sector to the M-theory charge lattice therefore appears essential. For terminal singularities these questions tie in with the more fundamental problem of identifying the degrees of freedom localized at orbifold singularities in M-theory.

\section*{Acknowledgements}

We thank Vivek Chakrabhavi, Jonathan Heckman, Yutong Huang, Qinjian Lou, and Shani Meynet for helpful discussions. The work of MC is supported by the DOE (HEP) Award DE-SC0013528,
the Slovenian Research Agency (ARRS No. P1-0306) and Fay R. and Eugene L. Langberg
Endowed Chair funds. JT is supported by National Natural Science Foundation of China under Grant No. 12405085 and by the Natural Science Foundation of Shanghai (Grant No. 24ZR1419300). JT would like to thank Ying Zhang for her love and support. YNW and HZ are supported by National Natural Science Foundation of China under Grant No. 12422503. MH gratefully acknowledges the hospitality of
the Okinawa Institute of Science and Technology
(OIST), the 2026 Simons Summer Workshop, the
Jefferson Physical Laboratory and the Center
of Mathematical Sciences and Applications (CMSA)
at Harvard University, the Institute of Theoretical
Physics at Peking University, and the High Energy
Theory Group at the University of Pennsylvania
during various stages of this work.

\appendix

\section{K-theory of Lens Spaces}
\label{app:Kth}

In this appendix we derive \eqref{eq:Abelian} and relate the generators of the filtration \eqref{eq:Filtration} to the Smith basis used in section~\ref{sec:ExamplesIIA}. Since the representation ring argument applies uniformly in all dimensions, we first consider general lens spaces $S^{2q-1}/\Z_N$ before specializing to $q=4$ and discussing the extension structure relevant to our D-brane configurations.\medskip

\noindent {\bf Representation Ring:}
Consider a fixed-point-free linear action of $\Z_N$ on $S^{2q-1}\subset\C^q$ with weights $(w_1,\dots,w_q)$. Let $t$ generate the character group of $\Z_N$, so that
\be
R(\Z_N)\cong\Z[t]/(t^N-1)\,.
\ee
The dimension homomorphism sends $t\mapsto1$. Its kernel, consisting of virtual representations of dimension zero, is called the augmentation ideal
\be
I=\ker\left(\dim:R(\Z_N)\rightarrow\Z\right)=(t-1)\,.
\ee
Since each $w_i$ is coprime to the order $N$, the elements $1-t^{-w_i}$ each generate $I$. Consequently, the K-theoretic Euler class \eqref{math:euler-map} is given by
\be
e_{\Z_N}=\prod_{i=1}^q(1-t^{-w_i})\,,
\qquad \operatorname{Im} E_{\Z_N}=I^q\,,
\ee
and generates $I^q$. The sequence \eqref{math:euler-sequence} therefore gives, independently of the weights \cite{Atiyah1966Power},
\be\label{eq:K0_Atiyah}
K^0(S^{2q-1}/\Z_N)
\cong\frac{R(\Z_N)}{I^q}
\cong\frac{\Z[v]}{(v^q,(1+v)^N-1)}\,,
\qquad v=t-1\,.
\ee
The constant term generates a $\Z$ summand, while the reduced K-theory group $\bar K^0(S^{2q-1}/\Z_N)$ is generated additively by $v,\dots,v^{q-1}$. Multiplying the relation
\be
(1+v)^N-1=0\,,
\ee
 by $1,v,\dots,v^{q-2}$ and using $v^q=0$, we obtain
\be
\bar K^0(S^{2q-1}/\Z_N)
\cong\frac{\Z^{q-1}}{\Z^{q-1}M_{q,N}}\,,
\qquad
(M_{q,N})_{ij}=
\begin{cases}
\binom{N}{j-i+1} & j\geq i\,,\\[0.5em]
0 & j<i\,.
\end{cases}
\ee
In this appendix we use row vectors for the charges.

Specializing to $q=4$, the relation matrix reads
\be\label{eq:Mk_matrix}
M_{4,N}=
\begin{pmatrix}
N & \binom{N}{2} & \binom{N}{3}\\
0 & N & \binom{N}{2}\\
0 & 0 & N
\end{pmatrix}\,.
\ee
To determine its Smith normal form, let $\Delta_j$ denote the greatest common divisor of its $j\times j$ minors. Setting $d=\gcd(N,6)$ and $e=\gcd(N,2)$, we find
\be\ba
\Delta_1
&=\gcd\left(N,\binom{N}{2},\binom{N}{3}\right)
=\frac{N}{d}\,,\\
\Delta_2
&=\gcd\left(N^2,N\binom{N}{2},
\binom{N}{2}^2-N\binom{N}{3}\right)
=\frac{N^2}{de}\,,\\
\Delta_3&=N^3\,.
\ea\ee
Consequently, we establish \eqref{eq:Abelian} by
\be
\operatorname{SNF}(M_{4,N})
=\operatorname{diag}\left(
\frac{N}{d},\frac{N}{e},Nde\right)\,.
\ee\medskip

\noindent {\bf Extension Structure:}
In the presentation \eqref{eq:K0_Atiyah}, the filtration \eqref{eq:Filtration} takes the form
\be
\bar K^0(S^7/\Z_N)=(v)\supset(v^2)
\supset(v^3)\supset0\,,
\qquad
\frac{(v^j)}{(v^{j+1})}
\cong H^{2j}(S^7/\Z_N;\Z)\cong\Z_N\,,
\ee
with $j=1,2,3$. The off-diagonal entries of \eqref{eq:Mk_matrix} determine the extensions between successive quotients. For example, for $N=2$ the relations reduce to
\be
v^2=-2v\,,\qquad v^3=4v\,,\qquad 8v=0\,,
\ee
giving the filtration $\Z_8\supset\Z_4\supset\Z_2$ discussed in section~\ref{sec:DefectData}. Here $v=L_1-1$ is precisely the generator entering the linking pairing \eqref{eq:selflink}. For $N=4$ we have instead
\be
4v=-6v^2-4v^3\,,\qquad
4v^2=-6v^3\,,\qquad 4v^3=0\,,
\ee
and hence
\be\label{eq:v_Z16}
4v^3=8v^2=16v=0\,.
\ee
More explicitly, a Smith decomposition $UM_{4,4}V=\operatorname{diag}(2,2,16)$ is given by
\be
U=\begin{pmatrix}
1&0&0\\
2&1&-1\\
4&2&-3
\end{pmatrix}\,,
\qquad
V=\begin{pmatrix}
2&-1&1\\
-1&0&2\\
0&1&-4
\end{pmatrix}\,.
\ee
A charge $q$ in the basis $(v,v^2,v^3)$ thus has Smith coordinates $qV$. In particular, $v,v^2,v^3$ have additive orders $16,8,4$, respectively. Conversely, the rows of $V^{-1}$ give the generators
\be
2v+3v^2+2v^3\,,\qquad
4v+8v^2+5v^3\,,\qquad
v+2v^2+v^3\,,
\ee
of the respective summands of $\Z_2\oplus\Z_2\oplus\Z_{16}$.\medskip

\medskip

\noindent {\bf Counting Polarizations:}
We derive \eqref{eq:PolarizationCount} for isolated terminal cyclic quotients with $N=m^2$. By the lattice isometry \eqref{eq:BarnesLattice} we may choose weights $(1,-1,1,-1)$. Evaluating the character sum \eqref{eq:explitict} in the generators $(v,v^2,v^3)$ gives
\be\label{eq:CyclicLinkingMatrix}
\ell=
\begin{pmatrix}
\frac{N^2-1}{12N} & -\frac{N-1}{2N} & \frac1N\\[0.4em]
-\frac{N-1}{2N} & \frac{N-1}{N} & 0\\[0.4em]
\frac1N & 0 & 0
\end{pmatrix}
\quad\mathrm{mod}\,1\,.
\ee
Let $L$ be a Lagrangian subgroup and set $d=|L\cap H|$, with $H=\langle v^3\rangle$ as in \eqref{eq:PartialCyclicPolarization}. Since $L=L^\perp$, its image in $\mathbb D^{(0)}/H^\perp\cong\Z_N$ has order $N/d$. Further, $|L|=m^3$ implies that the image of $L\cap H^\perp$ in $H^\perp/H\cong\Z_N$ has order $m$. Consequently, every polarization admits a unique triangular presentation
\be\label{eq:TriangularPolarization}
L=\left\langle
\frac Nd v^3,\quad
mv^2+av^3,\quad
dv+bv^2+cv^3
\right\rangle\,,
\ee
with $ d\,|\,N$ where $0\leq a,c<N/d$ and $0\leq b<m$. Here the last generator is understood to lift $d$ in $\mathbb D^{(0)}/H^\perp$, including $d=N$ for the trivial image.

Using \eqref{eq:CyclicLinkingMatrix}, isotropy of the generators reduces to the two congruences
\be\label{eq:PolarizationCongruences}
\ba
da-\frac{dm(N-1)}2-mb&=0
\quad\mathrm{mod}\,N\,,\\
2dc-db(N-1)-b^2+\frac{d^2(N^2-1)}{12}
&=0\quad\mathrm{mod}\,N\,.
\ea\ee
Conversely, any solution generates an isotropic subgroup of order at least $m^3$ by the successive quotients of the filtration, and is therefore Lagrangian.

The first congruence has a unique solution for $a$ modulo $N/d$ whenever $d\,|\,mb$. For the second, define
\be
g=\gcd(2d,N)\,.
\ee
For fixed $d,b$, solutions exist precisely when
\be
db(N-1)+b^2-\frac{d^2(N^2-1)}{12}
\in g\Z\,,
\ee
in which case there are $g/d$ choices for $c$.

The counting factorizes over the prime divisors of $m$ by the primary decomposition of the discriminant group. Let $p^e$ be the exact power of $p$ dividing $m$, and let $p^s$ be the exact power dividing $d$, with $0\leq s\leq2e$. Denote the corresponding local number of solutions by $\mathcal P_p(e,s)$.

For $p\geq5$ the divisibility conditions reduce to $p^{\lceil s/2\rceil}|b$, giving
\be
\mathcal P_p(e,s)=p^{e-\lceil s/2\rceil}\,.
\ee
For $p=3$ the denominator in the last term of \eqref{eq:PolarizationCongruences} additionally excludes $s=0$, so that
\be
\mathcal P_3(e,s)=
\begin{cases}
0 & s=0\,,\\
3^{e-\lceil s/2\rceil} & 1\leq s\leq2e\,.
\end{cases}
\ee
Finally, for $p=2$, the cases $s=0,1$ are excluded by the second congruence. For $s=2<2e$ it requires $b=2$ modulo four, while for $3\leq s<2e$ it requires $2^{\lceil(s+1)/2\rceil}|b$. In both cases there are two choices for the 2-primary component of $c$. For $s=2e$ there is a unique solution. Thus
\be
\mathcal P_2(e,s)=
\begin{cases}
0 & s=0,1\,,\\
2^{e-1} & s=2<2e\,,\\
2^{e+1-\lceil(s+1)/2\rceil}
& 3\leq s<2e\,,\\
1 & s=2e\,.
\end{cases}
\ee
Summing over $s$ gives
\be
\mathcal P_p(e)=\sum_{s=0}^{2e}\mathcal P_p(e,s)
=\begin{cases}
2^{e+1}-3 & p=2\,,\\[0.3em]
3^e-1 & p=3\,,\\[0.3em]
p^e+2\frac{p^e-1}{p-1} & p\geq5\,,
\end{cases}
\ee
establishing \eqref{eq:PolarizationCount}.\medskip

\noindent {\bf Niemeier Lattices:}
Let us derive the root systems of
table~\ref{tab:NiemeierIIB}. For $N=25$ the
above counting gives one polarization each
with $d=25,5$ and five with $d=1$.
Recall from \eqref{eq:BarnesLattice} that the
McKay lattice is the Barnes lattice $I^2$.
Its dual consists of vectors
\be
x\in\R^{25}\,,\qquad
\sum_{j=0}^{24}x_j=0\,,\qquad
x_j=\frac{aj+b}{25}\quad\mathrm{mod}\,1\,,
\qquad a,b\in\Z_{25}\,,
\ee
as follows directly from the two defining
conditions on $I^2$.

We first count the integral roots of
$\Lambda_L$. Since $H=I/I^2$, the integral
sublattice $\Lambda_L\cap I$ is the preimage
of $L\cap H$ in $I$. Its roots are therefore
\be
e_i-e_j\,,\qquad i\neq j\,,\qquad
i=j\quad\mathrm{mod}\,\frac{25}{d}\,,
\ee
giving $25(d-1)$ roots.

To bound the number of additional roots,
consider the fractional parts of the coordinates
of $x$. For $a$ coprime to 25 these exhaust
all multiples of $1/25$ modulo one, giving
\be
\|x\|^2\geq\frac{2}{25^2}\sum_{j=1}^{12}j^2
=\frac{52}{25}>2\,.
\ee
For $a=0$ we have $x\in A_{24}^*$.
The minimum squared norm in the class $b$
is $b(25-b)/25$, and evenness of $\Lambda_L$
requires $5\,|\,b$. Thus no additional roots
arise in either case.

Finally, for $\gcd(a,25)=5$ the fractional
parts take five equally spaced values, each
with multiplicity five. Consequently,
\be
\|x\|^2\geq
5\sum_{j=-2}^{2}\left(\frac{j}{5}\right)^2=2\,,
\ee
with equality only for $5\,|\,b$ and all
coordinates chosen in $(-1/2,1/2)$.
There are therefore at most $4\cdot5=20$
additional roots.

Recall that a Niemeier lattice with roots has
$24h$ roots, with $h$ the common Coxeter number
of its irreducible root systems
\cite{Niemeier1973}. Denoting the number of
roots of $\Lambda_L$ by $n_L$, we thus find
\be
25(d-1)\leq n_L\leq25(d-1)+20\,,
\ee
which uniquely fixes
\be\ba
d=25:\qquad &n_L=600\,,\qquad A_{24}\,,\\
d=5:\qquad &n_L=120\,,\qquad A_4^6\,,\\
d=1:\qquad &n_L=0\,,\qquad\ \ \ \ \text{Leech}\,.
\ea\ee
Here we have used the classification of
Niemeier root systems.\medskip

\noindent {\bf Geometric Representatives:}
For the diagonal action of $\Z_N$ consider the standard inclusions
\be
i_j:S^{7-2j}/\Z_N\hookrightarrow S^7/\Z_N\,,
\qquad j=1,2,3\,,
\ee
obtained by setting $j$ complex coordinates to zero. Identifying $t$ with the pullback of $\mc O_{\P^3}(-1)$ along $S^7/\Z_N\rightarrow\P^3$, these submanifolds are the zero loci of $j$ transverse sections of $t^\vee$. Their K-theoretic Gysin images are therefore
\be
(i_j)_!1=(1-t)^j=(-v)^j\,.
\ee
Thus the asymptotic 5-, 3- and 1-cycles give representatives of the successive filtration classes, as anticipated in section~\ref{sec:DefectData}.

For example, for $N=2$, using $(1-t)^2=2(1-t)$, we obtain
\be
2(i_1)_!1=(i_2)_!1\,,\qquad
2(i_2)_!1=(i_3)_!1\,,\qquad
2(i_3)_!1=0\,,
\ee
or equivalently, setting $u=1-t=-v$, 
\be
2u=u^2\,,\qquad 2u^2=u^3\,,\qquad 2u^3=0\,.
\ee
These are precisely the D-brane annihilation relations discussed in section~\ref{sec:DefectData}.

\section{Orbifold Cohomology and RR Pairings}
\label{sec:OrbCohoRing}

In this appendix we relate the Chen-Ruan orbifold cohomology of $\C^d/\Gamma$, with $d$ the complex dimension, to the kinetic pairing of localized RR fields. We first consider the familiar case of ADE singularities and then generalize the discussion to isolated terminal Calabi-Yau fourfold singularities.

\subsection{ADE Singularities}
\label{ssec:ADE}

Consider the singularity $X=\C^2/\Gamma$ with $\Gamma\subset SU(2)$. Every non-trivial group element has age one and the non-trivial Chen-Ruan cohomology groups are
\be
H_{\mathrm{CR}}^{0,0}(X)\cong\C\,,
\qquad
H_{\mathrm{CR}}^{1,1}(X)\cong\C^{r-1}\,,
\qquad r=|\mathrm{Conj}(\Gamma)|\,.
\ee
The latter geometrizes the localized RR ground states of the orbifold CFT.

Denote by $1_{[g]}$ the generator of the twisted sector associated to the non-trivial conjugacy class $[g]$. The corresponding component of the inertia stack is $[\mathrm{pt}/C(g)]$, where $C(g)$ denotes the centralizer of $g$. The orbifold Poincar\'e pairing is therefore \cite{Chen:2000cy}
\be
\int_X 1_{[g]}\cup 1_{[h]}
=\frac{\delta_{[h],[g^{-1}]}}{|C(g)|}\,.
\ee
Throughout this appendix products involving the localized classes are understood with compact supports. We denote the compactly supported top-degree class of the untwisted sector, normalized to integrate to one, by $\sigma_{\mathrm{cpct}}^{(d,d)}$.

For comparison with the intersection pairing of the ALE resolution $\widetilde X$, we introduce the complex normalization $\sigma_{[g]}^{(1,1)} =i\sqrt{|C(g)|}\,1_{[g]}$. We then have
\be\label{eq:ASD}
\sigma_{[g]}^{(1,1)}\cup\sigma_{[h]}^{(1,1)}
=-\delta_{[h],[g^{-1}]}
\sigma_{\mathrm{cpct}}^{(2,2)}\,.
\ee
The phase reproduces the sign of the geometric intersection pairing. We will recover this sign from the open-string index below.

Let $\rho_0=\mathbf 1,\rho_1,\ldots,\rho_{r-1}$ denote the irreducible representations of $\Gamma$ and $\chi_i$ their characters. We specialize to $\Gamma\cong\Z_N$ with generator $g$ acting via $(z_1,z_2)\mapsto(\omega z_1,\omega^{-1}z_2)$, where $\omega=\exp(2\pi i/N)$. The twisted sectors are labelled by group elements $g^a$, with $a=1,\ldots,N-1$. The nodes of the McKay quiver are labelled by the characters $\chi_i(g^a)=\omega^{ia}$, with $i=0,\ldots,N-1$.

To relate the two descriptions we consider the discrete Fourier transform
\be
\rho_{\chi_i}^{(1,1)}
=\frac1{\sqrt N}\sum_{a=1}^{N-1}
\omega^{ia}\sigma_a^{(1,1)}\,,
\ee
where $\sigma_a^{(1,1)}$ denotes $\sigma_{[g^a]}^{(1,1)}$. Using \eqref{eq:ASD}, the cup product evaluates to
\be\label{eq:innerprod}
\rho_{\chi_i}^{(1,1)}\cup\rho_{\chi_j}^{(1,1)}
=\lb-\delta_{ij}+\frac1N\rb
\sigma_{\mathrm{cpct}}^{(2,2)}\,.
\ee
The constant term reflects the omission of the untwisted sector. Introducing the differences
\be
\phi_\mu^{(1,1)}
=\rho_{\chi_\mu}^{(1,1)}
-\rho_{\chi_{\mu-1}}^{(1,1)}\,,
\qquad \mu=1,\ldots,N-1\,,
\ee
we obtain minus the Cartan matrix of $\mathfrak{su}_N$,
\be
\int_X\phi_\mu^{(1,1)}\cup\phi_\nu^{(1,1)}
=-2\delta_{\mu\nu}
+\delta_{\mu,\nu+1}
+\delta_{\mu+1,\nu}
=-\mathscr C_{\mu\nu}\,.
\ee
This agrees with the intersection pairing of the exceptional curves of the ALE resolution. Denote by $\widetilde\phi_\mu^{(1,1)}$ the square-integrable harmonic representatives of their Poincar\'e duals. These are anti-self-dual and the corresponding RR kinetic pairing is
\be
\int_{\widetilde X}
\widetilde\phi_\mu^{(1,1)}
\wedge*\widetilde\phi_\nu^{(1,1)}
=\mathscr C_{\mu\nu}\,.
\ee

In preparation for the fourfold discussion, we rewrite the differences as
\be
\phi_\mu^{(1,1)}
=\frac1{\sqrt N}\sum_{a=1}^{N-1}
\omega^{\mu a}(1-\omega^{-a})
\sigma_a^{(1,1)}\,.
\ee
When computing the pairing, the additional factors contribute
\be
|1-\omega^{-a}|^2
=4\sin^2\lb\frac{\pi a}{N}\rb
=\det_Q(1-g^{-a})\,,
\ee
where $Q=\C^2$ is the defining representation of $\Gamma$. Consequently,
\be
\mathscr C_{\mu\nu}
=\frac1N\sum_{a=1}^{N-1}
\overline{\chi_\mu(g^a)}
\chi_\nu(g^a)
\det_Q(1-g^{-a})\,.
\ee
This is precisely the reduced McKay Euler pairing \eqref{math:euler-matrix}. The operation of taking differences has introduced the character of the K-theoretic Euler class.

To understand the physical origin of this factor, consider fractional D-branes labelled by the irreducible representations $\rho_i$ and $\rho_j$ of $\Gamma$. Denote by $\mathcal H_{\mathrm R,\mathrm{int}}$ the internal Ramond-sector open-string Hilbert space before the orbifold projection, with Chan-Paton factors and external zero modes removed. Further, denote by $F$ the internal worldsheet fermion number. The internal open-string Witten index \cite{WittenIndex1982,BilloCrapsRoose2001} is computed by projecting onto $\Gamma$-invariant states,
\be
I_{ij}
=\frac1{|\Gamma|}\sum_{g\in\Gamma}
\overline{\chi_i(g)}\chi_j(g)
\mathrm{Tr}_{\mathcal H_{\mathrm R,\mathrm{int}}}
\lb g(-1)^F\rb\,.
\ee

We formulate the following computation for isolated quotient singularities in general complex dimension $d$. Let $\exp(2\pi i\nu_k(g))$, with $k=1,\ldots,d$, denote the eigenvalues of $g$ acting on $Q=\C^d$. For $g\neq1$ we have $0<\nu_k(g)<1$ by isolation. The non-zero oscillator contributions to the index cancel. In the Ramond-sector sign conventions of \cite{BilloCrapsRoose2001}, the index evaluates to
\be\label{eq:OrbifoldOpenIndex}
I_{ij}
=\frac{(-i)^d}{|\Gamma|}
\sum_{g\neq1}
\overline{\chi_i(g)}\chi_j(g)
\prod_{k=1}^d 2\sin(\pi\nu_k(g))\,.
\ee
The untwisted contribution vanishes due to internal fermionic zero modes.

For ADE singularities, $d=2$, the sine factors combine into $\det_Q(1-g^{-1})$ and we obtain
\be
I_{ij}=-(E_\Gamma^{(2)})_{ij}\,.
\ee
Restricting to the non-trivial irreducible representations gives minus the finite ADE Cartan matrix,
\be
I_{\mu\nu}=-\mathscr C_{\mu\nu}\,,
\qquad \mu,\nu=1,\ldots,r-1\,.
\ee
This generalizes the intersection pairing computed above to all ADE singularities.

In the closed-string channel the same index is computed by the overlap of the twisted RR boundary states. The coefficients of the $[g]$-twisted boundary states associated to $\rho_i$ are proportional to
\be\label{eq:OrbifoldRRCharges}
\frac{\chi_i(g)}{\sqrt{|C(g)|}}
\prod_{k=1}^d\sqrt{2\sin(\pi\nu_k(g))}\,,
\ee
see equations (4.41) and (4.53)-(4.58) of \cite{BilloCrapsRoose2001}. These coefficients determine the twisted RR charges of fractional branes, up to the overall RR normalization.

For ADE singularities the sine factors in \eqref{eq:OrbifoldRRCharges} combine into $\sqrt{\det_Q(1-g^{-1})}$. Thus the normalization relevant to RR fields is a weighted character transform. For $\Gamma\cong\Z_N$ this agrees with our construction of the classes $\phi_\mu^{(1,1)}$, up to phases of the individual twisted-sector generators preserving the pairing. The positive RR kinetic pairing is the McKay Euler pairing, while the geometric intersection pairing differs by a sign.

\subsection{Terminal Singularities}
\label{app:termsing}

Consider next an isolated terminal Calabi-Yau fourfold singularity $X=\C^4/\Gamma$. All non-trivial conjugacy classes have age two. The non-trivial Chen-Ruan cohomology groups are
\be
H_{\mathrm{CR}}^{0,0}(X)\cong\C\,,
\qquad
H_{\mathrm{CR}}^{2,2}(X)\cong\C^{r-1}\,,
\qquad r=|\mathrm{Conj}(\Gamma)|\,.
\ee
We normalize the twisted-sector generators as $\sigma_{[g]}^{(2,2)}=\sqrt{|C(g)|}\,1_{[g]}$. The product with compact supports is then
\be\label{eq:CRterminalpairing}
\sigma_{[g]}^{(2,2)}\cup\sigma_{[h]}^{(2,2)}
=\delta_{[h],[g^{-1}]}
\sigma_{\mathrm{cpct}}^{(4,4)}\,.
\ee
Compared to \eqref{eq:ASD}, we have changed the phase convention to account for the dimension-dependent sign of the index \eqref{eq:OrbifoldOpenIndex}.

For $\Gamma\cong \Z_N$, repeating the Fourier transform and taking differences as in the ADE case would again give a Cartan matrix. However, this does not reproduce the four-dimensional McKay Euler pairing which depends on the action of $\Gamma$ on $\C^4$, not just on the abstract group. 

To recover the appropriate normalization we return to the fractional-brane RR charges \eqref{eq:OrbifoldRRCharges}. Recall that for terminal singularities the eigenvalues organize into pairs as in \eqref{gamma}. Denoting the character of the K-theoretic Euler class by
\be
e_\Gamma(g)=\det_Q(1-g^{-1})\,,
\ee
we have
\be
e_\Gamma(g)
=16\sin^2(\pi\alpha_g)\sin^2(\pi\beta_g)
=\prod_{k=1}^4 2\sin(\pi\nu_k(g))>0\,,
\ee
for $g\neq1$. The fractional-brane RR charges therefore determine the combinations
\be\label{eq:CRweighted}
\phi_i^{(2,2)}
=\sum_{[g]\neq[1]}
\sqrt{\frac{e_\Gamma(g)}{|C(g)|}}\,
\chi_i(g)\,\sigma_{[g]}^{(2,2)}\,,
\qquad i=0,\ldots,r-1\,.
\ee
This is the generalization of the weighted character transform encountered for ADE singularities. For example, for $\Gamma\cong\Z_N$ with generator $g$ and $\omega=\exp(2\pi i/N)$, it reads
\be
\phi_i^{(2,2)}
=\frac1{\sqrt N}\sum_{a=1}^{N-1}
\sqrt{\det_Q(1-g^{-a})}\,
\omega^{ia}\sigma_a^{(2,2)}\,,
\ee
where $\sigma_a^{(2,2)}$ denotes $\sigma_{[g^a]}^{(2,2)}$.

With this let us demonstrate that we have indeed normalized appropriately. Using \eqref{eq:CRterminalpairing} and $\chi_i(g^{-1})=\overline{\chi_i(g)}$, the pairing evaluates to
\be\ba
\int_X\phi_i^{(2,2)}\cup\phi_j^{(2,2)}
=\sum_{[g]\neq[1]}
\frac{e_\Gamma(g)}{|C(g)|}
\overline{\chi_i(g)}\chi_j(g)
=\frac1{|\Gamma|}\sum_{g\neq1}
e_\Gamma(g)
\overline{\chi_i(g)}\chi_j(g)
=(E_\Gamma)_{ij}\,.
\ea\ee
This is also the open-string index \eqref{eq:OrbifoldOpenIndex}, now evaluated for $d=4$. In contrast to the ADE case, the sign relating the two pairings is positive.

The character of the regular representation vanishes on all non-trivial conjugacy classes. Consequently,
\be
\sum_{i=0}^{r-1}
\dim(\rho_i)\phi_i^{(2,2)}=0\,.
\ee
This reflects the absence of twisted RR charges for a regular D0-brane. The classes labelled by the non-trivial irreducible representations form the basis associated to the generators $\beta_\mu\in\Lambda_\Gamma$ introduced around \eqref{eq:KPresentation}. In this basis we obtain the reduced pairing
\be\label{eq:CRKpairing}
\int_X\phi_\mu^{(2,2)}\cup\phi_\nu^{(2,2)}
=K_{\mu\nu}\,,
\qquad \mu,\nu=1,\ldots,r-1\,.
\ee
The localized middle-degree RR modes are self-dual. Hence this pairing also determines their kinetic pairing, as used in sections~\ref{sec:ClosedStringsIIA} and~\ref{sec:ClosedStringsIIB}.

The normalization \eqref{eq:CRweighted} also admits a K-theoretic interpretation. Recall that the map forgetting compact support is multiplication by the K-theoretic Euler class \eqref{math:euler-map}. The delocalized Chern character of the image of a compactly supported class associated to $\rho_i$ is therefore
\be
\mathrm{ch}_{\mathrm{deloc}}
(E_\Gamma\rho_i)_{[g]}
=e_\Gamma(g)\chi_i(g)\,.
\ee
Here the subscript $[g]$ denotes the component of the Chern character in the corresponding twisted sector, expressed in the basis $1_{[g]}$.

The orbifold index theorem contains an inverse Euler factor $e_\Gamma(g)^{-1}$ associated to the normal directions of the fixed locus \cite{Kawasaki1979RR}. Distributing this factor between the two arguments of the index pairing motivates a corrected Chern character. For $x\in K^0_\Gamma(\C^4)\cong R(\Gamma)$, its localized components are
\be\label{eq:orbifoldMukai}
v_{\mathrm{orb}}(x)_{[g]}
=\frac{\mathrm{ch}_{\mathrm{deloc}}(x)_{[g]}}
{\sqrt{e_\Gamma(g)}}\,,
\qquad [g]\neq[1]\,.
\ee
The corresponding class is
\be
v_{\mathrm{orb}}(x)
=\sum_{[g]\neq[1]}
v_{\mathrm{orb}}(x)_{[g]}\,1_{[g]}\,.
\ee
Applied to the image of the compactly supported class, this gives
\be
v_{\mathrm{orb}}(E_\Gamma\rho_i)_{[g]}
=\sqrt{e_\Gamma(g)}\,\chi_i(g)\,.
\ee
We recover precisely \eqref{eq:CRweighted} upon expressing this class in the normalized twisted-sector basis,
\be
v_{\mathrm{orb}}(E_\Gamma\rho_i)
=\phi_i^{(2,2)}\,.
\ee
The correction in \eqref{eq:orbifoldMukai} is the analogue of the Mukai-vector normalization for the localized orbifold sectors.

This also gives a cohomological realization of the two lattices in \eqref{eq:KPresentation}. Consider rank-zero K-theory classes $p,q\in\Lambda_\Gamma^*$, expressed in the basis $\alpha^\mu$ of section~\ref{sec:math}. Since $K$ is non-degenerate, we can write
\be
v_{\mathrm{orb}}(p)
=(K^{-1}p)^\mu\phi_\mu^{(2,2)}\,.
\ee
Consequently,
\be
\int_X v_{\mathrm{orb}}(p)\cup v_{\mathrm{orb}}(q)
=p^TK^{-1}q\,.
\ee
The corrected Chern character thus realizes both the pairing $K$ on the reduced compactly supported charge lattice and the pairing $K^{-1}$ on its dual lattice. This connects the orbifold cohomological description to the RR flux quantization and asymptotic linking pairing discussed in the main text.

As an example, consider $\C^4/\Z_2$ with its unique normalized twisted-sector generator $\sigma^{(2,2)}$. Taking differences of the unweighted Fourier-transformed classes gives a pairing of two. Instead, since $e_{\Z_2}(-\mathbf1)=16$, the K-theoretically normalized class and its self-pairing are
\be
\phi_1^{(2,2)}
=-\frac{\sqrt{16}}{\sqrt2}\sigma^{(2,2)}
=-2\sqrt2\,\sigma^{(2,2)}\,,\qquad \int_X\phi_1^{(2,2)}\cup\phi_1^{(2,2)}=8\,.
\ee
This reproduces the normalization of the localized RR gauge field obtained in \cite{Bergman:2001ax}.

In conclusion, the ordinary Chen-Ruan pairing of an isolated terminal quotient is independent of the embedding $\Gamma\hookrightarrow SU(4)$. Its evaluation on the classes normalized by compactly supported K-theory charges is not. The embedding enters through the determinant factors in \eqref{eq:CRweighted}, which are determined by the fractional-brane RR charges.

Finally, why does expanding in orbifold \textit{cohomology} reproduce K-theory pairings? The key lies with the choice of integral structure, or physically, the quantization. Above, we have used fractional D-branes to normalize the orbifold cohomology classes. For terminal singularities all localized classes are of the same degree, and the K-theoretic quantization can be absorbed into the choice of basis. For smooth crepant resolutions, the natural choice would be to quantize the expansion coefficients independently in each cohomological degree. This misses the induced lower-dimensional charges of wrapped D-branes. The correct quantization mixes cohomological degrees, as encoded by the Mukai vector.

\section{Half-BPS Gauge Theory Wilson Lines}
\label{app:6DSYM}

In section~\ref{sec:HaldBPSLines} we constructed surface operators of the symmetry theory which end on half-BPS line operators of the physical boundary. Our construction utilized the extra-dimensional description of the line operators and did not require a microscopic description of the engineered QFT. 

Here we illustrate the construction in the more familiar setting of 6D $\mathcal N=(1,1)$ Super-Yang-Mills (SYM) theory, where the half-BPS Wilson lines admit a Lagrangian description. We focus on the gauge algebra $\mathfrak{su}(2)$, as engineered by IIA string theory on $X=\C^2/\Z_2$.

\medskip
\noindent{\bf Half-BPS Wilson Lines:}
The 6D SYM vector multiplet contains four real scalars $\phi_I$, transforming in the vector representation of the R-symmetry group $\operatorname{Spin}(4)_R=SU(2)_l\times SU(2)_r$. On the Coulomb branch a straight half-BPS Wilson line of electric charge $q$ takes the form
\be\label{eq:Wilson}
 W_{q,N}(\ell)=
 \exp\lb q\int_\ell dt\,(iA_t+N^I\phi_I)\rb\,,
 \qquad N^IN_I=1\,.
\ee
Here we work in Euclidean signature and normalize the electric charges such that the W-bosons carry charges $\pm1$ and the fundamental Wilson line has weights $\pm1/2$. Away from the Coulomb branch the corresponding operators are defined by path-ordered exponentials traced over representations of the gauge group.

The parameter $N\in S^3$ determines which half of the supercharges are preserved by the Wilson line. Writing $u=N^4\mathbf1+iN^a\sigma_a\in SU(2)$, with $a=1,2,3$ and $\sigma_a$ the Pauli matrices, the R-symmetry acts on the family of Wilson lines as
\be
 W_{q,u}\mapsto W_{q,g_lug_r^{-1}}\,,
 \qquad (g_l,g_r)\in SU(2)_l\times SU(2)_r\,.
\ee
The stabilizer of $u$ determines the $SU(2)$ subgroup of the R-symmetry preserved by the line operator. In particular, the R-symmetry rotates the scalar coupling of the Wilson line without changing its electric charge. Our aim is to recover this structure at the level of the symmetry theory.

\medskip
\noindent{\bf D2-brane Construction:}
Consider IIA string theory on the ALE space $\widetilde X=\operatorname{Tot}\mathcal O_{\P^1}(-2)$, which places the 6D SYM theory on its Coulomb branch. Denote by $E=\P^1$ the exceptional curve and by $C$ a non-compact holomorphic fiber. The latter is asymptotic to the generator of $H_1(\partial X;\Z)\cong\Z_2$. Since $E\cdot E=-2$ and $E\cdot C=1$, the image of $E$ in relative homology satisfies
\be
 [E]=-2[C]\in H_2(\widetilde X,\partial X;\Z)\,,
\ee
where both curves carry their complex orientations. A D2-brane wrapping $E$ constructs a dynamical W-boson, while a D2-brane wrapping $C$ constructs a Wilson line.

To determine the scalar coupling of the latter, we use the Eguchi-Hanson metric \cite{Eguchi:1978xp,Eguchi:1978gw}
\be\label{eq:EH}
 ds_{\widetilde X}^2
 =f^{-1}dr^2+\frac{r^2}{4}f
 (d\psi+\cos\theta\,d\varphi)^2
 +\frac{r^2}{4}
 (d\theta^2+\sin^2\theta\,d\varphi^2)\,,
 \qquad f=1-\frac{a^4}{r^4}\,,
\ee
where $r\geq a$ and $\psi\sim\psi+2\pi$. The exceptional curve is located at $r=a$ and has area $\pi a^2$. The induced metric on the holomorphic fiber at $\theta=0$ reads
\be
 ds_C^2=f^{-1}dr^2+\frac{r^2}{4}f\,d\psi^2\,.
\ee
Introducing a radial cutoff $R$, we compute
\be\label{eq:area}
 \operatorname{Area}(C;R)
 =\int_a^R dr\int_0^{2\pi}d\psi\,\frac r2
 =\frac{\pi R^2}{2}-\frac{\pi a^2}{2}\,.
\ee
Subtracting the common asymptotic tension, independent of the Coulomb-branch modulus $a$, leaves the finite contribution
\be\label{eq:Mren}
 M_C^{\mathrm{ren}}
 =-\frac12 T_{\mathrm{D2}}\operatorname{Area}(E)\,,
 \qquad
 T_{\mathrm{D2}}=\frac{1}{(2\pi)^2g_s\ell_s^3}\,.
\ee
This is a regulated contribution to the energy of an infinitely massive line source, rather than the mass of a dynamical particle.

Denote the hyperk\"ahler forms of $\widetilde X$ by $J^a$, with $a=1,2,3$. Geometrically, the four Coulomb-branch scalars are the three periods $\phi^a=T_{\mathrm{D2}}\int_E J^a$ and the appropriately normalized NSNS $B$-field period $\phi^4=b$. We choose the complex structure such that $\phi^3=T_{\mathrm{D2}}\operatorname{Area}(E)$ and set the remaining scalars to zero.

For the Wess-Zumino coupling we expand the RR potential as
\be
 C_3^{\mathrm{RR}}=\frac12 A_1\wedge\omega_E+\dots\,,
 \qquad
 \int_E\omega_E=-2\,,
 \qquad
 \int_C\omega_E=1\,,
\ee
where $\omega_E$ is the normalizable representative of the Poincar\'e dual of $E$. Combining the DBI and Wess-Zumino contributions, we obtain the Wilson line
\be
 W_C(\ell)
 =\exp\lb-\int_\ell dt\,M_C^{\mathrm{ren}}
 +i\int_{\ell\times C}C_3^{\mathrm{RR}}\rb
 =\exp\lb\frac12\int_\ell dt\,
 (iA_t+\phi^3)\rb\,.
\ee
This is precisely \eqref{eq:Wilson} with $q=1/2$ and $N=(0,0,1,0)$. The compact D2-brane carries electric charge $-1$ and has mass $|\phi^3|$, in agreement with our conventions.

\medskip
\noindent{\bf Geometric Orientation Data:}
We next determine how the parameter $N$ is encoded in the D2-brane geometry. For this it suffices to consider the asymptotic cone $\R^4/\Z_2$. Every oriented two-plane $\Pi\subset\R^4$ is invariant under the orbifold action. The family of such planes is parametrized by
\be
 \operatorname{Gr}_2^+(\R^4)
 \cong S^2_+\times S^2_-\,.
\ee
Denote the coordinates of the two spheres by unit vectors $\mu^a$ and $\nu^a$, respectively, choosing the orientation of $\R^4$ such that the hyperk\"ahler forms are self-dual.

For an oriented orthonormal basis $(e_1,e_2)$ of $\Pi$, the first sphere is parametrized by
\be
 \mu^a=J^a(e_1,e_2)\,,\qquad \mu^a\mu_a=1\,.
\ee
The plane $\Pi$ is therefore holomorphic with respect to the complex structure whose K\"ahler form is $J_\mu=\mu_aJ^a$. The second sphere parametrizes the choice of complex line within this complex structure.

The geometric $SU(2)_{\mathrm{HK}}$ rotating the hyperk\"ahler forms acts simultaneously on the triplets $\mu^a$ and $\phi^a$. It embeds diagonally into $SU(2)_l\times SU(2)_r$. Rotating the above D2-brane construction thus identifies
\be
 N^I=(\mu^1,\mu^2,\mu^3,0)\,,
 \qquad
 W_{q,\mu}(\ell)
 =\exp\lb q\int_\ell dt\,
 (iA_t+\mu^a\phi_a)\rb\,.
\ee
Here we restrict to the geometric family of D2-branes with vanishing worldvolume flux at $b=0$. The coordinates $\nu^a$ specify additional geometric data which do not enter the scalar coupling of the SYM Wilson line.

\medskip
\noindent{\bf Surface Operators:}
The D2-brane extends into the symmetry theory as a surface $\Sigma_2$, with boundary $\ell$ on the physical boundary. We now allow its asymptotic orientation $(\mu,\nu)$ to vary along $\Sigma_2$. Locally, the internal embedding of the brane is
\be
 Y=r(\cos\alpha\,e_1+\sin\alpha\,e_2)\,,
 \qquad \alpha\sim\alpha+\pi\,,
\ee
where the orthonormal vectors $e_1,e_2$ now depend on the coordinates of $\Sigma_2$.

Expanding the DBI action to quadratic order in derivatives of the plane orientation and integrating over $\alpha$, we obtain
\be\label{DBI_and_Kr}
 I_{\mathrm{DBI}}^{(2)}
 =\frac12\int_{\Sigma_2}G(r)
 \lb d\mu^a\wedge*d\mu_a+
      d\nu^a\wedge*d\nu_a\rb\,,
 \qquad
 G(r)=\frac{\pi T_{\mathrm{D2}}}{4}r^3\,.
\ee
The factor $r^3$ derives from the angular volume element and the squared displacement associated with a rotation of the plane.\footnote{The angular integration gives $\pi/2$ for the squared displacement associated with either basis vector. The metric on the Grassmannian is $ds_{\mathrm{Gr}}^2=\frac12(d\mu^2+d\nu^2)$ in terms of the two unit spheres.} In particular, these orientation modes are non-normalizable.

We focus on the R-symmetry data of the Wilson line and suppress the additional orientation $\nu$. Coupling $\mu$ to the geometric R-symmetry connection $A_{\mathrm{HK}}$, we rewrite its contribution to \eqref{DBI_and_Kr} in first-order form as
\be
 I_{\mathrm{DBI}}^{(2)}
 =\int_{\Sigma_2}\lb
 \frac{1}{2G(r)}\eta_a\wedge*\eta^a
 +i\eta_a\wedge D_{A_{\mathrm{HK}}}\mu^a
 \rb\,,
 \qquad \mu^a\eta_a=0\,.
\ee
Here $\eta$ is a 1-form valued in the pullback of $T^*S^2$. Taking the asymptotic limit at fixed $\mu$ and $\eta$, the quadratic term in $\eta$ vanishes, leaving a topological action, as in section~\ref{sec:HaldBPSLines}.

The relevant sectors of the 7D symmetry theory are the $\Z_2$ BF theory associated with the center symmetry and the continuous BF theories associated with the R-symmetry,
\be
 S_{\mathrm{SymTFT}}^{(7)}
 =\frac{2}{2\pi}\int_{M_7}C_4\wedge dB_2
 +\frac{1}{2\pi}\sum_{s=l,r}
 \int_{M_7}\operatorname{Tr}
 (H_5^{(s)}\wedge F_2^{(s)})\,.
\ee
Restricting the R-symmetry connections to the diagonal subgroup, the surface operator ending on $W_{q,\mu_b}(\ell)$ is
\be\label{eq:SusyWilsonLine}
 \mathcal V_{[q],\mu_b}(\Sigma_2)
 =\exp\lb i[q]\int_{\Sigma_2}B_2\rb
 \int_{\mu|_\ell=\mu_b}D\mu D\eta\,
 \exp\lb-i\int_{\Sigma_2}
 \eta_a\wedge D_{A_{\mathrm{HK}}}\mu^a\rb\,,
\ee
where $[q]=2q$ mod $2$ is the center charge of the Wilson line. The first factor derives from the Wess-Zumino coupling, while the second derives from the DBI action.

Integrating out $\eta$ imposes $D_{A_{\mathrm{HK}}}\mu=0$. Consequently, for a trivial R-symmetry connection the orientation $\mu$ is constant along the surface. In the presence of a flat connection it is determined by parallel transport. An R-symmetry defect introducing a holonomy $g\in SU(2)_{\mathrm{HK}}$ therefore acts as
\be
 \mathcal V_{[q],\mu_b}
 \mapsto\mathcal V_{[q],\operatorname{Ad}_g\mu_b}\,.
\ee
At the physical boundary this reproduces precisely the transformation of the scalar coupling of the Wilson line in \eqref{eq:Wilson}.

From the field theory perspective, the extension to the full R-symmetry group is natural. Replacing the geometric $S^2$ by the full space $S^3$ of scalar couplings, the analogous dressing is
\be
 \mathcal V_{[q],N_b}(\Sigma_2)
 =\exp\lb i[q]\int_{\Sigma_2}B_2\rb
 \int_{N|_\ell=N_b}DN D\eta\,
 \exp\lb-i\int_{\Sigma_2}\eta_I\wedge D_{A_R}N^I\rb\,,
\ee
with $N^IN_I=1$, $N^I\eta_I=0$, and $A_R$ acting in the vector representation of $\operatorname{Spin}(4)_R$. The geometric calculation above derives the restriction of this dressing to the hyperk\"ahler orientations. A brane derivation of the full dressing would require incorporating the fourth scalar associated with the NSNS sector.

In conclusion, the two factors of the surface operator have a direct interpretation in terms of the Wilson line \eqref{eq:Wilson}. The Wess-Zumino coupling determines its discrete charge, while the DBI action determines the orientation of its scalar coupling and its transformation under R-symmetry. This illustrates the utility of the construction of section~\ref{sec:HaldBPSLines}, in particular when a Lagrangian description of the line operator is unavailable.

\bibliographystyle{utphys}     
\bibliography{KvsH}

\end{document}